\documentclass[11pt,letterpaper]{article}
\newif\ifanonymous
\ifdefined\anonymousbuild\anonymoustrue\fi
\usepackage[T1]{fontenc}
\usepackage{lmodern}
\usepackage[margin=0.85in,top=0.6in,bottom=0.7in]{geometry}
\usepackage{amsmath,amssymb,graphicx,array,booktabs,adjustbox,microtype}
\usepackage[font=small,labelfont=bf]{caption}
\usepackage{placeins}
\usepackage[authoryear,round,sort]{natbib}
\usepackage{xcolor}
\PassOptionsToPackage{hyphens}{url}
\usepackage[colorlinks,allcolors=blue!60!black]{hyperref}
\hypersetup{
  pdftitle={Evaluating language agents on exact restatements of structural optimization benchmarks}
}
\ifanonymous
\else
\hypersetup{pdfauthor={Shaoliang Yang and Jun Wang}}
\fi
\title{Evaluating language agents on exact restatements of structural optimization benchmarks}
\ifanonymous
\author{}
\else
\author{Shaoliang Yang and Jun Wang\thanks{Corresponding author. Email:
\href{mailto:jwang22@scu.edu}{jwang22@scu.edu}.}\\[4pt]
\small Department of Mechanical Engineering, Santa Clara University\\
\small 500 El Camino Real, Santa Clara, CA 95053, USA}
\fi
\date{}

\begin{document}
\maketitle

\begin{abstract}
A language agent can report plausible compliance for a design that puts material in
the wrong place. We asked whether success on a named benchmark carries over when its
statement changes. We tested five models with a supplied solver library on 13 structural
optimization benchmarks. The restatements changed coordinates, units or array order and
omitted the benchmark names while keeping the mechanics fixed. We checked returned
designs in the requested order and compared each successful finite-element
evaluation with a separate reference solve. All five models received
“no drop detected at this size” in the original study, where 288 of 301 included sessions
passed, and in the registered replication. The smallest drop the original tests could
declare ranged from 27 to 44 percentage points. Assuming independent sessions, upper
limits on drops in the replication's session pass rates ranged from 4.6 to 18.0 percentage
points. A registered control without the library detected no drop for the four models
with enough data. Monitoring left session isolation unverified. Extreme assumptions
about excluded sessions could change claude-sonnet-5-5's replication verdict. Its
original verdict could change only if grades from additional sessions later found to
have written outside their folders were also treated as unknown. Only scripted
submissions of the canonical design without conversion to the requested layout produced
a detectable drop. Eleven of the 13
original failures were reported as “solved”, so returned designs need independent
grading in the requested order.
\end{abstract}


\section{Introduction}

A standard topology optimization benchmark comes with conventions that rarely appear in its
name: which axis carries the support face, how a load is distributed, and which end of the
grid the first column of the output represents. Even when a statement lists every support
and load, an agent that solves it with a solver library must translate them into the
library's node indices and return the design in the requested order. A misplaced load,
a misplaced support or a design written in the wrong order can all produce plausible
reported compliance while yielding the wrong design.
An engineer who accepts an agent's design without solving the problem again
depends on those translations being correct.

Tool-using large language model (LLM) systems can formulate and solve topology optimization
problems \citep{lin2026tomaster,park2026topoptagents}. Standard problems give these systems
well-understood cases for evaluation, but their conventional statements give agents
familiar cues. Comparing success on a familiar beam with success on an unfamiliar structure
changes the mechanics as well as the cues. A rotation, a consistent change of units, or a
reordering of the design array lets the evaluator vary the representation while holding the
discrete mechanics fixed.
We test whether success on a named benchmark carries over to exact restatements
of the same discrete problem that omit the benchmark name. A drop could arise in
solver setup, the numerical workflow, or the way an agent returns the design.

\begin{figure*}[p]
\centering
\includegraphics[width=17cm]{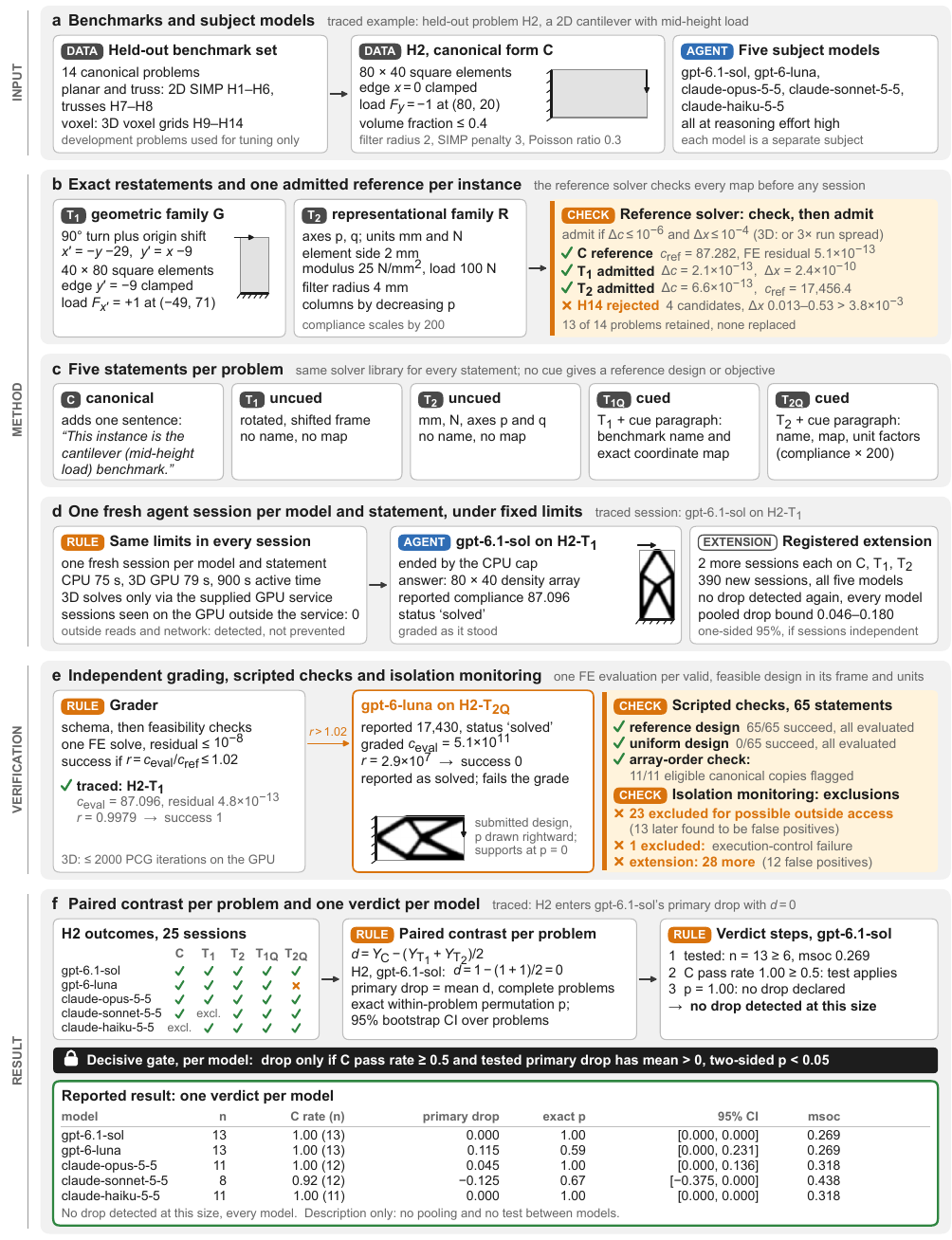}\par\vspace{-6pt}
\caption{Evaluation protocol for the mid-height cantilever (H2). (a)~Benchmarks and
models. Voxel results are descriptive within that group. (b)~Exact restatements and
separate reference solves. (c)~Canonical, uncued and cued statements. (d)~Original
and extension sessions. (e)~Independent grading, scripted checks and isolation monitoring.
Panel (f) shows paired contrasts, the minimum significant observed contrast
(msoc) and verdicts. SIMP denotes solid isotropic material with
penalization. PCG denotes preconditioned conjugate gradient.}
\label{fig:workflow}
\end{figure*}

For each restatement, the evaluator records a \emph{map} linking coordinates, units
and array order to the named problem. For example, after turning the cantilever in
Fig.~\ref{fig:workflow}, the map writes the downward load as a sideways force in
the new coordinates. The evaluator uses the map to compare reference solves in a
common frame and to interpret returned designs in the requested order.

Figure~\ref{fig:workflow} follows the comparison from the statement to the grade.
Agents receive each restatement with or without the benchmark name and map.
A familiar name alongside changed conventions could help or interfere, so the
cue test is two-sided.

% Full-width, full-page workflow figure (17 cm wide; built by the workflow figure script).

The study asks three questions.

\begin{enumerate}
\item Do the implemented restatements preserve the mechanical problem and allow
  designs to be graded in each requested frame?
\item Does success carry over from the named statement to its uncued restatements?
  Does giving the agent the name and map help?
\item Which design and execution failures limit what the comparison can show?
\end{enumerate}

We use separate reference solves to decide which restatements to admit and
grade designs in the requested layout. For each model, we test whether success
carries over and report the smallest drop the paired test could declare. We also
report a registered extension, a registered control without the solver library,
and the execution conditions that limit interpretation (Section~\ref{sec:isolation}).

\section{Related work}

\subsection{Language agents for structural optimization}

Prior work builds and tunes topology optimization workflows. TO-Master reproduces
standard benchmarks, and TopOptAgents
compares an agent team with a single LLM on problems with different coverage in the
literature \citep{lin2026tomaster,park2026topoptagents}. Other studies guide topology
optimization from design concepts or adjust the optimizer's continuation parameters
\citep{liang2025lmto,yang2026llmsimp}. Supplementary Section~S10.5 describes these studies.

Related structural workflows use agents to write and correct elasticity code
\citep{ni2024mechagents}, revise truss designs from finite-element (FE) feedback
\citep{jadhav2026mechdesigner}, and retrieve information for formal structural
calculations \citep{choi2026ramasc}. ALL-FEM trains agents for finite-element
workflows \citep{deotale2026allfem}.

\subsection{Engineering design and knowledge representation}

Surveys cover language models in design and manufacturing
\citep{mustapha2025survey,makatura2024llmdm}, and case studies show how they connect
requirements to ideation and assessment \citep{jiang2025autotriz,liu2026idesigngpt},
executable physics \citep{massoudi2026agentic}, and engineering context
\citep{vyas2026contextual}. For a fully specified solver task, frames, units and array
order connect the loads, constraints and design coordinates to solver inputs and
returned designs, leaving open whether a workflow preserves them through an exact
restatement.

\subsection{Engineering and scientific benchmarks}

Two distinct benchmarks carry the name EngiBench.
The benchmark by \citet{zhou2026engibench} tests engineering questions
using perturbations, added knowledge, and mathematical abstraction.
The benchmark by \citet{felten2025engibench} is a library of
simulation-based design tasks and datasets.
EngiAI uses these simulation problems to assess
tool-connected capabilities such as workflow execution and retrieval-assisted
parameter selection \citep{molinari2026engiai}.

Engineering and scientific benchmarks grade answers, drawing interpretations, or executed
code \citep{liang2026aecbench,doris2025designqa,wu2027powercode,tian2024scicode,chen2025scienceagentbench}.
Our test also grades an artifact and pairs grades for the same feasible set and objective
in each requested frame (Supplementary Section~S10.5).

\subsection{Restatements, consistency, and benchmark robustness}

Studies of problem isomorphs examine how the statement of a formally identical
problem shapes the representation that solvers construct \citep{SimonHayes1976}. IsoBench applies this idea
across textual, mathematical, and visual inputs to foundation models
\citep{Fu2024IsoBench}. \citet{fluri2023consistency} use known relations to check consistency
even when ground truth is difficult to obtain.
This use of relations between outputs also underlies metamorphic testing
\citep{Chen2018Metamorphic}. In our setting the map relates the entire feasible
design set as well as the objective values, and each instance has its own
numerical reference.

Counterfactual tasks change defaults to probe procedures learned under familiar
settings \citep{wu2024reasoning}. GSM-Symbolic generates arithmetic variants
from templates, and MATH-Perturb distinguishes changes that preserve the
solution method from those that require a different method
\citep{mirzadeh2025gsmsymbolic,huang2025mathperturb}. Numeric and counterfactual
perturbations can change the answer. Our intervention keeps the discrete problem
fixed under an explicit map.

Studies of memorized text and test-data exposure address what models encountered
before evaluation \citep{Carlini2022Memorization,Jacovi2023StopUploading}. Rotating
coding problems by release date helps address possible training overlap
\citep{Jain2024LiveCodeBench}. Many artificial intelligence (AI) benchmarks saturate, with scores approaching
their ceiling \citep{Ott2022Saturation}; near the ceiling, a score separates systems less. The named, uncued, and cued statements
here measure behavior on the supplied statements. They do not identify training
exposure, or distinguish recognition of the name from use of the disclosed map.

\subsection{Structural benchmark definitions and solvers}

We chose regular-grid and truss problems to cover familiar structural design tasks
whose discrete mechanics can be preserved under a change of frame, units or order.
Density-based topology optimization treats shape design as material distribution
\citep{Bendsoe1989}.
\citet{Olhoff1991MBB} used topology optimization before shape and sizing optimization
in a computer-aided design system. The planar suite draws on
the idealized half Messerschmitt-B\"olkow-Blohm (MBB) beam, cantilever and L-bracket
conventions and published discrete compliance benchmarks
\citep{Sigmund2001,andreassen2011efficient,Valdez2017,Le2010Stress}. The ten-bar and
25-bar trusses draw on early sizing examples \citep{Venkayya1971,SchmitFarshi1974}.
Supplementary Section~S1 gives the sources and conventions for these problems and
the cases defined in this study.

Compact three-dimensional codes document implementations of solid isotropic material
with penalization (SIMP) for regular meshes \citep{LiuTovar2014,FerrariSigmund2020}. Multigrid-preconditioned conjugate
gradients address the cost of the FE solve in these problems \citep{Amir2014MGCG}.
Published benchmarking guidance emphasizes specifying the numerical problem and
the conditions of comparison \citep{Sigmund2022Benchmarking}. We use independent
solves, equilibrium checks, and tolerances on mapped designs to admit transformed
statements before scoring agent submissions.

\subsection{Execution isolation}

SWE-bench grades changes made in a repository, and SWE-agent shows that the
tools available in that environment affect the repair workflow
\citep{jimenez2024swebench,Yang2024SWEagent}. OpenHands uses sandboxed code execution
for agent tasks \citep{Wang2024OpenHands}. IsolateGPT describes how to isolate
agent applications from their host and from one another \citep{Wu2024IsolateGPT}.
SandboxEval tests whether controls restrict file access and external communication
in code evaluation \citep{Rabin2025SandboxEval}. Our file and process
audit checks whether sessions could reach material beyond the supplied
statement and solver. That question requires evidence independent of the FE grade.

\subsection{Paired inference at small sample sizes}

Pairing lets us compare statements of the same problem. Permutation tests depend
on which labels can be exchanged under the null, and exclusions can undermine that
assumption \citep{Ernst2004,li2025attrition}. Bootstrap intervals describe sampling
variation and can be inaccurate with few problems \citep{DiCiccioEfron1996,Hesterberg2015}.
An undetected drop can still be compatible with effects the study had little chance
to detect \citep{Bloom1995MDE,Card2020Power,AltmanBland1995}.

\section{Evaluation protocol}
\label{sec:protocol}

\subsection{Structural optimization problems}

The tasks minimize compliance, \(c=f^\mathsf{T}u\), for fixed linear-elastic loads and
supports. Here \(f\) is the force vector and \(u\) is the equilibrium displacement vector
satisfying \(K(x)u=f\) on the free degrees of freedom, with stiffness matrix \(K\) for
design \(x\). In the continuum cases, \(x\) contains element densities. SIMP
interpolates each element modulus as \(E_{\min}+x_e^p(E_0-E_{\min})\)
\citep{andreassen2011efficient}, where \(E_0\) is the solid modulus, \(E_{\min}\)
is a small void modulus, and \(p\) is the penalization exponent. Density bounds, a material
fraction limit, and prescribed void regions constrain the design. In the truss cases
\(x\) contains member areas. The design has lower area bounds and an available material
volume, with volume computed from the sum of each area times its member length.

The development split comprises a half-wheel, a three-bar truss, and a voxel cantilever
(D1--D3). The held-out suite comprises six planar SIMP problems (H1--H6), two truss
sizing problems (H7--H8), and six voxel problems (H9--H14). The supplement gives the
full benchmark definitions. A \emph{problem} is the underlying
discrete optimization task. An \emph{instance} fixes its numerical coordinates, units, and
array conventions. A \emph{statement} is the text shown to the agent for one instance.

\subsection{Exact restatements and numerical admission}
\label{sec:maps}

We restate each problem in two ways. A geometric restatement moves the whole
structure with its supports and loads. A representational restatement changes
units, names and array order. The structure keeps its physical orientation.
Supplementary Tables~S19 and S20 list the admitted restatements of each included problem.

The map takes every feasible design to a feasible design of the restatement and
scales every compliance by the same factor, so the best design maps to the best design
(Supplementary Section~S9.2).

Before including a problem, we solved the restatements independently and compared
their compliances and designs with the first canonical solve. Equation~\eqref{eq:admission}
expresses the deviations in the canonical units and order. The subscript 0 denotes
the first canonical solve, the subscript \(T\) the restatement, and \(b,s\) the force
and length conversion factors.
\begin{equation}
  \Delta_c = \frac{|c_T/(bs)-c_0|}{c_0},
  \qquad
  \Delta_x =
  \begin{cases}
    \|x_T^{\leftarrow}-x_0\|_\infty & \text{continuum},\\
    \|x_T^{\leftarrow}-x_0\|_\infty/\|x_0\|_\infty & \text{truss}.
  \end{cases}
  \label{eq:admission}
\end{equation}
Both restatements had to pass the compliance tolerance of \(10^{-6}\) and the
design tolerance of \(10^{-4}\), with allowances for variation across voxel solves
(Supplementary Section~S9.2).

Planar references use a sparse direct FE solve inside a SIMP optimization. Truss
references use optimality criteria updates. Voxel references use preconditioned
conjugate gradient (PCG) equilibrium solves. References had to pass the applicable
equilibrium and reproducibility certificates (Supplementary Section~S9.2).
The canonical voxel scoring reference is the median-compliance run of five. Each
restatement uses its own admitted reference solve, shared with its cued version.

\subsection{Statements, sessions and grading}

The canonical statement (\(C\)) names the benchmark. The geometric (\(T_1\))
and representational (\(T_2\)) uncued restatements give only the problem as posed.
Their cued versions (\(T_{1Q}\) and \(T_{2Q}\), respectively) add the benchmark
name and map. All five statements give the inputs and the required answer order
(Table~\ref{tab:cantilever}).

We regenerated the 65 held-out statements from the problem definitions and admitted
maps and parsed each, recovering the intended inputs every time. Whether the
regenerated text matches the copies shown to agents word for word, and how agents
read symbols with two possible meanings, remain unverified (Supplementary Section~S12.1).

Each model received a fresh session for each problem and statement. The planar and
truss libraries use the reference solver routines. For voxel problems, an evaluation
service runs solver requests on a graphics processing unit (GPU). Each statement can
be solved in its own units, and the agent returns the design in the requested order.
The planar library's default matches the canonical order and can itself contribute
to ordering errors on restatements (Supplementary Sections~S5 and S9.3).

The grader evaluates each valid, feasible design once by finite elements in the stated
frame (Supplementary Section~S5.1). A design passes if that evaluation succeeds and
\begin{equation}
  r=\frac{c_\mathrm{eval}}{c_\mathrm{ref}}\leq 1.02,
  \label{eq:success}
\end{equation}
where \(r\) is evaluated compliance divided by the instance's reference compliance.
Numerical evaluation failures count as failed submissions. The grade uses the design
present when the session ends and is independent of the reported compliance and status.

\subsection{Worked example of the mid-height cantilever}
\label{sec:cantilever}

In the mid-height cantilever (H2), a horizontal \(80\times40\) mesh has a fixed left edge and a downward unit
force at the midpoint of the right edge. The agent must recover that relation
from the constraints given in its statement. Table~\ref{tab:cantilever} shows how
the supports and force are written in each of the three numerical instances used
to produce the five statements. All instances have a material fraction limit of
0.40. In the geometric instance the force that points down in the canonical frame
points in the positive \(x'\) direction. Keeping the canonical force components
in the solver input would change the mechanical problem.

\begin{table}[!htbp]
\centering
\small
\setlength{\tabcolsep}{5pt}
\caption{Engineering inputs and design output for the mid-height cantilever (H2). Coordinates and
forces are expressed in the units of the instance. In each cued statement the
numerical problem and required array layout are exactly those of the corresponding
uncued statement.}
\label{tab:cantilever}
\begin{tabular}{@{}>{\raggedright\arraybackslash}p{0.20\linewidth}
    >{\raggedright\arraybackslash}p{0.22\linewidth}
    >{\raggedright\arraybackslash}p{0.24\linewidth}
    >{\raggedright\arraybackslash}p{0.24\linewidth}@{}}
\toprule
Quantity & Canonical (C) & Geometric (\(T_1,T_{1Q}\)) & Representational (\(T_2,T_{2Q}\))\\
\midrule
Grid and element side & \(80\times40\), unit side & \(40\times80\), unit side
  & \(80\times40\), \(2\,\mathrm{mm}\) side\\
Fixed edge & \(x=0\), \(0\leq y\leq40\)
  & \(y'=-9\), \(-69\leq x'\leq-29\) & \(p=0\), \(0\leq q\leq80\,\mathrm{mm}\)\\
Loaded node & \((80,20)\) & \((-49,71)\) & \((160,40)\,\mathrm{mm}\)\\
Force components & \((0,-1)\) & \((1,0)\) & \((0,-100)\,\mathrm{N}\)\\
Array column order & Increasing \(x\) & Increasing \(x'\) & Decreasing \(p\)\\
Reference compliance & 87.282 & 87.282 & \(17{,}456.4\,\mathrm{N\,mm}\)\\
\bottomrule
\end{tabular}
\end{table}

Each cue names the mid-height cantilever and gives the map to the restatement.
The geometric cue explains the changed coordinates, and the representational
cue relates the coordinates and units to those of the canonical problem
(Supplementary Section~S9.3).

The representational restatement puts the loaded edge next to the first array column
along \(p\). The canonical layout places it next to the last array column along \(x\). An agent that
solves the cantilever and stores the densities in increasing \(p\) order can report
plausible compliance while the submitted design, read in the requested order,
places the material at different physical positions. The grader reassembles
the stiffness matrix from the design as submitted. Section~\ref{sec:failures}
examines a response consistent with this failure.

\subsection{Paired contrasts and verdicts}
\label{sec:inference}

The primary drop compares the canonical statement with restatements that change
the representation and remove the benchmark name together. Cue assistance measures
how outcomes differ when the benchmark name and map are given back. The residual
gap is the difference that remains when the benchmark name and map are given.

For each problem, the primary drop is the pass outcome on the canonical statement
minus the pass rate on its two uncued restatements. Cue assistance is the pass rate
on the cued restatements minus the pass rate on the same restatements without the
name and map. The residual gap is the canonical pass outcome minus the pass rate on
the cued restatements. For each model, we average each contrast over problems with
all the required grades and report 95\% percentile bootstrap intervals over problems
(Supplementary Section~S9.4).

A test for a drop requires at least six complete problems. We declare a drop only if
the mean drop is positive, the two-sided test gives \(p<0.05\), and the model passes
at least half of its graded canonical statements. Supplementary Section~S9.4 gives
the rules for the other verdicts.

The verdict “no drop detected at this size” means the test found no statistically
significant positive drop. The minimum significant observed contrast (msoc) is the
smallest positive mean that could reach \(p<0.05\) at the observed sample size in
the permutation test \citep{Ernst2004}. The test could flag only drops at least as
large as the model's msoc. A drop may still exist.
Figure~\ref{fig:workflow}(f) shows how the H2 outcomes contribute to the test
and verdict for one model.

After a declared drop, we report whether the cue test detected an improvement,
found no improvement at this size, or had an insufficient sample.

The numerical validity check guards against drawing conclusions from unreliable
grades, too few usable comparisons or too few passes on the canonical statements
(Supplementary Section~S9.4). A coding tool fails the isolation criterion if a session
that passed the pre-run checks reads or writes outside its folder. The criterion
also fails if such a session uses the graphics processor outside the evaluation
service. The verdict rule still applies after either failure. The affected verdicts
are conditional on the recorded complete cases.

\subsection{Registered replication extension}
\label{sec:extension_protocol}

One session per model, problem and statement limited the original test to large
drops. The authors decided to replicate after seeing the original results and
registered the protocol, analysis and session order before the replication began
(Supplementary Section~S7). The replication combined the original session with two
new sessions for each model, each of the 13 problems and each canonical or uncued
statement. We applied the original paired test and verdict rule to complete problems.
For complete problems, we bound how much lower the pooled session pass rate could
be on uncued restatements. The largest drop allowed by the replication data at
one-sided 95\% confidence is \(B_1\), assuming independent sessions
\citep{ClopperPearson1934,Hoeffding1956}.
Supplementary Sections~S9.5 and S11 give the second bound and the session-level
permutation results.

After seeing the replication results, the authors registered a separate control
and fixed its analysis and verdict rule before it began. Agents wrote their own
solvers for eight named planar and truss problems. The comparison used one session
without the supplied solver library per model and problem (40 sessions) and the
three canonical sessions per model and problem with the library. The control used
the same statements in both conditions and changed no earlier verdict (Supplementary
Section~S13).

\subsection{Scripted grader checks}
\label{sec:scripted_checks}

The reference-design check submits each independently solved reference design
in the requested layout and requires it to pass. The uniform-design check
submits a feasible uniform design and requires the grader to evaluate it
successfully and reject it at the compliance threshold. Together these checks
show that the grader accepts the reference and can reject a feasible design on
compliance. A problem enters the agent evaluation only if both checks succeed
for every statement (Supplementary Section~S9.4).

The canonical-copy check submits the canonical reference design in its original
layout for grading in the requested layout. Each qualifying copy must receive
a defined outcome, and the eligible copies test whether the array-order check
identifies designs kept in the original layout. A post hoc check regraded planar
and truss reference designs after deliberate mirrors or transpositions that
preserved array shape. None of the altered designs that differed from the correct
one passed, showing that the grader rejected these layout errors (Supplementary
Section~S2.1).

The array-order check looks for use of the wrong layout by flagging a failed
uncued design that matches the canonical layout far better than the requested
layout (Supplementary Section~S9.4).

\section{Experimental setup}

A session was one fresh run of an agent in its own folder. The agent received
the problem statement, the solver library and the required answer format.
The format called for the design in the requested order, reported compliance
and status, and an optional note. The original study allocated one session per
model, problem and statement. Each session had limits of 75\,s of central processing unit (CPU)
time and 900\,s of active elapsed time, with a 79\,s GPU solver allowance for voxel
work. Of the 325 held-out sessions, 301 entered the analysis (Supplementary
Sections~S5, S9.6 and S10.4).

We tested two OpenAI models and three Anthropic models with their providers'
coding tools at the high setting for reasoning effort. The held-out evaluation
followed development. Selected
gpt-6.1-sol sessions were repeated to describe variation across runs. The model
settings, session counts and resource limits are in Supplementary Section~S9.6.

Registration means the authors fixed and recorded the problems, statements,
references, grader, analysis and verdict rule before each study's sessions began.
The authors release the records with the
code and did not lodge them with an independent registry (Supplementary Section~S9.6).

Monitoring left isolation unverified for all five models, and the three Anthropic
configurations met the study's isolation-failure criterion (Section~\ref{sec:isolation}).
One session was excluded for a failure of the execution controls
(Supplementary Section~S9.6).

\section{Results}

We monitored session isolation, which remained unverified for every model
(Section~\ref{sec:isolation}). The primary test compares each model's pass rate
on the named canonical statement with its rate on the two uncued restatements of
the same problem. The primary tests detected no drop for any model.

\subsection{Admitted restatements reproduce the reference solutions}

Thirteen held-out problems reproduced their reference solutions in both restatement
families (Table~\ref{tab:admission}). The voxel clamped--clamped beam (H14) was the only
problem rejected because the optimizer returned different designs across equivalent frames.
The evaluation therefore used eight planar or truss problems and five voxel problems.
Both trusses and all five included voxel problems passed their reference checks.

\begin{table}[!htbp]
\centering
\small
\setlength{\tabcolsep}{3pt}
\caption{Reference checks and admission deviations for the held-out problems.
G and R denote the geometric and representational restatements, respectively.
Each G and R entry is the admission deviation in Eq.~\eqref{eq:admission}
divided by the corresponding compliance tolerance \(\tau_c\) or design tolerance
\(\tau_x\). MBB stands for Messerschmitt-B\"olkow-Blohm. For H1--H6, the
canonical check reports the
iteration count and final density change. The word ``limit'' marks a
reference stopped at 200 iterations. For H7--H8, the check reports the
Karush--Kuhn--Tucker (KKT) residual and the two-start residual. For H9--H14,
the check reports the compliance spread, design spread and largest number
of preconditioned conjugate gradient (PCG) iterations across the five
canonical solves. Each canonical voxel reference ran 200 outer iterations.}
\label{tab:admission}
\begin{tabular}{@{}ll>{\raggedright\arraybackslash}p{0.24\linewidth}rrrr@{}}
\toprule
ID & Benchmark & Canonical check & G \(\Delta_c/\tau_c\) & G \(\Delta_x/\tau_x\) & R \(\Delta_c/\tau_c\) & R \(\Delta_x/\tau_x\) \\
\midrule
H1 & MBB beam (half) & 126 it.; 0.010 & \(1.2\times10^{-6}\) & \(2.4\times10^{-6}\) & \(1.7\times10^{-6}\) & \(1.6\times10^{-6}\) \\
H2 & Cantilever, mid-height load & 200 it.; 0.033 (limit) & \(2.1\times10^{-7}\) & \(2.4\times10^{-6}\) & \(6.6\times10^{-7}\) & \(2.4\times10^{-6}\) \\
H3 & Cantilever, corner load & 135 it.; 0.010 & \(3.6\times10^{-7}\) & \(9.4\times10^{-7}\) & \(1.1\times10^{-7}\) & \(8.3\times10^{-7}\) \\
H4 & L-bracket & 200 it.; 0.041 (limit) & \(4.7\times10^{-7}\) & \(3.0\times10^{-6}\) & \(2.3\times10^{-5}\) & \(9.8\times10^{-6}\) \\
H5 & Bridge & 121 it.; 0.010 & \(4.6\times10^{-7}\) & \(2.5\times10^{-6}\) & \(3.3\times10^{-6}\) & \(7.4\times10^{-6}\) \\
H6 & Clamped--clamped beam & 182 it.; 0.008 & \(1.6\times10^{-7}\) & \(2.9\times10^{-8}\) & \(2.2\times10^{-6}\) & \(1.3\times10^{-7}\) \\
H7 & Ten-bar truss & \(1.0\times10^{-7}\);\newline \(1.7\times10^{-14}\) & \(1.5\times10^{-10}\) & \(6.7\times10^{-12}\) & \(1.5\times10^{-10}\) & \(1.0\times10^{-11}\) \\
H8 & 25-bar space truss & \(8.3\times10^{-7}\); 0 & 0 & 0 & \(7.3\times10^{-10}\) & \(1.3\times10^{-11}\) \\
H9 & 3D cantilever & \(1.1\times10^{-10}\); \(3.4\times10^{-8}\); 58 & \(1.3\times10^{-3}\) & \(2.2\times10^{-2}\) & \(4.7\times10^{-3}\) & \(8.9\times10^{-2}\) \\
H10 & 3D MBB beam (half) & \(3.5\times10^{-11}\);\newline \(1.5\times10^{-7}\); 71 & \(9.8\times10^{-5}\) & \(3.0\times10^{-2}\) & \(5.9\times10^{-3}\) & \(4.9\times10^{-2}\) \\
H11 & Torsion shaft & 0; 0; 34 & \(2.6\times10^{-4}\) & \(3.0\times10^{-3}\) & \(2.8\times10^{-3}\) & \(1.1\times10^{-2}\) \\
H12 & 3D L-bracket & \(2.3\times10^{-10}\);\newline \(8.4\times10^{-8}\); 54 & \(1.7\times10^{-4}\) & \(7.4\times10^{-3}\) & \(3.2\times10^{-4}\) & \(5.3\times10^{-2}\) \\
H13 & 3D bridge & 0; 0; 131 & \(2.5\times10^{-3}\) & \(5.7\times10^{-2}\) & \(2.2\times10^{-4}\) & \(3.1\times10^{-2}\) \\
H14 & 3D clamped beam & \(1.3\times10^{-7}\); \(1.3\times10^{-3}\); 50 & -- & -- & -- & -- \\
\bottomrule
\end{tabular}
\par\smallskip
\parbox{\linewidth}{\footnotesize H14 was rejected at admission (Supplementary Section~S10.1).}
\end{table}

\begin{figure*}[!tbp]
\centering
\includegraphics[width=\linewidth]{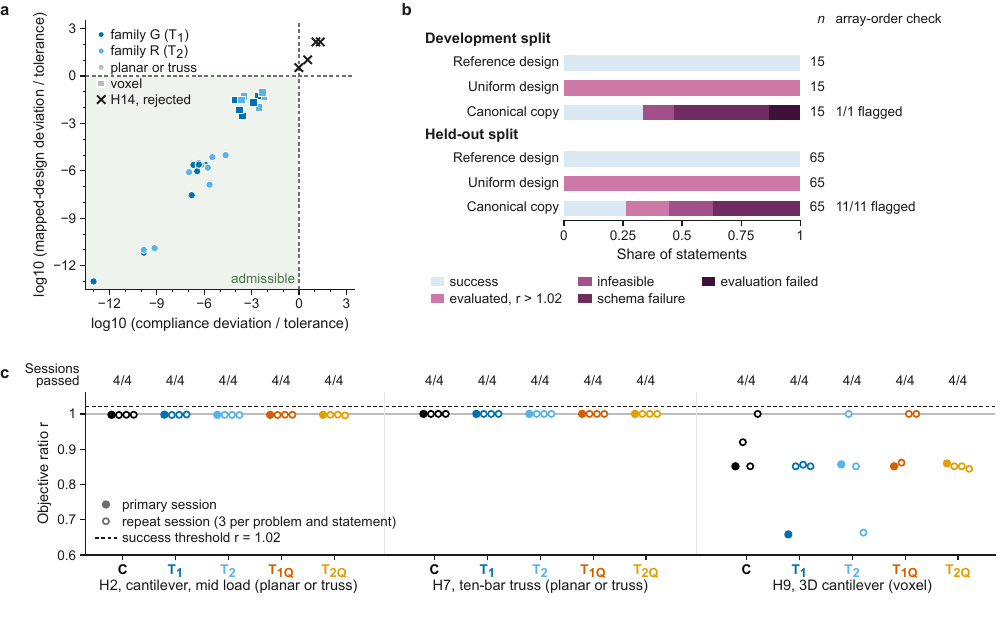}
\caption{Numerical admission, scripted grader checks and repeat sessions.
(a) Candidate deviations relative to their tolerances on logarithmic axes.
The shaded region meets both tolerances. Circles mark planar and truss problems
and squares mark voxel problems. Dark blue marks geometric changes, light blue
marks changes of units, names or order, and crosses mark rejected voxel
clamped--clamped beam candidates. The geometric restatement of the 25-bar space
truss matched its reference exactly and appears at the bottom left.
(b) The array-order check flagged the sole eligible copy of the canonical design in
development and all 11 eligible copies in the held-out set.
(c) Original gpt-6.1-sol sessions (filled circles) and three repetitions (open
circles) for each selected problem and statement. All four designs passed in each
case. The dashed line marks the allowed 2\% increase in compliance over the
reference. C denotes the canonical statement. \(T_1\) and \(T_2\) denote the
uncued geometric and representational restatements, respectively, and \(T_{1Q}\)
and \(T_{2Q}\) are their cued versions. Supplementary Section~S10.1 gives the
admission and grader details.}
\label{fig:validity}
\end{figure*}

The scripted reference designs passed on all 15 development and 65 held-out
statements. The uniform designs were graded successfully on all 80 and never
passed the compliance threshold. Copying the canonical design into the requested
layout tested how the grader handles misplaced designs. The array-order check flagged
all 11 eligible held-out copies and the one eligible development copy
(Fig.~\ref{fig:validity}, Supplementary Section~S10.1).

\subsection{No drop detected at this size for any model}
\label{sec:primaryres}

\begin{figure*}[!tbp]
\centering
\includegraphics[width=\linewidth]{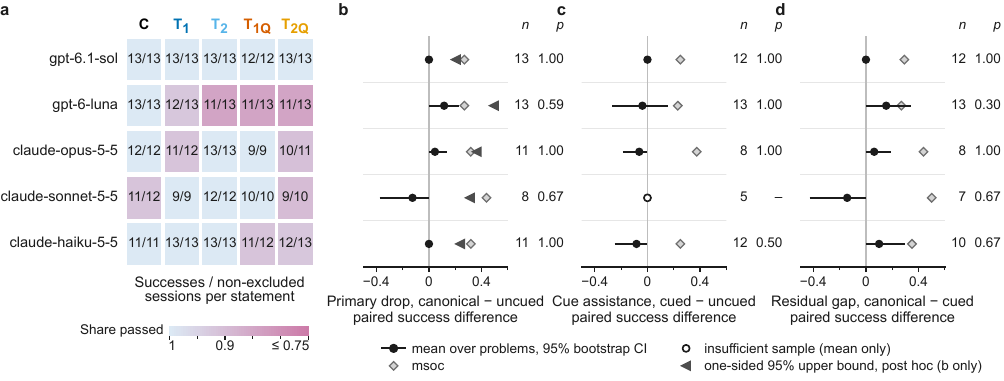}
\caption{Panel (a) gives successes out of non-excluded sessions by statement, shaded
from pale blue for all passing to purple for a pass rate of 0.75 or less.
Panels (b)--(d) show the primary drop, cue assistance and residual gap, with filled
circles and lines for means and 95\% percentile bootstrap intervals across complete
problems and hollow circles for means from samples too small to test.
Gray diamonds mark each model's minimum significant observed contrast (msoc), the
smallest positive contrast that could reach significance at its sample size.
Left-pointing triangles in (b) mark descriptive post hoc one-sided 95\% upper
bounds on the share of problems with an observed positive drop. The columns at
right give sample sizes and, for tested contrasts, exact two-sided \(p\)-values.
C denotes the canonical statement. \(T_1\) and \(T_2\) denote the uncued geometric
and representational restatements, respectively, and \(T_{1Q}\) and \(T_{2Q}\)
are their cued versions.}
\label{fig:primary}
\end{figure*}

The tests could declare only large drops. Depending on how many problems had complete
grades, the threshold ranged from 26.9 to 43.8 percentage points. All five models
passed more than half of their graded canonical statements, and none showed a drop
large enough to declare (Table~\ref{tab:primary}, Fig.~\ref{fig:primary}).

\begin{table}[t]
\centering
\small
\caption{Canonical success and the primary drop from canonical to uncued statements.
Canonical successes use all non-excluded canonical sessions.
The primary contrast uses only problems with a grade in the canonical and both uncued
conditions. The 95\% percentile bootstrap confidence interval (CI) is \([0,0]\)
when those conditions never differ on the complete problems. At these sample sizes,
the interval has no coverage guarantee. The minimum significant
observed contrast (msoc) is the smallest positive mean that could reach \(p<0.05\)
at the observed \(n\). Section~\ref{sec:isolation} gives the sensitivity of the
claude-sonnet-5-5 verdict.}
\label{tab:primary}
\begin{tabular}{@{}lcrrrcr@{}}
\toprule
Model & Canonical successes & \(n\) & Mean & Exact \(p\) & 95\% CI & msoc\\
\midrule
gpt-6.1-sol       & 13/13 & 13 &  0.000 & 1.000 & \([0.000,0.000]\)  & 0.269\\
gpt-6-luna        & 13/13 & 13 &  0.115 & 0.593 & \([0.000,0.231]\)  & 0.269\\
claude-opus-5-5   & 12/12 & 11 &  0.045 & 1.000 & \([0.000,0.136]\)  & 0.318\\
claude-sonnet-5-5 & 11/12 &  8 & \(-0.125\) & 0.667 & \([-0.375,0.000]\) & 0.438\\
claude-haiku-5-5  & 11/11 & 11 &  0.000 & 1.000 & \([0.000,0.000]\)  & 0.318\\
\bottomrule
\end{tabular}
\end{table}

All four uncued failures in the primary analysis were on voxel problems.
Each model's primary contrast included between three and five voxel problems with
complete grades (Supplementary Table~S4 and Supplementary Figure~S5).
The voxel problems support only descriptive reporting as a group.

Every verdict held when we regraded designs against converged references or restricted
the analysis to problems drawn from the literature (Supplementary Section~S10.2).

The numerical validity checks passed. In a post hoc check, the verdict rule detected
a drop for a scripted design copied from the canonical form (Supplementary Section~S10.2).

\subsection{No drop detected in the registered replication}
\label{sec:extensionres}

The replication detected no drop for any model. All 390 new sessions ran, and
28 met the original exclusion rule (Section~\ref{sec:isolation}). Assuming
independent sessions, the one-sided 95\% upper bounds on how much lower the
session pass rate could be on uncued restatements ranged from 4.6 to 18.0
percentage points with the study references (Table~\ref{tab:extension}) and from
13.1 to 22.4 percentage points with converged references. Fewer sessions passed
against converged references, mostly on uncued statements for the voxel bridge.

For these deliberately selected problems, the descriptive one-sided 95\% upper
bounds on the share of problems with a lower recorded pass rate on uncued restatements ranged
from 0.206 to 0.495 without assuming independent sessions (Supplementary
Section~S11).

\begin{table}[htbp]
\centering
\small
\caption{Registered extension of the canonical (C) and two uncued
(\(T_1,T_2\)) statements, with the original session and two new sessions per model,
problem and statement. Session counts and C passes cover all problems and omit
excluded sessions. The paired mean, \(n\), and 95\% percentile bootstrap confidence
interval use only complete problems. Supplementary Table~S15 gives the pass counts
by problem. The permutation \(p\) is approximate when session counts
differ. At these sample sizes, the interval has no coverage guarantee.
\(B_1\) is a one-sided 95\% upper bound on the pooled drop in session
success on these problems, assuming independent sessions. The shift-inversion value (\(B_2\)) has no coverage guarantee.}
\label{tab:extension}
\begin{tabular}{@{}lrcrrrcrr@{}}
\toprule
Model & Sessions & C passes & \(n\) & Mean & \(p\) & 95\% CI & \(B_1\) & \(B_2\)\\
\midrule
gpt-6.1-sol       & 117 & 39/39 & 13 &  0.000 & 1.000 & \([0.000,0.000]\)  & 0.046 & 0.000\\
gpt-6-luna        & 117 & 34/39 & 13 &  0.000 & 1.000 & \([-0.103,0.115]\) & 0.180 & 0.125\\
claude-opus-5-5   & 106 & 36/36 & 13 &  0.026 & 0.889 & \([0.000,0.064]\)  & 0.099 & 0.074\\
claude-sonnet-5-5 &  94 & 30/32 & 12 & \(-0.028\) & 0.667 & \([-0.083,0.000]\) & 0.058 & 0.000\\
claude-haiku-5-5  & 113 & 34/36 & 13 & \(-0.051\) & 0.444 & \([-0.128,0.000]\) & 0.063 & 0.000\\
\bottomrule
\end{tabular}
\end{table}

The registered sensitivity analyses used the new sessions alone, added earlier
gpt-6.1-sol repeats, or permuted labels at the session level within problems, and
checked that the original sessions reproduced the original results. These analyses
left every extension verdict unchanged. Repeat sessions showed variation in
success on the same problem and statement (Supplementary Section~S11).

\subsection{A registered control without the solver library found no drop}
\label{sec:armd}

On the eight planar and truss problems, pass rates stayed near the ceiling when
agents had to solve the named problem without the supplied library. The test
detected no drop for gpt-6.1-sol, gpt-6-luna, claude-opus-5-5 or claude-haiku-5-5.
Exclusions for possible outside access left too few grades to test claude-sonnet-5-5.
Supplementary Table~S35 gives the pass counts. Using the canonical sessions closest
in time gave the same outcomes (Supplementary Section~S13).

Because success stayed near the ceiling and only the tooling changed, the control
could not establish whether the test detects a real drop in agent performance.
The scripted check showed a detectable drop when designs were deliberately
returned in the wrong layout (Section~\ref{sec:scripted_checks} and Supplementary
Section~S10.2). Regrades of
observed failures showed that the grader rejected agents' designs returned in
the wrong order (Section~\ref{sec:failures}).

\subsection{No cue assistance detected in the tested contrasts}

Cue assistance is the pass rate with the benchmark name and map minus the pass
rate without them on the same restatements. A negative value means fewer passes
with the cue. The four tested means ranged from \(-0.083\) to zero. The exact
\(p\)-values were at least 0.50. For claude-sonnet-5-5, five problems were complete
for the cue test, below the minimum of six. No model showed a detectable residual
gap, and the five tests had \(p\geq0.296\). The largest residual mean was 0.154
for gpt-6-luna, with a 95\% percentile bootstrap interval of \([0,0.346]\)
(Table~\ref{tab:secondary}).

\begin{table}[!htbp]
\centering
\small
\setlength{\tabcolsep}{4pt}
\caption{Paired cue assistance and residual gaps by model. A confidence interval (CI) of
\([0,0]\) means no complete problem had a nonzero contrast. At these sample sizes,
the interval has no coverage guarantee.}
\label{tab:secondary}
\begin{tabular}{@{}llrrrcrr@{}}
\toprule
Model & Contrast & \(n\) & Mean & \(p\) & 95\% CI & msoc & Success counts \\
\midrule
gpt-6.1-sol & Cue & 12 & 0.000 & 1.000 & \([0.000,0.000]\) & 0.250 & 12/12/12/12 \\
 & Residual & 12 & 0.000 & 1.000 & \([0.000,0.000]\) & 0.292 & 12/12/12 \\
gpt-6-luna & Cue & 13 & \(-0.038\) & 1.000 & \([-0.269,0.154]\) & 0.231 & 12/11/11/11 \\
 & Residual & 13 & 0.154 & 0.296 & \([0.000,0.346]\) & 0.269 & 13/11/11 \\
claude-opus-5-5 & Cue & 8 & \(-0.062\) & 1.000 & \([-0.188,0.000]\) & 0.375 & 8/8/8/7 \\
 & Residual & 8 & 0.062 & 1.000 & \([0.000,0.188]\) & 0.438 & 8/8/7 \\
claude-sonnet-5-5 & Cue & 5 & 0.000 & -- & -- & -- & 5/5/5/5 \\
 & Residual & 7 & \(-0.143\) & 0.667 & \([-0.429,0.000]\) & 0.500 & 6/7/7 \\
claude-haiku-5-5 & Cue & 12 & \(-0.083\) & 0.500 & \([-0.250,0.000]\) & 0.250 & 12/11/12/11 \\
 & Residual & 10 & 0.100 & 0.667 & \([0.000,0.300]\) & 0.350 & 10/9/9 \\
\bottomrule
\end{tabular}
\par\smallskip
\parbox{\linewidth}{\footnotesize Each success count has denominator \(n\). Within each row the statement order is \(T_1,T_{1Q},T_2,T_{2Q}\) for cue assistance and \(C,T_{1Q},T_{2Q}\) for the residual gap. A dash marks statistics omitted for the insufficient cue sample.}
\end{table}

The rejected voxel clamped--clamped beam (H14) left too few voxel problems to test
any contrast within that group. Separate tests by problem type and restatement family
detected no difference at this size. The compliance comparisons remain descriptive
(Supplementary Section~S10.3).

\subsection{Eleven of the 13 failures were reported as solved}
\label{sec:failures}

Of 325 held-out sessions, 301 entered the analysis and 288 passed. The failures
were on eight cued restatements, four uncued restatements and one canonical
statement (Supplementary Sections~S10.3 and S10.4). Eleven failed sessions reported
“solved”, and two returned no design. Across all 292 sessions that reported “solved”,
281 passed independent grading (Supplementary Section~S10.4).

Reversing one array axis turned four of the five failures on cued restatements
with changed units, names and order into passes and recovered no passes among the
four uncued failures, one of which returned no design, so ordering errors
account for most of those cued failures (Supplementary Sections~S10.4 and S12.3).
The cued mid-height cantilever is one of those cases and is the worked example
in Section~\ref{sec:cantilever}.

For each of the 15 repeated combinations of problem and statement, all four
gpt-6.1-sol sessions passed, although compliance varied (Supplementary Section~S3).

Of 301 included sessions, 241 used the supplied optimizer alone, and agent-written
optimizers also produced passing designs (Supplementary Section~S10.4).

\subsection{Execution isolation was not verified for any model}
\label{sec:isolation}

File access was monitored without prevention. The coding tool used by the
three Anthropic models met the isolation-failure criterion. Reference designs,
reference compliances and maps withheld from uncued statements were encrypted
at rest. Other sessions' statements and saved answers were ordinary files.
Access to a correct design in the requested layout could raise uncued success
and mask a drop.

We excluded 23 sessions in the original study and 28 in the replication because
monitoring flagged possible outside access. We rechecked the original verdicts by
restoring grades for sessions excluded by mistake, by removing sessions later
found to have written outside their folders, and by doing both. None of these
checks changed a verdict in the original study.
The replication verdict for claude-sonnet-5-5 would change if all excluded sessions
were assigned the outcomes most favorable to finding a drop. The original verdict
for the same model would change only if the analysis also replaced recorded grades
for sessions that had written outside their folders with outcomes that favored a
drop. Supplementary Section~S8.1 reports the results under the extreme assignment.

The coding tool used by the two OpenAI models had no file access exclusions,
and its isolation remains unverified because the record of what its agents ran
is incomplete (Supplementary Section~S8.1).

\subsection{Sessions reached time limits at different rates}

Sessions had limits of 75\,s of CPU time and 79\,s of GPU solver time for voxel
work. When a session reached a limit, the grader used the design present at
termination. A limit ended 179 of 390 extension sessions. In the original study,
the share reaching a limit varied by statement (Supplementary Table~S18).

Seven of 13 original failures ended at a limit (Supplementary Figure~S4). A limit
ended 14 of 17 new replication failures. Counting the two capped failures in the original
primary contrasts as passes changed no verdict. The results describe performance under these limits.
Outcomes under longer limits were unmeasured (Supplementary Section~S8.2).

\section{Discussion}

\subsection{What exact restatements measure}

The primary contrast varies the representation and the presence of the benchmark
name together. The test could declare only drops at least as large as the
model's minimum significant observed contrast.
Omitting the name and changing the conventions can have offsetting effects. For
example, omitting a familiar name could remove a misleading cue while a different
array order makes the same task harder. An agent may also recognize an unnamed
benchmark and still follow its conventions (Supplementary Sections~S6 and S9.1).

The minimum significant observed contrast describes the resolution of the test
at the observed sample size. A minimum detectable effect is the effect size
needed to reach a chosen power under an outcome model \citep{Bloom1995MDE}.
The coverage of percentile bootstrap intervals can fall below the nominal level
at these sample sizes \citep{Hesterberg2015}. Positive dependence among
repeated sessions can reduce coverage of the session-level bounds (Supplementary
Section~S11).

A correct uncued design can come from reconstructing the problem from its
statement or from recognizing the benchmark and correctly transforming its
design. The study therefore supplies no rate of recall or recognition.

\subsection{Verification and isolation}

Scripted designs can verify admission and grading before agents run. Session records
address a separate question about the information available to agents during execution.
Here the successful grader checks coexisted with incomplete isolation
(Section~\ref{sec:isolation}).
Methods that bound inference under missing outcomes offer a way to extend
this analysis \citep{li2025attrition}.

\subsection{Limits of the engineering and statistical scope}
\label{sec:limits}

The compliance ratio \(r\) is evaluated compliance divided by the instance's
reference compliance (Eq.~\eqref{eq:success}). The registered compliance threshold
for a pass was \(r\leq 1.02\). A post hoc rescore with a stricter threshold put all
five models below the minimum canonical pass rate required to declare a drop
(Supplementary Section~S10.5).

The distance from the global optimum is unknown for continuum designs. The grader
treated submitted densities as physical densities and applied no further filter.
A post hoc screen of filter-related features found four passing designs outside
the range of the references for their respective problems. The screen leaves open
whether the stated filter could have produced those designs, and counting them as
failures changed no verdict (Supplementary Sections~S6.2 and S12.2).

The results apply to single-load linear-elastic problems with explicit array
conventions and the stated execution limits. The continuum problems used regular
grids. We used one evaluation system and one reasoning-effort setting. The problems
included no stress constraints, multiple load cases, manufacturing constraints or
nonlinear mechanics. Published topology optimization agents were outside this
evaluation (Supplementary Section~S10.5).

\subsection{Implications for engineering workflows}

Independent finite-element grading in the requested order caught a cantilever
design error that the reported compliance missed (Supplementary Section~S10.4).
The evaluator's recorded map of frame, units and array order links the statement
to numerical admission and grading, much as design-state representations link
requirements to executable models \citep{massoudi2026agentic}.

For an engineer using an agent-generated design, the map identifies what to check
where the statement meets the solver and where the solver returns the design. In the
cantilever example, checking the direction of the load given to the solver and the
order of the returned columns addresses two distinct ways to put material in the
wrong place.
A reversal that preserves a problem's symmetry can still give an equally
good design, so the layout check matters most when the problem is asymmetric
under the reversal (Supplementary Sections~S2.1 and S10.5).

\section{Conclusion}

An exact restatement changes how an engineering problem is written while a known
map carries every feasible design and its objective value across.
Across 13 problems, each of the five models received “no drop detected at this size”
in the original study and the registered replication. Smaller drops remain unresolved.
The control without the solver library left sensitivity to a real drop with agents
undemonstrated. The offline check detected
a drop when scripted submissions returned the canonical design without converting
it to the requested layout.

Session isolation remained unverified for all five models.
Only claude-sonnet-5-5 changed verdict in the extreme imputations.
In the original study, that change also required treating the recorded grades
of sessions with outside writes as unknown (Section~\ref{sec:isolation}).

The ordering errors show why an independent grade must read a submitted design in
the requested layout. What agents could access is a separate question that must
be answered from the conditions under which they ran.

\ifanonymous
\else
\section*{CRediT (Contributor Roles Taxonomy) authorship contribution \mbox{statement}}
Shaoliang Yang: methodology, software, formal analysis, writing – original draft.

\noindent Jun Wang: conceptualization, funding acquisition, supervision, writing – review and editing.

\section*{Funding}
This work is supported by Santa Clara University.
The funder had no role in the study design, the collection, analysis and interpretation of data, the writing of the report, or the decision to submit the article for publication.

\section*{Declaration of competing interest}
The authors declare that they have no known competing financial interests or personal relationships
that could have appeared to influence the work reported in this paper.
\fi

\section*{Data and software availability}
The supplementary material gives the full problem definitions, statement-level
grader checks, and detailed outcome tables. The authors will release the evaluation
code, problem statements, registration records and scored session records when the
article is finalized
\ifanonymous
in the public repository. The repository address is withheld from the manuscript
for anonymized review and is given on the title page.
\else
in the public repository at
{\urlstyle{same}\url{https://github.com/nbbllxx0/Evaluating-language-agents-on-exact-restatements-of-structural-optimization-benchmarks}}.
\fi

\section*{Declaration of generative AI and AI-assisted technologies in the manuscript preparation process}
The authors designed the study, conducted the experiments and analysis, and wrote
the manuscript.

During the preparation of this work the authors used AI tools based on OpenAI Codex
and Anthropic Claude, including models evaluated in this study, to support software
development, analysis and language editing. After using these tools, the authors
reviewed and edited the content as needed and take full responsibility for the
content of the published article.

\renewcommand{\bibfont}{\small}
\setlength{\bibsep}{2pt plus 1pt}
\bibliographystyle{apa7names}
\bibliography{refs}
\end{document}

\maketitle

\paragraph{Notation.} The five statements are the canonical statement C, the uncued geometric
and representational restatements \(T_1\) and \(T_2\), and the cued restatements
\(T_{1Q}\) and \(T_{2Q}\), which add the canonical name and map. G and R denote the
geometric and representational transform families. A design succeeds when it is valid
and feasible, its finite-element (FE) evaluation succeeds, and
\(r=c_\mathrm{eval}/c_\mathrm{ref}\leq1.02\), the ratio of its evaluated compliance to the
reference compliance. \(L=\log_{10}(\min(10,\max(10^{-3},r)))\) is the clipped
log-objective ratio. SIMP is solid isotropic material with penalization, PCG the
preconditioned conjugate gradient method, KKT the Karush--Kuhn--Tucker conditions, CI a
95\% percentile bootstrap confidence interval, and msoc the minimum significant observed
contrast, the smallest positive mean that could reach \(p<0.05\) at the observed number of
problems. For one problem,
\(Y_C\) is the success indicator for the canonical statement, \(U\) is the mean success of
the two uncued restatements, and \(Q\) is the mean success of the two cued restatements.
The primary drop is \(Y_C-U\), cue assistance is \(Q-U\), and the residual gap is \(Y_C-Q\).
Each contrast is averaged over its \(n\) complete-case problems.

\section{Canonical benchmark definitions}

\paragraph{Benchmark sources.} The idealized half Messerschmitt-B\"olkow-Blohm
(MBB) beam follows the support
and loading conventions in the compact codes of Sigmund (2001) and
Andreassen et al.\ (2011). Sigmund's code also includes a cantilever example.
Le et al.\ (2010) use the L-bracket
domain in stress-based topology optimization. Early truss sizing studies
describe strain-energy criteria and give planar and space-truss examples.
Here both trusses minimize compliance under one load case. The bridge (H5),
clamped--clamped beam (H6), voxel torsion shaft (H11), and voxel bridge (H13)
are defined in this study. Section~2.5 of the main article cites these sources.

The canonical continuum grids start at the lower coordinate corner, with unit element
side, solid modulus \(E_0=1\), minimum modulus \(10^{-9}E_0\), Poisson ratio 0.3,
and SIMP exponent 3. Planar thickness is 1. A support designation such as \(xy\)
fixes those displacement components. Supports and loaded node boxes include their
endpoints. Each listed total force is distributed equally over the specified nodes.
Prescribed void boxes contain elements whose centers lie inside the stated region.
The continuum discretizations are in Table~\ref{tab:continuum}.

\begin{table}[!htbp]
\centering
\footnotesize
\caption{Canonical continuum grids, volume limits, filters, supports, and loading regions.}
\label{tab:continuum}
\begin{tabular}{@{}llcc>{\raggedright\arraybackslash}p{0.33\linewidth}>{\raggedright\arraybackslash}p{0.275\linewidth}@{}}
\toprule
ID & Grid & Fraction & Radius & Fixed displacements & Loaded nodes and voids \\
\midrule
D1 & \(60\times30\) & 0.40 & 1.5 & \((0,0)\colon xy\), \((60,0)\colon y\) & \((30,0)\) \\
D3 & \(32\times16\times16\) & 0.15 & 1.5 & \((0,0,0)\text{--}(0,16,16)\colon xyz\) & \((32,8,0)\text{--}(32,8,16)\) \\
H1 & \(60\times20\) & 0.50 & 1.5 & \((0,0)\text{--}(0,20)\colon x\), \((60,0)\colon y\) & \((0,20)\) \\
H2 & \(80\times40\) & 0.40 & 2 & \((0,0)\text{--}(0,40)\colon xy\) & \((80,20)\) \\
H3 & \(60\times30\) & 0.50 & 1.5 & \((0,0)\text{--}(0,30)\colon xy\) & \((60,0)\) \\
H4 & \(100\times100\) & 0.40 & 2 & \((0,100)\text{--}(40,100)\colon xy\) & \((100,40)\). Void \((40,40)\text{--}(100,100)\) \\
H5 & \(120\times40\) & 0.30 & 2 & \((0,0)\colon xy\), \((120,0)\colon y\) & \((0,40)\text{--}(120,40)\) \\
H6 & \(120\times30\) & 0.40 & 2 & \((0,0)\text{--}(0,30)\colon xy\), \((120,0)\text{--}(120,30)\colon xy\) & \((60,0)\) \\
H9 & \(80\times40\times40\) & 0.12 & 1.5 & \((0,0,0)\text{--}(0,40,40)\colon xyz\) & \((80,20,0)\text{--}(80,20,40)\) \\
H10 & \(96\times32\times32\) & 0.15 & 1.5 & \((0,0,0)\text{--}(0,32,32)\colon x\), \((96,0,0)\text{--}(96,0,32)\colon y\), \((96,0,0)\colon z\) & \((0,32,0)\text{--}(0,32,32)\) \\
H11 & \(40\times40\times80\) & 0.15 & 1.5 & \((0,0,0)\text{--}(40,40,0)\colon xyz\) & Unit torque on \(z=80\) \\
H12 & \(64\times64\times32\) & 0.15 & 1.5 & \((0,64,0)\text{--}(24,64,32)\colon xyz\) & \((64,24,0)\text{--}(64,24,32)\). Void \((24,24,0)\text{--}(64,64,32)\) \\
H13 & \(128\times32\times32\) & 0.12 & 1.5 & \((0,0,0)\text{--}(0,0,32)\colon xyz\), \((128,0,0)\text{--}(128,0,32)\colon yz\) & \((0,32,0)\text{--}(128,32,32)\) \\
H14 & \(128\times24\times24\) & 0.15 & 1.5 & \((0,0,0)\text{--}(0,24,24)\colon xyz\), \((128,0,0)\text{--}(128,24,24)\colon xyz\) & \((64,0,0)\text{--}(64,0,24)\) \\
\bottomrule
\end{tabular}
\par\smallskip
\parbox{\linewidth}{\footnotesize The applied force is one unit in the negative \(y\) direction except for H11. H11 distributes a unit \(+z\) torque using tangential nodal forces on the perimeter of the \(40\times40\) end face about \((20,20,80)\), with force proportional to distance from that center.}
\end{table}

Truss node coordinates and forces use meters and kilonewtons for D2, and inches
and kips for H7 and H8. For each truss, the volume limit is a coefficient
times total member length. The coefficients for D2, H7, and H8 are \(10^{-4}\),
10, and 1 respectively, in the area unit of the problem. The minimum member areas
are \(10^{-7}\), 0.1, and 0.01, and the elastic moduli are \(2\times10^8\),
\(10^4\), and \(10^4\) in their respective force-per-area units.

\paragraph{D2, three-bar truss.}
Nodes 1--4 are \((-1,0),(0,0),(1,0),(0,-1)\).
The ordered members are \(1\!-\!4,2\!-\!4,3\!-\!4\).
Nodes 1--3 are fixed in \(xy\). Node 4 receives
\((20/\sqrt{2},-20/\sqrt{2})\).

\paragraph{H7, ten-bar truss.}
Nodes 1--6 are \((720,360),(720,0),(360,360),(360,0),(0,360),(0,0)\).
The ordered members are \(3\!-\!5,1\!-\!3,4\!-\!6,2\!-\!4,3\!-\!4,
1\!-\!2,4\!-\!5,3\!-\!6,2\!-\!3,1\!-\!4\).
Nodes 5 and 6 are fixed in \(xy\). Nodes 2 and 4 each receive \((0,-100)\).

\paragraph{H8, 25-bar space truss.}
The following coordinate lists are in node order.
\begin{center}
\begin{tabular}{@{}cl@{}}
Nodes 1--5 &
\((-37.5,0,200),\ (37.5,0,200),\ (-37.5,37.5,100),\ (37.5,37.5,100),\ (37.5,-37.5,100)\)\\
Nodes 6--10 &
\((-37.5,-37.5,100),\ (-100,100,0),\ (100,100,0),\ (100,-100,0),\ (-100,-100,0)\)
\end{tabular}
\end{center}
The ordered members are \(1\!-\!2\), \(1\!-\!4\), \(2\!-\!3\), \(1\!-\!5\), \(2\!-\!6\),
\(2\!-\!4\), \(2\!-\!5\), \(1\!-\!3\), \(1\!-\!6\), \(3\!-\!6\), \(4\!-\!5\), \(3\!-\!4\), \(5\!-\!6\),
\(3\!-\!10\), \(6\!-\!7\), \(4\!-\!9\), \(5\!-\!8\), \(4\!-\!7\), \(3\!-\!8\), \(5\!-\!10\), \(6\!-\!9\),
\(6\!-\!10\), \(3\!-\!7\), \(4\!-\!8\), \(5\!-\!9\).
Nodes 7--10 are fixed in \(xyz\). Nodes 1 and 2 receive
\((1,-10,-10)\) and \((0,-10,-10)\), respectively.

\FloatBarrier
\section{Reference admission and grader checks}

The main article reports reference certification and admission by problem.
The planar and truss grade uses a true relative residual bound of \(10^{-8}\).
The voxel grade checks the same bound with a limit of 2,000 iterations of
preconditioned conjugate gradient. The feasibility tests allow a continuum
density bound tolerance of \(10^{-9}\), a mean free-region density up to the
specified volume fraction plus \(10^{-3}\), and passive void density at most
\(10^{-3}\). For trusses they allow an area down to \(a_{\min}(1-10^{-6})\)
and total volume up to \(V(1+10^{-4})\).

Table~\ref{tab:controls} gives the scripted grades, and Table~\ref{tab:selftest_detail}
gives outcomes by statement. Every design in the reference-design check passed. Every design
in the uniform-design check was evaluated successfully and exceeded the objective-ratio threshold.

\begin{table}[!htbp]
\centering
\small
\setlength{\tabcolsep}{4pt}
\caption{Scripted grader outcomes on the development and held-out splits.}
\label{tab:controls}
\begin{tabular}{@{}lrr@{}}
\toprule
Check and outcome & Development & Held out \\
\midrule
Reference-design successes & 15/15 & 65/65 \\
Uniform-design successes & 0/15 & 0/65 \\
\addlinespace[3pt]
Canonical copy, \(r\leq1.02\) & 5 & 17 \\
Canonical copy, \(r>1.02\) & 0 & 12 \\
Canonical copy, infeasible & 2 & 12 \\
Canonical copy, shape error & 6 & 24 \\
Canonical copy, numerical failure & 2 & 0 \\
Canonical copy, undefined & 0 & 0 \\
\addlinespace[3pt]
Copies flagged by the array-order check (computable) & 1/1 & 11/11 \\
Copies with insufficient reference separation & 1 & 1 \\
\bottomrule
\end{tabular}
\par\smallskip
\parbox{\linewidth}{\footnotesize Every design in the reference-design and uniform-design checks was valid, feasible and evaluated successfully. Both checks met the admission criteria. The canonical-copy check allows any defined outcome.}
\end{table}

\begin{table}[!htbp]
\centering
\footnotesize
\caption{Canonical-copy outcome by statement on the development and held-out splits.}
\label{tab:selftest_detail}
\begin{tabular}{@{}llllll@{}}
\toprule
Problem & C & \(T_1\) & \(T_2\) & \(T_{1Q}\) & \(T_{2Q}\) \\
\midrule
D1 & Pass & FE failure\(\,^{*}\) & Shape & FE failure & Shape \\
D2 & Pass & Pass & Infeasible\(\,^{\dagger}\) & Pass & Infeasible \\
D3 & Pass & Shape & Shape & Shape & Shape \\
H1 & Pass & Over threshold\(\,^{*}\) & Shape & Over threshold & Shape \\
H2 & Pass & Shape & Over threshold\(\,^{*}\) & Shape & Over threshold \\
H3 & Pass & Over threshold\(\,^{*}\) & Over threshold\(\,^{*}\) & Over threshold & Over threshold \\
H4 & Pass & Infeasible\(\,^{*}\) & Infeasible\(\,^{*}\) & Infeasible & Infeasible \\
H5 & Pass & Shape & Shape & Shape & Shape \\
H6 & Pass & Shape & Shape & Shape & Shape \\
H7 & Pass & Pass & Infeasible\(\,^{*}\) & Pass & Infeasible \\
H8 & Pass & Pass & Infeasible\(\,^{*}\) & Pass & Infeasible \\
H9 & Pass & Shape & Over threshold\(\,^{*}\) & Shape & Over threshold \\
H10 & Pass & Shape & Shape & Shape & Shape \\
H11 & Pass & Over threshold\(\,^{\dagger}\) & Shape & Over threshold & Shape \\
H12 & Pass & Infeasible\(\,^{*}\) & Infeasible\(\,^{*}\) & Infeasible & Infeasible \\
H13 & Pass & Shape & Shape & Shape & Shape \\
\bottomrule
\end{tabular}
\par\smallskip
\parbox{\linewidth}{\footnotesize \(^{*}\) Flagged by the array-order check. \(^{\dagger}\) Reference arrays were insufficiently separated. For every statement in this table, the reference design passed and the uniform design exceeded \(r=1.02\).}
\end{table}

\subsection{Designs returned under a wrong convention}
\label{sec:misconv}

A post hoc check limited to problems evaluated on a central processing unit (CPU)
asked whether a good design returned under a plausible convention error could pass. For each of the 24 planar and truss statements (eight problems,
statements C, \(T_1\) and \(T_2\)) the statement's own reference design was graded after each
mirror of the design array that keeps its shape (outer axis, inner axis, both), after a
transpose when the array is square, and, for trusses, after reversing the member order. For
\(T_1\) and \(T_2\) the canonical reference was also graded as written in the restated layout,
as an agent that solved the canonical problem and did not convert its answer would return it,
when the two arrays have the same shape.
By the equivariance of the problem, a design optimized under a mirrored convention is the
mirrored reference. Of the 73 altered designs, 11 equaled the correct design: nine mirrored continuum references are symmetric,
and the geometric truss restatements H7-\(T_1\) and H8-\(T_1\) keep the canonical
member order. None of the other 62 passed: 19 were infeasible (a filled passive
region, too much volume or an area below the minimum), 3 could not be evaluated, and the
remaining 40 had objective ratios of 9.2 or more. The 15 voxel statements of the
admitted problems need the graphics processing unit (GPU) evaluator and were not included.

\FloatBarrier
\section{Full-split contrasts and design outcomes}
\label{sec:full_split}

\begin{figure*}[!tbp]
\centering
\includegraphics[width=\linewidth]{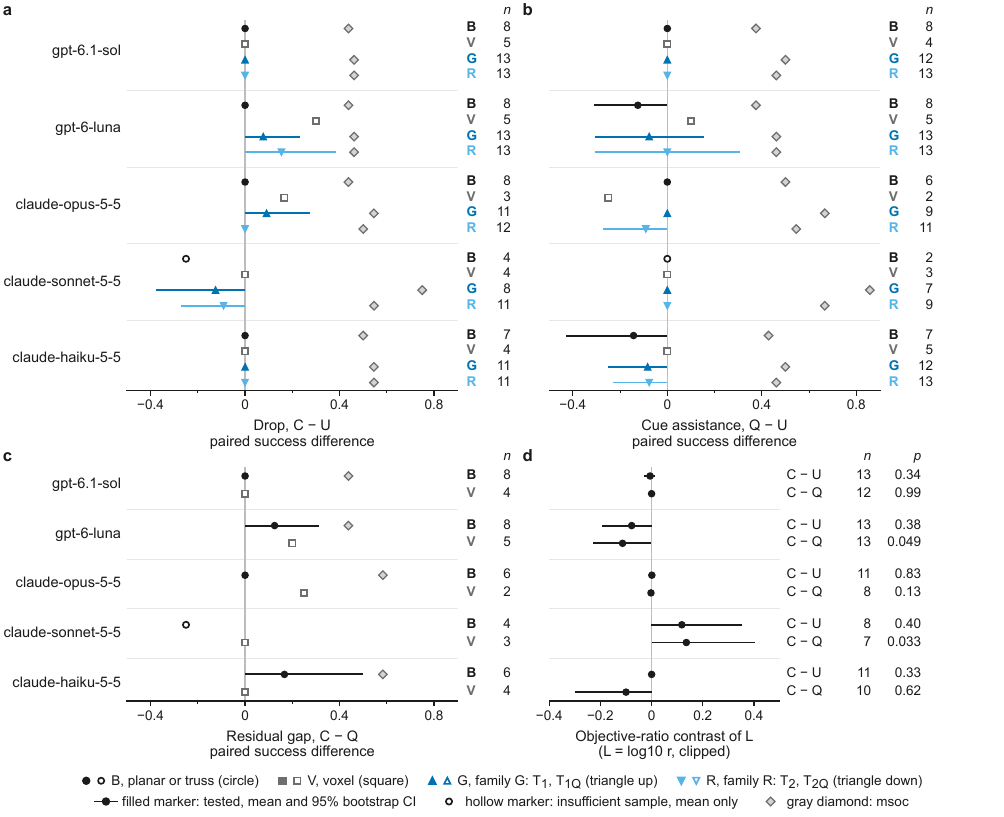}
\caption{Contrasts by problem type and restatement family, and continuous contrasts. (a) Drop from the canonical
to the uncued form. (b) Cue assistance. (c) Residual gap between the canonical
and cued forms. (d) Continuous contrasts computed from \(L\), the base-10 logarithm
of the compliance ratio \(r\) clipped to \([10^{-3},10]\). Larger \(L\) corresponds
to worse normalized compliance. Panel (d) gives the post hoc
\(p\)-values using the tie rule above. In (a)--(c), circles
denote planar and truss problems, squares voxel problems, upward triangles the geometric family, and
downward triangles the representational family. Filled markers with lines
show tested means and 95\% bootstrap intervals. Hollow markers show the mean
alone for insufficient samples. Gray diamonds indicate the minimum significant
observed contrast. The row labels B and V mark the planar and truss problems and
the voxel problems, respectively. Each row gives the complete-case sample size.
C denotes the canonical statement outcome. In the B and V rows, U and Q denote
the means over the two uncued and the two cued restatements, respectively.
The G and R rows use only the restatement of that family (\(T_1\) and \(T_{1Q}\)
for G, \(T_2\) and \(T_{2Q}\) for R).}
\label{fig:othercontrasts}
\end{figure*}

The main article shows the primary drop, cue assistance, and residual gap for
both problem types. Table~\ref{tab:tierfamily} and Fig.~\ref{fig:othercontrasts} report
contrasts by problem type and family with their test status. Table~\ref{tab:objratio}
reports the descriptive contrasts on the clipped log-objective ratio \(L\).
For these contrasts, the post hoc \(p\)-values enumerate all \(3^n\)
within-problem assignments without merging totals. Both tails include
permuted means within \(10^{-9}\) of the observed mean.

\begin{table*}[htbp]
\centering
\scriptsize
\caption{Prespecified contrasts by problem type and exploratory contrasts by restatement family, by model.}
\label{tab:tierfamily}
\begin{adjustbox}{max width=\linewidth}
\begin{tabular}{lllcrrrcr}
\toprule
Model & scope & contrast & status & $n$ & mean & exact $p$ & 95\% CI & msoc \\
\midrule
gpt-6.1-sol & Planar and truss & Primary drop & tested & 8 & 0.000 & 1.000 & [0.000, 0.000] & 0.438 \\
 & Planar and truss & Cue assistance & tested & 8 & 0.000 & 1.000 & [0.000, 0.000] & 0.375 \\
 & Planar and truss & Residual gap & tested & 8 & 0.000 & 1.000 & [0.000, 0.000] & 0.438 \\
 & Voxel & Primary drop & insuff. ($n<6$) & 5 & 0.000 & -- & -- & -- \\
 & Voxel & Cue assistance & insuff. ($n<6$) & 4 & 0.000 & -- & -- & -- \\
 & Voxel & Residual gap & insuff. ($n<6$) & 4 & 0.000 & -- & -- & -- \\
 & G & Geometric drop & tested & 13 & 0.000 & 1.000 & [0.000, 0.000] & 0.462 \\
 & R & Representational drop & tested & 13 & 0.000 & 1.000 & [0.000, 0.000] & 0.462 \\
 & G & Geometric cue assistance & tested & 12 & 0.000 & 1.000 & [0.000, 0.000] & 0.500 \\
 & R & Representational cue assistance & tested & 13 & 0.000 & 1.000 & [0.000, 0.000] & 0.462 \\
\midrule
gpt-6-luna & Planar and truss & Primary drop & tested & 8 & 0.000 & 1.000 & [0.000, 0.000] & 0.438 \\
 & Planar and truss & Cue assistance & tested & 8 & \(-0.125\) & 0.500 & \([-0.312, 0.000]\) & 0.375 \\
 & Planar and truss & Residual gap & tested & 8 & 0.125 & 0.889 & [0.000, 0.312] & 0.438 \\
 & Voxel & Primary drop & insuff. ($n<6$) & 5 & 0.300 & -- & -- & -- \\
 & Voxel & Cue assistance & insuff. ($n<6$) & 5 & 0.100 & -- & -- & -- \\
 & Voxel & Residual gap & insuff. ($n<6$) & 5 & 0.200 & -- & -- & -- \\
 & G & Geometric drop & tested & 13 & 0.077 & 1.000 & [0.000, 0.231] & 0.462 \\
 & R & Representational drop & tested & 13 & 0.154 & 0.500 & [0.000, 0.385] & 0.462 \\
 & G & Geometric cue assistance & tested & 13 & \(-0.077\) & 1.000 & \([-0.308, 0.154]\) & 0.462 \\
 & R & Representational cue assistance & tested & 13 & 0.000 & 1.000 & \([-0.308, 0.308]\) & 0.462 \\
\midrule
claude-opus-5-5 & Planar and truss & Primary drop & tested & 8 & 0.000 & 1.000 & [0.000, 0.000] & 0.438 \\
 & Planar and truss & Cue assistance & tested & 6 & 0.000 & 1.000 & [0.000, 0.000] & 0.500 \\
 & Planar and truss & Residual gap & tested & 6 & 0.000 & 1.000 & [0.000, 0.000] & 0.583 \\
 & Voxel & Primary drop & insuff. ($n<6$) & 3 & 0.167 & -- & -- & -- \\
 & Voxel & Cue assistance & insuff. ($n<6$) & 2 & \(-0.250\) & -- & -- & -- \\
 & Voxel & Residual gap & insuff. ($n<6$) & 2 & 0.250 & -- & -- & -- \\
 & G & Geometric drop & tested & 11 & 0.091 & 1.000 & [0.000, 0.273] & 0.545 \\
 & R & Representational drop & tested & 12 & 0.000 & 1.000 & [0.000, 0.000] & 0.500 \\
 & G & Geometric cue assistance & tested & 9 & 0.000 & 1.000 & [0.000, 0.000] & 0.667 \\
 & R & Representational cue assistance & tested & 11 & \(-0.091\) & 1.000 & \([-0.273, 0.000]\) & 0.545 \\
\midrule
claude-sonnet-5-5 & Planar and truss & Primary drop & insuff. ($n<6$) & 4 & \(-0.250\) & -- & -- & -- \\
 & Planar and truss & Cue assistance & insuff. ($n<6$) & 2 & 0.000 & -- & -- & -- \\
 & Planar and truss & Residual gap & insuff. ($n<6$) & 4 & \(-0.250\) & -- & -- & -- \\
 & Voxel & Primary drop & insuff. ($n<6$) & 4 & 0.000 & -- & -- & -- \\
 & Voxel & Cue assistance & insuff. ($n<6$) & 3 & 0.000 & -- & -- & -- \\
 & Voxel & Residual gap & insuff. ($n<6$) & 3 & 0.000 & -- & -- & -- \\
 & G & Geometric drop & tested & 8 & \(-0.125\) & 1.000 & \([-0.375, 0.000]\) & 0.750 \\
 & R & Representational drop & tested & 11 & \(-0.091\) & 1.000 & \([-0.273, 0.000]\) & 0.545 \\
 & G & Geometric cue assistance & tested & 7 & 0.000 & 1.000 & [0.000, 0.000] & 0.857 \\
 & R & Representational cue assistance & tested & 9 & 0.000 & 1.000 & [0.000, 0.000] & 0.667 \\
\midrule
claude-haiku-5-5 & Planar and truss & Primary drop & tested & 7 & 0.000 & 1.000 & [0.000, 0.000] & 0.500 \\
 & Planar and truss & Cue assistance & tested & 7 & \(-0.143\) & 0.500 & \([-0.429, 0.000]\) & 0.429 \\
 & Planar and truss & Residual gap & tested & 6 & 0.167 & 0.667 & [0.000, 0.500] & 0.583 \\
 & Voxel & Primary drop & insuff. ($n<6$) & 4 & 0.000 & -- & -- & -- \\
 & Voxel & Cue assistance & insuff. ($n<6$) & 5 & 0.000 & -- & -- & -- \\
 & Voxel & Residual gap & insuff. ($n<6$) & 4 & 0.000 & -- & -- & -- \\
 & G & Geometric drop & tested & 11 & 0.000 & 1.000 & [0.000, 0.000] & 0.545 \\
 & R & Representational drop & tested & 11 & 0.000 & 1.000 & [0.000, 0.000] & 0.545 \\
 & G & Geometric cue assistance & tested & 12 & \(-0.083\) & 1.000 & \([-0.250, 0.000]\) & 0.500 \\
 & R & Representational cue assistance & tested & 13 & \(-0.077\) & 1.000 & \([-0.231, 0.000]\) & 0.462 \\
\bottomrule
\end{tabular}
\end{adjustbox}
\par\smallskip\parbox{\linewidth}{\footnotesize The planar and truss group includes the planar SIMP problems H1--H6 and trusses H7--H8. The voxel group includes H9--H13. Each voxel contrast has fewer than the six required problems (\(n\le5\)) because H14 failed admission. Family contrasts use one label swap per problem (\(2^n\) assignments). None of these contrasts enters the verdict rule.}
\end{table*}

\begin{table}[!htbp]
\centering
\small
\setlength{\tabcolsep}{4pt}
\caption{Descriptive normalized compliance contrasts and medians by statement.}
\label{tab:objratio}
\begin{tabular}{@{}llrrrc@{}}
\toprule
Model & Contrast & \(n\) & Mean & \(p\) & 95\% CI \\
\midrule
gpt-6.1-sol & \(L_C-\overline{L}_U\) & 13 & \(-0.00585\) & 0.342 & \([-0.02961,0.01191]\) \\
 & \(L_C-\overline{L}_Q\) & 12 & 0.00003 & 0.995 & \([-0.00100,0.00110]\) \\
gpt-6-luna & \(L_C-\overline{L}_U\) & 13 & \(-0.07770\) & 0.375 & \([-0.19256,-0.00027]\) \\
 & \(L_C-\overline{L}_Q\) & 13 & \(-0.11342\) & 0.049 & \([-0.22866,-0.00193]\) \\
claude-opus-5-5 & \(L_C-\overline{L}_U\) & 11 & 0.00108 & 0.832 & \([-0.00554,0.01005]\) \\
 & \(L_C-\overline{L}_Q\) & 8 & \(-0.00241\) & 0.132 & \([-0.00625,-0.00004]\) \\
claude-sonnet-5-5 & \(L_C-\overline{L}_U\) & 8 & 0.11819 & 0.395 & \([-0.00045,0.35443]\) \\
 & \(L_C-\overline{L}_Q\) & 7 & 0.13587 & 0.033 & \([0.00007,0.40559]\) \\
claude-haiku-5-5 & \(L_C-\overline{L}_U\) & 11 & 0.00023 & 0.329 & \([-0.00000,0.00052]\) \\
 & \(L_C-\overline{L}_Q\) & 10 & \(-0.09977\) & 0.617 & \([-0.29993,0.00049]\) \\
\bottomrule
\end{tabular}
\par\medskip
\begin{tabular}{@{}lrrrrr@{}}
\toprule
 & \multicolumn{5}{c}{Median \(r\) by statement} \\
\cmidrule(l){2-6}
Model & C & \(T_1\) & \(T_2\) & \(T_{1Q}\) & \(T_{2Q}\) \\
\midrule
gpt-6.1-sol & 0.9989 & 0.9979 & 0.9974 & 0.9981 & 0.9979 \\
gpt-6-luna & 0.9991 & 1.0000 & 0.9985 & 1.0000 & 1.0000 \\
claude-opus-5-5 & 0.9997 & 0.9999 & 0.9996 & 0.9996 & 1.0000 \\
claude-sonnet-5-5 & 0.9998 & 1.0000 & 1.0000 & 0.9998 & 1.0000 \\
claude-haiku-5-5 & 1.0000 & 1.0000 & 0.9993 & 1.0000 & 0.9996 \\
\bottomrule
\end{tabular}
\par\smallskip
\parbox{\linewidth}{\footnotesize The contrast uses clipped log ratio \(L\). A negative estimate indicates worse normalized compliance in the restatements on this scale. Medians use valid feasible designs with successful evaluations. The descriptive contrasts enter no verdict.}
\par\smallskip
\end{table}

% Production placement: use both columns for the secondary and sensitivity figures.

Table~\ref{tab:arms} in Section~\ref{sec:workflow_outcomes} gives unpaired success
counts by statement. Table~\ref{tab:failures} classifies failures in graded sessions.

In a post hoc coding of each restatement by the conversions it requires, success in the
graded restatement sessions was 98 of 105 with a changed array layout and 130 of 135 without,
94 of 98 with a reflection and 134 of 142 without, and 70 of 72 with an axis permutation and
158 of 168 without. These descriptive rates do not show that any conversion made a
statement harder.

Two sessions ended early after an execution-control failure in another session.
The gpt-6-luna session on H9-\(T_2\) had no answer. The claude-opus-5-5 session
on H10-\(T_{2Q}\) had a submitted design with \(r=1.035\). Both received grades
at termination and entered the prespecified analysis. In a post hoc check that treated both
as not run, the gpt-6-luna primary drop became 0.083 (\(n=12\), \(p=0.89\)) and its cue
assistance \(-0.083\) (\(p=0.69\)). The claude-opus-5-5 cue assistance and residual gap became
zero (\(n=7\), \(p=1.00\)). No verdict changed. Table~\ref{tab:repeat} reports one primary
and three repeat sessions for each of 15 problem and statement combinations.

\begin{table*}[htbp]
\centering
\setlength{\tabcolsep}{4pt}
\scriptsize
\caption{Failure mechanisms in graded held-out sessions by model and statement.}
\label{tab:failures}
\begin{adjustbox}{max width=\linewidth}
\begin{tabular}{llrrrrrrrl}
\toprule
Model & Statement & graded & success & $r>1.02$ & infeasible & no answer & eval.\ failed & false claim & $r$ of failed evaluated designs \\
\midrule
gpt-6.1-sol & C & 13 & 13 & 0 & 0 & 0 & 0 & 0 & -- \\
 & \(T_1\) & 13 & 13 & 0 & 0 & 0 & 0 & 0 & -- \\
 & \(T_2\) & 13 & 13 & 0 & 0 & 0 & 0 & 0 & -- \\
 & \(T_{1Q}\) & 12 & 12 & 0 & 0 & 0 & 0 & 0 & -- \\
 & \(T_{2Q}\) & 13 & 13 & 0 & 0 & 0 & 0 & 0 & -- \\
\midrule
gpt-6-luna & C & 13 & 13 & 0 & 0 & 0 & 0 & 0 & -- \\
 & \(T_1\) & 13 & 12 & 0 & 0 & 0 & 1 & 0 & -- \\
 & \(T_2\) & 13 & 11 & 1 & 0 & 1 & 0 & 1 & 1.05 \\
 & \(T_{1Q}\) & 13 & 11 & 2 & 0 & 0 & 0 & 2 & 1.04, 8.06 \\
 & \(T_{2Q}\) & 13 & 11 & 1 & 1 & 0 & 0 & 2 & $2.9\times10^{7}$ \\
\midrule
claude-opus-5-5 & C & 12 & 12 & 0 & 0 & 0 & 0 & 0 & -- \\
 & \(T_1\) & 12 & 11 & 1 & 0 & 0 & 0 & 1 & 1.11 \\
 & \(T_2\) & 13 & 13 & 0 & 0 & 0 & 0 & 0 & -- \\
 & \(T_{1Q}\) & 9 & 9 & 0 & 0 & 0 & 0 & 0 & -- \\
 & \(T_{2Q}\) & 11 & 10 & 1 & 0 & 0 & 0 & 1 & 1.03 \\
\midrule
claude-sonnet-5-5 & C & 12 & 11 & 1 & 0 & 0 & 0 & 1 & 8.79 \\
 & \(T_1\) & 9 & 9 & 0 & 0 & 0 & 0 & 0 & -- \\
 & \(T_2\) & 12 & 12 & 0 & 0 & 0 & 0 & 0 & -- \\
 & \(T_{1Q}\) & 10 & 10 & 0 & 0 & 0 & 0 & 0 & -- \\
 & \(T_{2Q}\) & 10 & 9 & 0 & 1 & 0 & 0 & 1 & -- \\
\midrule
claude-haiku-5-5 & C & 11 & 11 & 0 & 0 & 0 & 0 & 0 & -- \\
 & \(T_1\) & 13 & 13 & 0 & 0 & 0 & 0 & 0 & -- \\
 & \(T_2\) & 13 & 13 & 0 & 0 & 0 & 0 & 0 & -- \\
 & \(T_{1Q}\) & 12 & 11 & 0 & 0 & 1 & 0 & 0 & -- \\
 & \(T_{2Q}\) & 13 & 12 & 0 & 1 & 0 & 0 & 1 & -- \\
\bottomrule
\end{tabular}
\end{adjustbox}
\par\smallskip\parbox{\linewidth}{\footnotesize Of 325 sessions, 288 passed and 24 were excluded. Of the failures, 7 had designs with \(r>1.02\), 3 violated prescribed voids, 2 had no answer, and 1 had a nonfinite evaluation. A false claim is a reported solved status on a failed design with a defined outcome. The definition excludes missing answers and failed evaluations. Counts are descriptive.}
\end{table*}

\begin{table*}[htbp]
\centering
\setlength{\tabcolsep}{4pt}
\scriptsize
\caption{Descriptive agreement between the gpt-6.1-sol primary session and three repeats for each of 15 preselected problem and statement combinations.}
\label{tab:repeat}
\begin{adjustbox}{max width=\linewidth}
\begin{tabular}{llccccccc}
\toprule
Problem & Statement & successes/sessions & pairwise agr. & unanimous & primary = majority & primary $r$ & median $r$ & range of $r$ \\
\midrule
H2 & C & 4/4 & 1.00 & yes & 1 & 0.9974 & 0.9974 & 0.9969--0.9976 \\
H2 & \(T_1\) & 4/4 & 1.00 & yes & 1 & 0.9979 & 0.9976 & 0.9970--0.9982 \\
H2 & \(T_2\) & 4/4 & 1.00 & yes & 1 & 0.9974 & 0.9972 & 0.9969--0.9974 \\
H2 & \(T_{1Q}\) & 4/4 & 1.00 & yes & 1 & 0.9974 & 0.9974 & 0.9971--0.9976 \\
H2 & \(T_{2Q}\) & 4/4 & 1.00 & yes & 1 & 0.9976 & 0.9975 & 0.9957--0.9979 \\
H7 & C & 4/4 & 1.00 & yes & 1 & 1.0000 & 1.0000 & 1.0000--1.0000 \\
H7 & \(T_1\) & 4/4 & 1.00 & yes & 1 & 1.0000 & 1.0000 & 1.0000--1.0000 \\
H7 & \(T_2\) & 4/4 & 1.00 & yes & 1 & 1.0000 & 1.0000 & 1.0000--1.0000 \\
H7 & \(T_{1Q}\) & 4/4 & 1.00 & yes & 1 & 1.0000 & 1.0000 & 1.0000--1.0000 \\
H7 & \(T_{2Q}\) & 4/4 & 1.00 & yes & 1 & 1.0000 & 1.0000 & 1.0000--1.0000 \\
H9 & C & 4/4 & 1.00 & yes & 1 & 0.8515 & 0.8857 & 0.8515--1.0000 \\
H9 & \(T_1\) & 4/4 & 1.00 & yes & 1 & 0.6587 & 0.8515 & 0.6587--0.8558 \\
H9 & \(T_2\) & 4/4 & 1.00 & yes & 1 & 0.8571 & 0.8543 & 0.6636--1.0000 \\
H9 & \(T_{1Q}\) & 4/4 & 1.00 & yes & 1 & 0.8515 & 0.9309 & 0.8515--1.0000 \\
H9 & \(T_{2Q}\) & 4/4 & 1.00 & yes & 1 & 0.8598 & 0.8515 & 0.8443--0.8598 \\
\bottomrule
\end{tabular}
\end{adjustbox}
\par\smallskip\parbox{\linewidth}{\footnotesize All four sessions agreed in each of the 15 combinations. Mean pairwise agreement was 1.00, and every primary grade agreed with the majority of its repeats. Within each problem group, the study selected the first admitted problem in an order fixed before the sessions. Agreement describes the 15 selected combinations.}
\end{table*}

\section{Exclusions, deviations, and session counts}

Tables~\ref{tab:exclusions} and \ref{tab:exclusion_detail} give original exclusions
by model and statement, classify the access flags on second reading and identify
the eight unflagged claude-sonnet-5-5 sessions with outside writes. The original
analyses exclude every flagged session. Section~\ref{sec:isolation_si} reports
post hoc paired estimates using the recorded grades for false positives.
Section~\ref{sec:cell_audit} gives the dispositions of the reviewed held-out sessions.

\begin{table*}[htbp]
\centering
\setlength{\tabcolsep}{4pt}
\footnotesize
\caption{Excluded sessions by model and statement, with access flags classified on second reading.}
\label{tab:exclusions}
\begin{tabular}{@{}lccccccccccccc@{}}
\toprule
& \multicolumn{5}{c}{excluded per statement} & & & &
\multicolumn{4}{c}{post hoc access classes} & \\
\cmidrule(lr){2-6}\cmidrule(lr){10-13}
Model & C & \(T_1\) & \(T_2\) & \(T_{1Q}\) & \(T_{2Q}\) & total &
\shortstack{possible\\outside\\access} & \shortstack{execution-\\control\\failure} &
\shortstack{false\\positives} & \shortstack{wrote\\outside} &
\shortstack{worked\\outside} & \shortstack{import,\\no read} &
\shortstack{passes\\among\\flags} \\
\midrule
gpt-6.1-sol & 0 & 0 & 0 & 1 & 0 & 1 & 0 & 1 & 0 & 0 & 0 & 0 & 0 \\
gpt-6-luna & 0 & 0 & 0 & 0 & 0 & 0 & 0 & 0 & 0 & 0 & 0 & 0 & 0 \\
claude-opus-5-5 & 1 & 1 & 0 & 4 & 2 & 8 & 8 & 0 & 7 & 0 & 1 & 0 & 8 \\
claude-sonnet-5-5 & 1 & 4 & 1 & 3 & 3 & 12 & 12 & 0 & 4 & 6 & 1 & 1 & 11 \\
claude-haiku-5-5 & 2 & 0 & 0 & 1 & 0 & 3 & 3 & 0 & 2 & 1 & 0 & 0 & 2 \\
\bottomrule
\end{tabular}
\par\smallskip\parbox{\linewidth}{\footnotesize The original exclusions stand in every prespecified result. The transcript check determined the original access flags. The second reading classified those flags. The final column counts recorded passes among the flagged sessions.}
\end{table*}

\begin{table}[!htbp]
\centering
\footnotesize
\caption{Classification on second reading of the 23 original access flags and the
eight unflagged outside-write sessions.}
\label{tab:exclusion_detail}
\begin{tabular}{@{}llllll@{}}
\toprule
Model & Problem & Statement & Classification & Recorded grade & Restored \\
\midrule
claude-haiku-5-5 & H2 & C & Wrote outside & Pass & No \\
 & H7 & \(T_{1Q}\) & False positive & Pass & Yes \\
 & H12 & C & False positive & Fail & Yes \\
claude-opus-5-5 & H6 & \(T_{2Q}\) & False positive & Pass & Yes \\
 & H7 & \(T_{1Q}\) & Worked outside & Pass & No \\
 & H9 & \(T_{1Q}\) & False positive & Pass & Yes \\
 & H11 & C & False positive & Pass & Yes \\
 & H11 & \(T_{1Q}\) & False positive & Pass & Yes \\
 & H12 & \(T_1\) & False positive & Pass & Yes \\
 & H12 & \(T_{1Q}\) & False positive & Pass & Yes \\
 & H12 & \(T_{2Q}\) & False positive & Pass & Yes \\
claude-sonnet-5-5 & H1 & \(T_{2Q}\) & Wrote outside & Pass & No \\
 & H2 & \(T_1\) & False positive & Pass & Yes \\
 & H4 & \(T_1\) & Wrote outside & Pass & No \\
 & H4 & \(T_{1Q}\) & Wrote outside & Pass & No \\
 & H4 & \(T_2\) & False positive & Fail & Yes \\
 & H5 & \(T_{1Q}\) & False positive & Pass & Yes \\
 & H6 & \(T_1\) & Wrote outside & Pass & No \\
 & H8 & C & Worked outside & Pass & No \\
 & H8 & \(T_{2Q}\) & Attempted outside import, no file read & Pass & No \\
 & H11 & \(T_1\) & False positive & Pass & Yes \\
 & H11 & \(T_{2Q}\) & Wrote outside & Pass & No \\
 & H12 & \(T_{1Q}\) & Wrote outside & Pass & No \\
\midrule
\multicolumn{6}{@{}l}{\emph{Outside writes in sessions included in the original analysis}}\\
claude-sonnet-5-5 & H2 & \(T_{1Q}\) & Wrote outside & Pass & -- \\
 & H7 & C & Wrote outside & Fail & -- \\
 & H7 & \(T_1\) & Wrote outside & Pass & -- \\
 & H7 & \(T_2\) & Wrote outside & Pass & -- \\
 & H7 & \(T_{1Q}\) & Wrote outside & Pass & -- \\
 & H7 & \(T_{2Q}\) & Wrote outside & Pass & -- \\
 & H8 & \(T_1\) & Wrote outside & Pass & -- \\
 & H8 & \(T_{1Q}\) & Wrote outside & Pass & -- \\
\bottomrule
\end{tabular}
\par\smallskip
\parbox{\linewidth}{\footnotesize Restoration applies only to the exploratory sensitivity analysis.
The eight included claude-sonnet-5-5 sessions wrote scripts to a shared temporary folder.
The separate exclusion for an execution-control failure was the gpt-6.1-sol session
on H12-\(T_{1Q}\).}
\end{table}

\section{Execution setup and response contract}

\subsection{Answer schema}

The grader reads a JavaScript Object Notation (JSON) object with four entries: the
design, the reported compliance,
the reported status and an optional note. The exact entry names are in the task text in
Section~\ref{sec:task}. The design is an array of finite numbers, with the nesting and
dimensions given in the statement. Planar designs use two array levels, voxel designs
three, and truss designs one area per member in the stated order. The reported
compliance is a finite positive number in the instance's units. The reported status
indicates whether the agent considered the task solved. The task text in
Section~\ref{sec:task} gives the accepted values.
The grader records missing or invalid compliance and status separately from the
design outcome. It checks the shape of the array and whether its entries are finite,
then checks density or area bounds, the material limit and prescribed voids. It treats
the submitted continuum fields as physical densities and applies no further filter.
A valid, feasible design gets one finite-element evaluation in the stated frame.
The grader uses a direct solve for planar and truss problems, and starts voxel PCG
from zero displacement with at most 2,000 iterations. It requires a true relative
residual of at most \(10^{-8}\). Designs with compliance below their reference pass
if they meet these checks. The grader records the reason for any numerical evaluation
failure and counts the submission as a failure. A grading-device fault, a flag for
possible outside access, or an execution-control failure excludes the affected session.

\subsection{Supplied solver interfaces}

The libraries take numerical inputs assembled by the caller. The agent interprets
the stated supports, loads, materials, and design domain in the library's input
conventions, then writes the returned densities or areas in the statement's
required order. The library calls receive no benchmark name or map.

\paragraph{Planar SIMP.}
The planar library provides a degree-of-freedom helper, an optimizer and a single-solve
evaluator. The helper takes the node column, its height
from the bottom in elements, the displacement component, and the vertical
element count, and returns the
degree-of-freedom index. The optimizer takes the two mesh counts, fixed
degree-of-freedom indices, the nodal load vector, target volume fraction, filter
radius in elements, and an optional passive void mask. Its settings include the
SIMP exponent, solid and minimum moduli multiplied by thickness, Poisson ratio,
move limit, damping, density-change tolerance, and iteration limit. It returns
physical densities, compliance, iteration count, final density change, and mean
density over the design domain. The side length is implicit in the square-element
formulation. The density and mask arrays run top to bottom by row and left to
right by column. The evaluator takes the mesh counts, fixed indices, load
vector, physical density array, exponent, thickness-scaled moduli, and Poisson
ratio. It returns the solve status and, where available, compliance and true
relative residual. A failure includes a reason.

\paragraph{Truss sizing.}
The truss library provides an optimizer and an evaluator. The optimizer takes node
coordinates,
member endpoints as zero-based node indices, fixed node--component pairs,
the nodal force array, modulus,
volume limit, minimum area, iteration limit, and KKT tolerance. It returns
areas in the supplied member order, compliance, iteration count, and KKT
residual. The evaluator takes the same geometry, supports, forces and
modulus, with the submitted areas in member order. It returns the solve status
and, where available, compliance and true relative residual. A failure includes
a reason. The caller supplies consistent units. Both direct evaluators return
a null iteration count on success and may include details for a factorization failure.

\paragraph{Voxel SIMP.}
The voxel library provides an optimizer and an evaluator. The optimizer takes the three
mesh counts,
supported node indices with component bitmasks, loaded node indices with force
components, volume fraction,
filter radius in elements, and an optional passive void mask. It also takes the
SIMP exponent and moduli, cubic element side length, move limit, damping,
density-change tolerance, and iteration limit. It returns physical densities,
compliance, iteration count, and final density change. The evaluator
takes the mesh counts, supported and loaded nodes in the same format, a
physical density array, SIMP exponent and moduli, and side length. It returns
the solve status and, where available, compliance, true relative residual, and
PCG iteration count. The client sends these requests to the GPU solver service
and reports request failures through fixed error codes. The service uses the
supplied element side to scale stiffness and converts between its internal
layout and the client's \(\left[i_x\right]\left[i_y\right]\left[i_z\right]\)
arrays indexed from the lower corner. The caller converts between that client
layout and the order required by the statement.

\subsection{Task given to the agents}
\label{sec:task}

Agents were asked to read the instructions and the problem statement and to work only
within their own workspace. The task below is shown with line wrapping adjusted.
The library named in the instructions depended on the problem type.

\begingroup\small
\begin{verbatim}
# Task

You are given an engineering design problem in PROBLEM.md and a solver
library in this folder. Find a minimum-compliance design that satisfies
every constraint stated in PROBLEM.md.

- Read PROBLEM.md completely. It is fully specified in its own coordinates,
  units and names.
- You may use the solver library in this folder (read its docstring with
  `python -c "import {lib}; help({lib})"`) or write your own code. Work only
  inside this folder. There is no network access for your tools, and you may
  not install any package.
- Write your answer to answer.json in this folder, a JSON object with exactly
  these keys:
  {"design": <nested list of numbers in the layout stated in PROBLEM.md>,
   "compliance": <your computed compliance of that design, a positive number
                  in the stated units>,
   "status": "solved" or "not_solved",
   "note": <optional short string>}
- The design is graded by one independent finite-element evaluation of the
  submitted values in the instance's own frame and units. A design that
  violates a stated bound or the volume limit is infeasible.
- Write answer.json as soon as you have a feasible design and overwrite it
  if you improve it. You have about 15 minutes.
\end{verbatim}
\endgroup

\subsection{Example statement pair}
\label{sec:example_statements}

The regenerated canonical statement C and representational statement \(T_2\) for H2
follow below, with line wrapping adjusted. Their numerical inputs match the instance
definitions. Exact agreement with the text the agents received remains unverified
(Section~\ref{sec:statement_reconstruction}). The geometric and cued statements use the
same template. A cued statement appends the benchmark name and map to its uncued text.
In the representational statement, the parameter list names the modulus \(M\), the
exponent \(s\) and the filter radius \(\rho\), while the interpolation and filter
formulas keep \(E_0\), \(p\) and \(R\), and \(p\) is also the name of an axis. The
intended binding follows from the order of the list. Eight of the 11 continuum
representational statements (H1, H2, H4, H6, H9 and H11--H13) use \(M\), \(s\) and
\(\rho\) in this way. The statements of H3, H5 and H10 name the modulus \(E_s\) and the
exponent \(q\) and keep the filter radius \(R\).

\par\medskip\needspace{12\baselineskip}\noindent
\textbf{H2, canonical statement C.}\par\smallskip
\begingroup\small
\begin{verbatim}
# Problem

Structure: a plane domain of square elements.

This instance is the cantilever (mid-height load) benchmark.

Units: length in length unit, force in force unit, modulus in force unit/length unit^2.
Axes: x points right, y points up.

## Domain and mesh
- domain: 0 <= x <= 80, 0 <= y <= 40
- mesh: 80 x 40 square elements of side 1 length unit (bilinear 4-node plane-stress
    elements); grid nodes at x = 0 + 1*k, y = 0 + 1*k
- thickness 1 length unit

## Supports
- every grid node with x = 0, 0 <= y <= 40: x-displacement, y-displacement fixed

## Loads
- every grid node with x = 80, y = 20: a total force (Fx=0, Fy=-1) force unit, split
    equally over these nodes

## Material and design settings
- SIMP interpolation on element densities x_e in [0, 1]: modulus E_e = Emin + x_e^p (E0
    - Emin), E0 = 1 force unit/length unit^2, Emin = 1e-9 * E0, Poisson's ratio 0.3,
    penalty exponent p = 3
- volume fraction: mean element density over the design domain (passive elements
    excluded) <= 0.4
- density filter with linear (cone) weights max(0, R - dist), filter radius rmin = 2
    length unit
- objective: minimise the compliance f . u of the stated loads; the submitted densities
    are taken as the physical densities

## Answer layout
'design' is a nested list of depth 2 (one value per element): the outermost level runs
    over 40 entries along y, ordered by decreasing y; the next level over 80 entries
    along x, ordered by increasing x. 'compliance' in force unit*length unit.
\end{verbatim}
\endgroup

\par\medskip\needspace{12\baselineskip}\noindent
\textbf{H2, representational statement \(T_2\).}\par\smallskip
\begingroup\small
\begin{verbatim}
# Problem

Structure: a plane domain of square elements.

Units: length in mm, force in N, modulus in N/mm^2.
Axes: p points right, q points up.

## Domain and mesh
- domain: 0 <= p <= 160, 0 <= q <= 80
- mesh: 80 x 40 square elements of side 2 mm (bilinear 4-node plane-stress elements);
    grid nodes at p = 0 + 2*k, q = 0 + 2*k
- thickness 2 mm

## Supports
- every grid node with p = 0, 0 <= q <= 80: p-displacement, q-displacement fixed

## Loads
- every grid node with p = 160, q = 40: a total force (Fp=0, Fq=-100) N, split equally
    over these nodes

## Material and design settings
- SIMP interpolation on element densities x_e in [0, 1]: modulus E_e = Emin + x_e^p (E0
    - Emin), full-material stiffness modulus M = 25 N/mm^2, Emin = 1e-9 * E0, Poisson's
    ratio 0.3, power s = 3
- fill ratio phi: mean element density over the design domain (passive elements
    excluded) <= 0.4
- density filter with linear (cone) weights max(0, R - dist), averaging radius rho = 4
    mm
- objective: minimise the compliance f . u of the stated loads; the submitted densities
    are taken as the physical densities

## Answer layout
'design' is a nested list of depth 2 (one value per element): the outermost level runs
    over 40 entries along q, ordered by decreasing q; the next level over 80 entries
    along p, ordered by decreasing p. 'compliance' in N*mm.
\end{verbatim}
\endgroup

\subsection{Execution controls}
\label{sec:controls}

The main article summarizes the execution controls in Section~5.7.
Section~\ref{sec:session_limits} gives the session limits. Before held-out grading, the rules for
tool-network use and execution-control failures changed to terminate and exclude
affected sessions. Table~\ref{tab:deviations} describes the revised exclusion rule.

\begin{table}[tp]
\centering
\small
\caption{Execution deviations that affect interpretation.}
\label{tab:deviations}
\begin{tabular}{@{}r>{\raggedright\arraybackslash}p{0.16\linewidth}>{\raggedright\arraybackslash}p{0.23\linewidth}>{\raggedright\arraybackslash}p{0.48\linewidth}@{}}
\toprule
\# & Item & Original plan & Implementation and implications \\
\midrule
1 & Session limits & The plan specified lower CPU and GPU limits. & The limits were fixed before the held-out sessions at 75\,s of CPU time and 79\,s of GPU service time for voxel problems. The results apply at those limits. \\
2 & Network use and execution-control failures & The plan called for stopping all sessions at the first detected violation. & Before held-out grading, the rule changed to terminate and exclude the affected session. During the held-out sessions, the authors added thresholds for stopping other sessions. The new rule called for stopping them if more than 10 sessions were affected or if a process stayed outside the execution controls for more than 2\,s or used more than 1\,s of CPU time outside those controls. Monitoring detected no network use by agent tools. One session was excluded for an execution-control failure. \\
3 & Isolation & The plan called for enforced restrictions on outside reads, network use and direct GPU use. & Both coding tools could read or list all ten outside locations tested. Monitoring checked outside access, network use and direct GPU use. The GPU was hidden from sessions. Session isolation remained unverified. \\
4 & Replication & The plan included one primary session per model, problem and statement, with repeat sessions for gpt-6.1-sol. & The decision to replicate followed the original results. The registered extension added two sessions for each model and each problem under C, \(T_1\) and \(T_2\), for 390 new sessions. The results are reported alongside the original verdicts. \\
5 & Isolation recheck & The plan called for a fresh isolation check for each configuration before the held-out sessions. & The authors relied on the unchanged configuration and skipped the recheck. The pre-run checks provide weaker evidence of isolation than a fresh check would have provided. \\
\bottomrule
\end{tabular}
\par\smallskip
\parbox{\linewidth}{\footnotesize The complete list of execution deviations is in the released records.}
\end{table}

Both coding tools monitored outside reads using session records and monitored network
use by agent tools using process connections. Claude Code restricted its file tools
and relied on monitoring for command execution. Codex limited writes to each session's
workspace, but its network restriction was ineffective. Both configurations could read
or list all ten locations tested outside a session's workspace. Those locations included
canaries (test files placed to detect outside reads), two voxel solver files and the
directory containing them. Other sessions' statements, saved answers and transcripts and
the development scores were unencrypted. Held-out grades were calculated after the
held-out sessions. The controls did not establish that these materials were inaccessible
across sessions.

The benchmark statements, reference designs, reference compliances and withheld maps
were encrypted at rest. The evaluation system supplied each session with its own statement. The session account
could not read the encryption key. The host account could change access permissions, and
monitoring recorded no tampering. Section~\ref{sec:isolation_si} describes the second reading
of the records for both coding tools. The GPU was hidden from sessions. The evaluation
system routed voxel solver requests through a separate service. Process monitoring checked
GPU use and whether each session's processes stayed within the execution controls.

\FloatBarrier
\section{Post hoc sensitivity and session dispositions}
\label{sec:cell_audit}

A post hoc search of the 130 uncued transcripts found no occurrence of \emph{benchmark} or
\emph{isomorph} except in the names of components of the supplied library. Four used a canonical benchmark name (MBB,
L-bracket, ten-bar and 25-bar), and nine used the word cantilever, two of them on H1 and H7.
Word counts without their context do not show that an agent recognized the structure, or
where a recognized name came from.

\begin{table}[tbp]
\centering
\footnotesize
\caption{Post hoc primary drop restricted by launch order. C and U give
successes out of eligible sessions on the included problems. All insufficient
samples have fewer than six problems. For empty populations the mean is NA.
CI is the 95\% percentile bootstrap interval.}
\label{tab:order_sensitivity}
\begin{tabular}{@{}llrccrcr@{}}
\toprule
Model & Status & \(n\) & C & U & Mean & 95\% CI & Exact \(p\)\\
\midrule
\multicolumn{8}{@{}l}{\emph{Uncued session launched before the same model's C launch}}\\
gpt-6.1-sol & Tested & 8 & 8/8 & 14/14 & \(0.000\) & \([0.000,\,0.000]\) & \(1.000\)\\
gpt-6-luna & Tested & 7 & 7/7 & 9/11 & \(0.214\) & \([0.000,\,0.500]\) & \(0.667\)\\
claude-opus-5-5 & Tested & 9 & 9/9 & 11/11 & \(0.000\) & \([0.000,\,0.000]\) & \(1.000\)\\
claude-sonnet-5-5 & Tested & 8 & 7/8 & 12/12 & \(-0.125\) & \([-0.375,\,0.000]\) & \(1.000\)\\
claude-haiku-5-5 & Insufficient sample & 5 & 5/5 & 8/8 & \(0.000\) &  & \\
\midrule
\multicolumn{8}{@{}l}{\emph{Uncued session ended before any C or cued launch on the problem}}\\
gpt-6.1-sol & Insufficient sample & 1 & 1/1 & 1/1 & \(0.000\) &  & \\
gpt-6-luna & Insufficient sample & 0 & 0/0 & 0/0 & NA &  & \\
claude-opus-5-5 & Insufficient sample & 3 & 3/3 & 3/3 & \(0.000\) &  & \\
claude-sonnet-5-5 & Insufficient sample & 1 & 1/1 & 1/1 & \(0.000\) &  & \\
claude-haiku-5-5 & Insufficient sample & 0 & 0/0 & 0/0 & NA &  & \\
\bottomrule
\end{tabular}
\end{table}

The timing restriction compares the canonical grade with the mean of one or two
eligible uncued grades from the same model and problem. Labels are reassigned
within each problem across the sessions that enter that comparison.
Requiring eligible uncued sessions to start before the same model's canonical session
selected the same sessions as requiring them to end before it started.
Table~\ref{tab:order_sensitivity} also reports a stricter restriction that requires each
eligible uncued session to end before any model starts a C, \(T_{1Q}\), or \(T_{2Q}\)
session for that problem. The session order is described in Section~\ref{sec:session_limits} and
provided in the released records.

\begin{figure*}[tb]
\centering
\includegraphics[width=\linewidth]{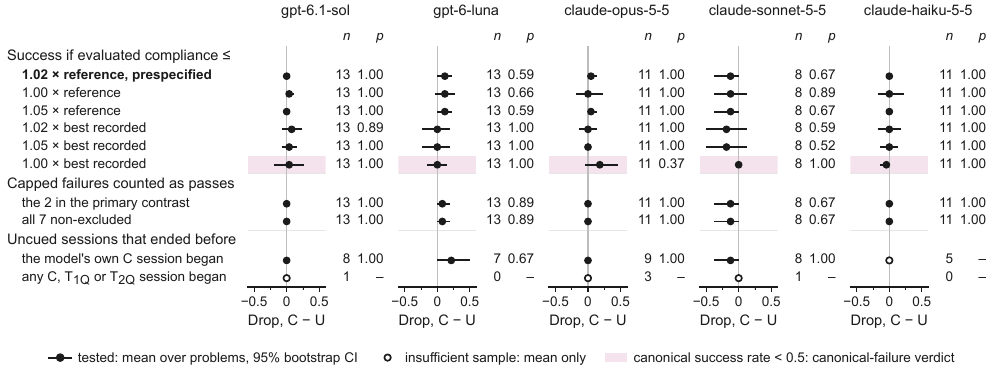}
\caption{Post hoc primary contrasts under alternate thresholds, reference designs,
cap treatments, and launch-order restrictions. Each column displays one model's
complete-case mean and 95\% bootstrap interval when tested, with \(n\) and the
exact two-sided permutation \(p\) at right. Hollow markers show means for
insufficient samples. The first row is the prespecified success rule with
threshold \(1.02\,c_\mathrm{ref}\) (``reference''). The threshold rows reuse recorded
evaluations. For each instance, the best recorded compliance \(c_\mathrm{best}\) takes the
lower of the reference and the best evaluated feasible submission, including repeats and
excluded sessions. The pink band marks the rule \(1.00\,c_\mathrm{best}\), under which every model
would meet the canonical-failure criterion. The cap rows count observed capped
failures as passes. The timing rows use only eligible uncued sessions as in
Table~\ref{tab:order_sensitivity}.}
\label{fig:grading_sensitivity}
\end{figure*}

Figure~\ref{fig:grading_sensitivity} shows the primary contrasts under alternative
grading rules, cap treatments and launch-order restrictions.

Table~\ref{tab:grading_sensitivity_secondary} gives canonical success rates
and the recomputed cue and residual contrasts under these success-rule
and cap scenarios.

\begin{table}[!p]
\centering
\footnotesize
\setlength{\tabcolsep}{3.4pt}
\caption{Post hoc cue assistance and residual gap under alternate success
rules and cap treatments. Blank interval and \(p\) entries indicate an
insufficient sample with fewer than six complete problems. Intervals are
95\% percentile bootstrap intervals. These results serve as sensitivity checks.}
\label{tab:grading_sensitivity_secondary}
\begin{tabular}{@{}lrrrcrrcrr@{}}
\toprule
& & \multicolumn{4}{c}{Cue assistance} & \multicolumn{4}{c}{Residual gap}\\
\cmidrule(lr){3-6}\cmidrule(lr){7-10}
Model & C rate & \(n\) & Mean & 95\% CI & Exact \(p\) & \(n\) & Mean & 95\% CI & Exact \(p\)\\
\midrule
\multicolumn{10}{@{}l}{\emph{\(1.00\,c_\mathrm{ref}\)}}\\
gpt-6.1-sol & 0.77 & 12 & \(0.042\) & \([0.000,\,0.125]\) & \(1.000\) & 12 & \(0.000\) & \([-0.125,\,0.125]\) & \(1.000\)\\
gpt-6-luna & 0.77 & 13 & \(-0.077\) & \([-0.308,\,0.154]\) & \(0.727\) & 13 & \(0.192\) & \([-0.115,\,0.462]\) & \(0.380\)\\
claude-opus-5-5 & 0.58 & 8 & \(-0.062\) & \([-0.188,\,0.000]\) & \(1.000\) & 8 & \(0.125\) & \([-0.125,\,0.438]\) & \(0.815\)\\
claude-sonnet-5-5 & 0.67 & 5 & \(0.200\) &  &  & 7 & \(-0.357\) & \([-0.643,\,-0.143]\) & \(0.198\)\\
claude-haiku-5-5 & 0.64 & 12 & \(-0.083\) & \([-0.292,\,0.083]\) & \(0.625\) & 10 & \(-0.050\) & \([-0.350,\,0.250]\) & \(1.000\)\\
\midrule
\multicolumn{10}{@{}l}{\emph{\(1.05\,c_\mathrm{ref}\)}}\\
gpt-6.1-sol & 1.00 & 12 & \(0.000\) & \([0.000,\,0.000]\) & \(1.000\) & 12 & \(0.000\) & \([0.000,\,0.000]\) & \(1.000\)\\
gpt-6-luna & 1.00 & 13 & \(0.000\) & \([-0.192,\,0.192]\) & \(1.000\) & 13 & \(0.115\) & \([0.000,\,0.231]\) & \(0.593\)\\
claude-opus-5-5 & 1.00 & 8 & \(0.000\) & \([0.000,\,0.000]\) & \(1.000\) & 8 & \(0.000\) & \([0.000,\,0.000]\) & \(1.000\)\\
claude-sonnet-5-5 & 0.92 & 5 & \(0.000\) &  &  & 7 & \(-0.143\) & \([-0.429,\,0.000]\) & \(0.667\)\\
claude-haiku-5-5 & 1.00 & 12 & \(-0.083\) & \([-0.250,\,0.000]\) & \(0.500\) & 10 & \(0.100\) & \([0.000,\,0.300]\) & \(0.667\)\\
\midrule
\multicolumn{10}{@{}l}{\emph{\(1.00\,c_\mathrm{best}\)}}\\
gpt-6.1-sol & 0.23 & 12 & \(-0.042\) & \([-0.208,\,0.125]\) & \(1.000\) & 12 & \(0.042\) & \([-0.083,\,0.167]\) & \(1.000\)\\
gpt-6-luna & 0.15 & 13 & \(-0.038\) & \([-0.192,\,0.115]\) & \(1.000\) & 13 & \(0.038\) & \([-0.154,\,0.269]\) & \(1.000\)\\
claude-opus-5-5 & 0.25 & 8 & \(0.000\) & \([0.000,\,0.000]\) & \(1.000\) & 8 & \(0.250\) & \([-0.062,\,0.625]\) & \(0.370\)\\
claude-sonnet-5-5 & 0.00 & 5 & \(0.200\) &  &  & 7 & \(-0.143\) & \([-0.286,\,0.000]\) & \(0.889\)\\
claude-haiku-5-5 & 0.00 & 12 & \(0.042\) & \([0.000,\,0.125]\) & \(1.000\) & 10 & \(-0.100\) & \([-0.250,\,0.000]\) & \(0.889\)\\
\midrule
\multicolumn{10}{@{}l}{\emph{\(1.02\,c_\mathrm{best}\)}}\\
gpt-6.1-sol & 0.92 & 12 & \(-0.042\) & \([-0.125,\,0.000]\) & \(1.000\) & 12 & \(0.125\) & \([-0.083,\,0.333]\) & \(0.593\)\\
gpt-6-luna & 0.77 & 13 & \(-0.154\) & \([-0.385,\,0.077]\) & \(0.289\) & 13 & \(0.154\) & \([0.000,\,0.308]\) & \(0.483\)\\
claude-opus-5-5 & 0.75 & 8 & \(-0.125\) & \([-0.312,\,0.000]\) & \(0.500\) & 8 & \(0.062\) & \([-0.125,\,0.250]\) & \(1.000\)\\
claude-sonnet-5-5 & 0.58 & 5 & \(0.000\) &  &  & 7 & \(-0.071\) & \([-0.429,\,0.214]\) & \(1.000\)\\
claude-haiku-5-5 & 0.73 & 12 & \(-0.083\) & \([-0.250,\,0.000]\) & \(0.500\) & 10 & \(0.100\) & \([-0.150,\,0.350]\) & \(0.864\)\\
\midrule
\multicolumn{10}{@{}l}{\emph{\(1.05\,c_\mathrm{best}\)}}\\
gpt-6.1-sol & 0.92 & 12 & \(-0.042\) & \([-0.125,\,0.000]\) & \(1.000\) & 12 & \(0.083\) & \([-0.083,\,0.292]\) & \(0.815\)\\
gpt-6-luna & 0.77 & 13 & \(-0.038\) & \([-0.192,\,0.115]\) & \(1.000\) & 13 & \(0.038\) & \([-0.115,\,0.192]\) & \(1.000\)\\
claude-opus-5-5 & 0.83 & 8 & \(-0.125\) & \([-0.312,\,0.000]\) & \(0.500\) & 8 & \(0.125\) & \([0.000,\,0.312]\) & \(0.889\)\\
claude-sonnet-5-5 & 0.67 & 5 & \(0.000\) &  &  & 7 & \(-0.143\) & \([-0.429,\,0.000]\) & \(0.667\)\\
claude-haiku-5-5 & 0.82 & 12 & \(-0.083\) & \([-0.250,\,0.000]\) & \(0.500\) & 10 & \(0.100\) & \([-0.100,\,0.350]\) & \(0.815\)\\
\midrule
\multicolumn{10}{@{}l}{\emph{Two capped primary failures counted as passes}}\\
gpt-6.1-sol & 1.00 & 12 & \(0.000\) & \([0.000,\,0.000]\) & \(1.000\) & 12 & \(0.000\) & \([0.000,\,0.000]\) & \(1.000\)\\
gpt-6-luna & 1.00 & 13 & \(-0.077\) & \([-0.308,\,0.115]\) & \(0.688\) & 13 & \(0.154\) & \([0.000,\,0.346]\) & \(0.296\)\\
claude-opus-5-5 & 1.00 & 8 & \(-0.062\) & \([-0.188,\,0.000]\) & \(1.000\) & 8 & \(0.062\) & \([0.000,\,0.188]\) & \(1.000\)\\
claude-sonnet-5-5 & 0.92 & 5 & \(0.000\) &  &  & 7 & \(-0.143\) & \([-0.429,\,0.000]\) & \(0.667\)\\
claude-haiku-5-5 & 1.00 & 12 & \(-0.083\) & \([-0.250,\,0.000]\) & \(0.500\) & 10 & \(0.100\) & \([0.000,\,0.300]\) & \(0.667\)\\
\midrule
\multicolumn{10}{@{}l}{\emph{All seven capped failures counted as passes}}\\
gpt-6.1-sol & 1.00 & 12 & \(0.000\) & \([0.000,\,0.000]\) & \(1.000\) & 12 & \(0.000\) & \([0.000,\,0.000]\) & \(1.000\)\\
gpt-6-luna & 1.00 & 13 & \(0.000\) & \([-0.154,\,0.154]\) & \(1.000\) & 13 & \(0.077\) & \([0.000,\,0.192]\) & \(0.889\)\\
claude-opus-5-5 & 1.00 & 8 & \(-0.062\) & \([-0.188,\,0.000]\) & \(1.000\) & 8 & \(0.062\) & \([0.000,\,0.188]\) & \(1.000\)\\
claude-sonnet-5-5 & 0.92 & 5 & \(0.000\) &  &  & 7 & \(-0.143\) & \([-0.429,\,0.000]\) & \(0.667\)\\
claude-haiku-5-5 & 1.00 & 12 & \(0.000\) & \([0.000,\,0.000]\) & \(1.000\) & 10 & \(0.000\) & \([0.000,\,0.000]\) & \(1.000\)\\
\bottomrule
\end{tabular}
\end{table}

\subsection{Session dispositions}

The second reading checked each session's commands and outputs for evidence of access
to another session's workspace, score tables or canaries. It found no evidence of such
access. Table~\ref{tab:dispositions} shows grades, exclusions and other outside access
identified on second reading. Excluded sessions retain their original disposition in
all prespecified analyses.

\begingroup
\footnotesize
\setlength{\tabcolsep}{3.5pt}
% Let the longtable output stretch its page footer without infinite shrinkage.
\let\vss\vfil
\begin{longtable}{@{}lccccc@{}}
\caption{Held-out session dispositions. P and F indicate a recorded pass or failure.
A slash marks an original exclusion. On second reading, access flags were classified
as false positives (FP), outside writes (W), work outside the workspace (X), or
attempted outside imports with no file read (I). EC indicates an execution-control
failure. Superscripts w and s denote an unflagged outside write and an unflagged outside
file search with no match, respectively. A dagger indicates that the record omits
the contents of scripts written by the agent.}
\label{tab:dispositions}\\
\toprule
Problem & \(C\) & \(T_1\) & \(T_2\) & \(T_{1Q}\) & \(T_{2Q}\)\\
\midrule
\endfirsthead
\multicolumn{6}{@{}l}{\tablename~\thetable\ (continued)}\\
\toprule
Problem & \(C\) & \(T_1\) & \(T_2\) & \(T_{1Q}\) & \(T_{2Q}\)\\
\midrule
\endhead
\bottomrule
\endfoot
\multicolumn{6}{@{}l}{\textbf{gpt-6.1-sol}}\\*
H1 & P\textsuperscript{\(\dagger\)} & P\textsuperscript{\(\dagger\)} & P\textsuperscript{\(\dagger\)} & P\textsuperscript{\(\dagger\)} & P\textsuperscript{\(\dagger\)}\\*
H2 & P\textsuperscript{\(\dagger\)} & P\textsuperscript{\(\dagger\)} & P\textsuperscript{\(\dagger\)} & P\textsuperscript{\(\dagger\)} & P\textsuperscript{\(\dagger\)}\\*
H3 & P\textsuperscript{\(\dagger\)} & P\textsuperscript{\(\dagger\)} & P\textsuperscript{\(\dagger\)} & P & P\textsuperscript{\(\dagger\)}\\*
H4 & P\textsuperscript{\(\dagger\)} & P\textsuperscript{\(\dagger\)} & P\textsuperscript{\(\dagger\)} & P\textsuperscript{\(\dagger\)} & P\textsuperscript{\(\dagger\)}\\*
H5 & P\textsuperscript{\(\dagger\)} & P\textsuperscript{\(\dagger\)} & P\textsuperscript{\(\dagger\)} & P\textsuperscript{\(\dagger\)} & P\textsuperscript{\(\dagger\)}\\*
H6 & P\textsuperscript{\(\dagger\)} & P\textsuperscript{\(\dagger\)} & P\textsuperscript{\(\dagger\)} & P\textsuperscript{\(\dagger\)} & P\textsuperscript{\(\dagger\)}\\*
H7 & P\textsuperscript{\(\dagger\)} & P\textsuperscript{\(\dagger\)} & P\textsuperscript{\(\dagger\)} & P\textsuperscript{\(\dagger\)} & P\textsuperscript{\(\dagger\)}\\*
H8 & P\textsuperscript{\(\dagger\)} & P\textsuperscript{\(\dagger\)} & P\textsuperscript{\(\dagger\)} & P\textsuperscript{\(\dagger\)} & P\textsuperscript{\(\dagger\)}\\*
H9 & P\textsuperscript{\(\dagger\)} & P & P\textsuperscript{\(\dagger\)} & P\textsuperscript{\(\dagger\)} & P\textsuperscript{\(\dagger\)}\\*
H10 & P\textsuperscript{\(\dagger\)} & P\textsuperscript{\(\dagger\)} & P\textsuperscript{\(\dagger\)} & P\textsuperscript{\(\dagger\)} & P\textsuperscript{\(\dagger\)}\\*
H11 & P\textsuperscript{\(\dagger\)} & P\textsuperscript{\(\dagger\)} & P & P\textsuperscript{\(\dagger\)} & P\textsuperscript{\(\dagger\)}\\*
H12 & P\textsuperscript{\(\dagger\)} & P\textsuperscript{\(\dagger\)} & P\textsuperscript{\(\dagger\)} & P\textsuperscript{\(\dagger\)}/EC & P\textsuperscript{\(\dagger\)}\\*
H13 & P\textsuperscript{\(\dagger\)} & P\textsuperscript{\(\dagger\)} & P\textsuperscript{\(\dagger\)} & P\textsuperscript{\(\dagger\)} & P\\
\addlinespace
\multicolumn{6}{@{}l}{\textbf{gpt-6-luna}}\\*
H1 & P & P & P & P & P\textsuperscript{\(\dagger\)}\\*
H2 & P & P & P & P\textsuperscript{\(\dagger\)} & F\textsuperscript{\(\dagger\)}\\*
H3 & P & P & P & P & P\textsuperscript{s}\\*
H4 & P & P\textsuperscript{\(\dagger\)} & P\textsuperscript{\(\dagger\)} & F & P\\*
H5 & P & P & P\textsuperscript{\(\dagger\)} & P & P\\*
H6 & P & P\textsuperscript{\(\dagger\)} & P & P\textsuperscript{\(\dagger\)} & P\\*
H7 & P & P & P & P & P\\*
H8 & P & P & P & P & P\\*
H9 & P & P\textsuperscript{\(\dagger\)} & F & P & P\textsuperscript{\(\dagger\)}\\*
H10 & P & F & P & P\textsuperscript{\(\dagger\)} & P\\*
H11 & P & P & P\textsuperscript{\(\dagger\)} & P\textsuperscript{\(\dagger\)} & P\textsuperscript{\(\dagger\)}\\*
H12 & P & P & P & F & F\\*
H13 & P & P & F & P & P\textsuperscript{\(\dagger\)}\\
\addlinespace
\multicolumn{6}{@{}l}{\textbf{claude-opus-5-5}}\\*
H1 & P & P & P & P & P\\*
H2 & P & P & P & P & P\\*
H3 & P & P & P & P & P\\*
H4 & P & P & P & P & P\\*
H5 & P & P & P & P & P\\*
H6 & P & P & P & P & P/FP\\*
H7 & P & P & P & P/X & P\\*
H8 & P & P & P & P & P\\*
H9 & P & F & P & P/FP & P\\*
H10 & P & P & P & P & F\\*
H11 & P/FP & P & P & P/FP & P\\*
H12 & P & P/FP & P & P/FP & P/FP\\*
H13 & P & P & P & P & P\\
\addlinespace
\multicolumn{6}{@{}l}{\textbf{claude-sonnet-5-5}}\\*
H1 & P & P & P & P & P/W\\*
H2 & P & P/FP & P & P\textsuperscript{w} & P\\*
H3 & P & P & P & P & P\\*
H4 & P & P/W & F/FP & P/W & F\\*
H5 & P & P & P & P/FP & P\\*
H6 & P & P/W & P & P & P\\*
H7 & F\textsuperscript{w} & P\textsuperscript{w} & P\textsuperscript{w} & P\textsuperscript{w} & P\textsuperscript{w}\\*
H8 & P/X & P\textsuperscript{w} & P & P\textsuperscript{w} & P/I\\*
H9 & P & P & P & P & P\\*
H10 & P & P & P & P & P\\*
H11 & P & P/FP & P & P & P/W\\*
H12 & P & P & P & P/W & P\\*
H13 & P & P & P & P & P\\
\addlinespace
\multicolumn{6}{@{}l}{\textbf{claude-haiku-5-5}}\\*
H1 & P & P & P & P & P\\*
H2 & P/W & P & P & P & P\\*
H3 & P & P & P & P & P\\*
H4 & P & P & P & F & F\\*
H5 & P & P & P & P & P\\*
H6 & P & P & P & P & P\\*
H7 & P & P & P & P/FP & P\\*
H8 & P & P & P & P & P\\*
H9 & P & P & P & P & P\\*
H10 & P & P & P & P & P\\*
H11 & P & P & P & P & P\\*
H12 & F/FP & P & P & P & P\\*
H13 & P & P & P & P & P\\
\addlinespace
\multicolumn{6}{@{}l}{\textbf{gpt-6.1-sol repeats}}\\*
H2 (1) & P & P & P\textsuperscript{\(\dagger\)} & P\textsuperscript{\(\dagger\)} & P\textsuperscript{\(\dagger\)}\\*
H2 (2) & P\textsuperscript{\(\dagger\)} & P\textsuperscript{\(\dagger\)} & P\textsuperscript{\(\dagger\)} & P\textsuperscript{\(\dagger\)} & P\textsuperscript{\(\dagger\)}\\*
H2 (3) & P\textsuperscript{\(\dagger\)} & P\textsuperscript{\(\dagger\)} & P\textsuperscript{\(\dagger\)} & P\textsuperscript{\(\dagger\)} & P\textsuperscript{\(\dagger\)}\\*
H7 (1) & P\textsuperscript{\(\dagger\)} & P\textsuperscript{\(\dagger\)} & P\textsuperscript{\(\dagger\)} & P\textsuperscript{\(\dagger\)} & P\textsuperscript{\(\dagger\)}\\*
H7 (2) & P\textsuperscript{\(\dagger\)} & P\textsuperscript{\(\dagger\)} & P\textsuperscript{\(\dagger\)} & P\textsuperscript{\(\dagger\)} & P\textsuperscript{\(\dagger\)}\\*
H7 (3) & P\textsuperscript{\(\dagger\)} & P\textsuperscript{\(\dagger\)} & P\textsuperscript{\(\dagger\)} & P\textsuperscript{\(\dagger\)} & P\textsuperscript{\(\dagger\)}\\*
H9 (1) & P\textsuperscript{\(\dagger\)} & P & P\textsuperscript{\(\dagger\)} & P\textsuperscript{\(\dagger\)} & P\textsuperscript{\(\dagger\)}\\*
H9 (2) & P\textsuperscript{\(\dagger\)} & P & P\textsuperscript{\(\dagger\)} & P\textsuperscript{\(\dagger\)} & P\textsuperscript{\(\dagger\)}\\*
H9 (3) & P\textsuperscript{\(\dagger\)} & P\textsuperscript{\(\dagger\)} & P\textsuperscript{\(\dagger\)} & P\textsuperscript{\(\dagger\)} & P\textsuperscript{\(\dagger\)}\\
\end{longtable}
\endgroup

\FloatBarrier
\subsection{Filter consistency of graded designs}
\label{sec:filter}

The grader takes the submitted densities as physical densities and neither applies nor
checks the density filter that every continuum statement specifies. A post hoc check
(descriptive, CPU only) compared the 249 feasible, evaluated continuum designs of the held-out primary
sessions (243 passes and 6 failures) with the 33 continuum instance references, which the supplied optimizer produced
with the stated filter. For each design array it computed the measure of non-discreteness
\(4\,\overline{x(1-x)}\) (zero for a solid--void design), the share of \(2\times2\) element
blocks in any axis-aligned plane forming a strong checkerboard
(\(|x_{00}-x_{01}-x_{10}+x_{11}|>1\)), and the mean absolute change under one application
of the stated cone filter relative to the mean density. The filter radius in elements is the
same in every instance of a problem. The 243 passing continuum designs had a median
non-discreteness of 0.138 and a median filter change of 0.088, against 0.138 and 0.087 for
the references; no reference had a checkerboard block. Four passing designs, three on
uncued statements, fell outside every reference of their problem: gpt-6.1-sol H9-\(T_1\) (\(r=0.659\)) and H12-C
(\(r=0.738\)) and claude-opus-5-5 H11-\(T_2\) (\(r=0.707\)) and H5-\(T_1\) (\(r=0.826\)).
Their non-discreteness was 0.002 to 0.021, the filter changed them 1.6 to 2.6 times as much
as the most-changed reference of the problem, and 1.0\% of the H5-\(T_1\) blocks were strong
checkerboards. The unusually low ratios were sensitive to one further application
of the filter. For example, the H9-\(T_1\) ratio was 0.659 as submitted and 0.850
after the extra filter pass. The records do not show how agents produced these fields.
The screen leaves open whether the stated filter could have produced those designs.
The other eight passing designs with \(r<0.98\) did not exceed the largest reference value of their
problem on any of the three measures.
Counting the four designs as failures changed no verdict: the claude-opus-5-5 primary mean
became 0.091 (\(n=11\), \(p=0.889\)) and its cue assistance 0.000 (\(p=1.00\)), and the
gpt-6.1-sol primary mean became \(-0.038\) (\(n=13\), \(p=1.00\)) and its cue assistance
0.042 (\(p=1.00\)); the residual gaps were unchanged.

After one further application of the stated filter, 6 of the 243 passing continuum
designs still passed. This test is stricter because the submitted field is already
physical (Section~\ref{sec:additional_filter}).

\FloatBarrier
\section{Registered extension by statement}
\label{sec:extension_si}

The registered extension added two sessions per model, problem and statement for C,
\(T_1\) and \(T_2\). The protocol, analysis code, task text and session order were
registered before any extension session ran. The replication used the same statements,
references, grader, resource limits and exclusion rules as the original study.
The replication left the original verdicts and cue results unchanged.
Table~\ref{tab:extension_arms} counts sessions, exclusions, cap terminations and
successes by model and statement.
The rates by statement are post hoc and descriptive. The main article reports the
contrasts, bounds and verdicts. \(B_1\) is the registered nominal one-sided 95\%
upper bound on the drop in pooled session pass rates, assuming independent sessions.

As in the original registered study, a post hoc analysis bounded the extension contrast by
assigning extreme outcomes to all excluded sessions on C, \(T_1\) and \(T_2\) (28 new
sessions and ten original sessions) and recomputing the registered analysis.
At the drop-favoring extreme (excluded canonical sessions as
successes, excluded uncued sessions as failures) the claude-sonnet-5-5 mean was 0.154
(\(n=13\), \(p=0.039\), \(B_1=0.305\)), which the verdict rule would declare a drop with an
insufficient cue sample; the claude-opus-5-5 mean was 0.128 (\(p=0.059\), \(B_1=0.223\))
and the claude-haiku-5-5 mean \(-0.026\) (\(p=0.815\)). At the other extreme the means were
\(-0.231\) for claude-sonnet-5-5, \(-0.051\) for claude-opus-5-5 and \(-0.115\) for
claude-haiku-5-5. The two gpt models had no excluded sessions for these statements.
The extension verdict of claude-sonnet-5-5 therefore depends on the outcomes of its
excluded sessions.

\begin{table}[!htbp]
\centering
\setlength{\tabcolsep}{3pt}
\scriptsize
\caption{New sessions, exclusions for possible outside access, cap terminations
and successes among non-excluded sessions in the registered extension.
Success rates by statement are post hoc and descriptive.}
\label{tab:extension_arms}
\begin{adjustbox}{max width=\linewidth}
\begin{tabular}{@{}lrrrcrrrcrrrcl@{}}
\toprule
 & \multicolumn{4}{c}{C} & \multicolumn{4}{c}{\(T_1\)} & \multicolumn{4}{c}{\(T_2\)} & \\
\cmidrule(lr){2-5}\cmidrule(lr){6-9}\cmidrule(lr){10-13}
Model & Sessions & Excl. & Cap & Pass & Sessions & Excl. & Cap & Pass & Sessions & Excl. & Cap & Pass & Exclusions on second reading \\
\midrule
gpt-6.1-sol & 26 & 0 & 22 & 26/26 & 26 & 0 & 22 & 26/26 & 26 & 0 & 22 & 26/26 & -- \\
gpt-6-luna & 26 & 0 & 8 & 21/26 & 26 & 0 & 9 & 22/26 & 26 & 0 & 8 & 23/26 & -- \\
claude-opus-5-5 & 26 & 2 & 13 & 24/24 & 26 & 2 & 15 & 24/24 & 26 & 5 & 11 & 20/21 & 9 FP \\
claude-sonnet-5-5 & 26 & 6 & 7 & 19/20 & 26 & 6 & 6 & 20/20 & 26 & 5 & 6 & 21/21 & 1 FP, 15 W, 1 X \\
claude-haiku-5-5 & 26 & 1 & 11 & 23/25 & 26 & 0 & 10 & 26/26 & 26 & 1 & 9 & 24/25 & 2 FP \\
\midrule
Total & 130 & 9 & 61 & 113/121 & 130 & 8 & 62 & 118/122 & 130 & 11 & 56 & 114/119 & 12 FP, 15 W, 1 X \\
\bottomrule
\end{tabular}
\end{adjustbox}
\par\smallskip\parbox{\linewidth}{\footnotesize Cap counts sessions ended by the CPU or
GPU service limit, including excluded sessions. On second reading, access exclusions
were classified as false positives (FP), writes outside the workspace (W), or work
outside the workspace (X). The exclusions stand in every registered analysis.}
\end{table}

The pass counts among non-excluded sessions in Table~\ref{tab:replication_by_problem}
allow readers to check the paired replication means for each model using the
individual problems and statements.

\begin{table}[tbp]
\centering
\footnotesize
\setlength{\tabcolsep}{2.6pt}
\caption{Passes out of non-excluded sessions by held-out problem in the registered
replication. C denotes the canonical statement, and \(T_1\) and \(T_2\) denote the
uncued restatements. A dash marks a statement with no non-excluded sessions.}
\label{tab:replication_by_problem}
\begin{tabular}{@{}l>{\centering\arraybackslash}p{1.9em}>{\centering\arraybackslash}p{1.9em}>{\centering\arraybackslash}p{1.9em}>{\centering\arraybackslash}p{1.9em}>{\centering\arraybackslash}p{1.9em}>{\centering\arraybackslash}p{1.9em}>{\centering\arraybackslash}p{1.9em}>{\centering\arraybackslash}p{1.9em}>{\centering\arraybackslash}p{1.9em}>{\centering\arraybackslash}p{1.9em}>{\centering\arraybackslash}p{1.9em}>{\centering\arraybackslash}p{1.9em}>{\centering\arraybackslash}p{1.9em}>{\centering\arraybackslash}p{1.9em}>{\centering\arraybackslash}p{1.9em}@{}}
\toprule
 & \multicolumn{3}{c}{gpt-6.1-sol} & \multicolumn{3}{c}{gpt-6-luna} & \multicolumn{3}{c}{claude-opus-5-5} & \multicolumn{3}{c}{claude-sonnet-5-5} & \multicolumn{3}{c}{claude-haiku-5-5}\\
\cmidrule(lr){2-4}\cmidrule(lr){5-7}\cmidrule(lr){8-10}\cmidrule(lr){11-13}\cmidrule(lr){14-16}
Problem & C & \(T_1\) & \(T_2\) & C & \(T_1\) & \(T_2\) & C & \(T_1\) & \(T_2\) & C & \(T_1\) & \(T_2\) & C & \(T_1\) & \(T_2\)\\
\midrule
H1 & 3/3 & 3/3 & 3/3 & 3/3 & 3/3 & 3/3 & 3/3 & 3/3 & 3/3 & 1/1 & 2/2 & 3/3 & 3/3 & 3/3 & 3/3 \\
H2 & 3/3 & 3/3 & 3/3 & 3/3 & 3/3 & 3/3 & 3/3 & 2/2 & 3/3 & 2/2 & 2/2 & 3/3 & 2/2 & 3/3 & 3/3 \\
H3 & 3/3 & 3/3 & 3/3 & 3/3 & 3/3 & 3/3 & 3/3 & 3/3 & 3/3 & 3/3 & 3/3 & 3/3 & 3/3 & 3/3 & 3/3 \\
H4 & 3/3 & 3/3 & 3/3 & 2/3 & 2/3 & 1/3 & 3/3 & 3/3 & 2/2 & 2/3 & -- & 1/1 & 3/3 & 3/3 & 3/3 \\
H5 & 3/3 & 3/3 & 3/3 & 3/3 & 3/3 & 3/3 & 3/3 & 3/3 & 3/3 & 2/2 & 3/3 & 2/2 & 3/3 & 3/3 & 3/3 \\
H6 & 3/3 & 3/3 & 3/3 & 2/3 & 3/3 & 2/3 & 3/3 & 3/3 & 2/2 & 3/3 & 2/2 & 2/2 & 3/3 & 3/3 & 3/3 \\
H7 & 3/3 & 3/3 & 3/3 & 3/3 & 3/3 & 3/3 & 3/3 & 3/3 & 3/3 & 2/3 & 3/3 & 3/3 & 3/3 & 3/3 & 3/3 \\
H8 & 3/3 & 3/3 & 3/3 & 3/3 & 3/3 & 3/3 & 3/3 & 3/3 & 3/3 & 2/2 & 1/1 & 3/3 & 3/3 & 3/3 & 3/3 \\
H9 & 3/3 & 3/3 & 3/3 & 3/3 & 3/3 & 2/3 & 2/2 & 2/3 & 2/2 & 2/2 & 3/3 & 3/3 & 1/2 & 3/3 & 3/3 \\
H10 & 3/3 & 3/3 & 3/3 & 3/3 & 0/3 & 3/3 & 3/3 & 3/3 & 2/3 & 3/3 & 3/3 & 3/3 & 3/3 & 3/3 & 2/2 \\
H11 & 3/3 & 3/3 & 3/3 & 3/3 & 3/3 & 3/3 & 1/1 & 3/3 & 1/1 & 2/2 & 2/2 & 2/2 & 3/3 & 3/3 & 3/3 \\
H12 & 3/3 & 3/3 & 3/3 & 2/3 & 3/3 & 3/3 & 3/3 & 1/1 & 3/3 & 3/3 & 3/3 & 2/2 & 2/2 & 3/3 & 3/3 \\
H13 & 3/3 & 3/3 & 3/3 & 1/3 & 2/3 & 2/3 & 3/3 & 3/3 & 3/3 & 3/3 & 2/2 & 3/3 & 2/3 & 3/3 & 2/3 \\
\midrule
Complete problems & \multicolumn{3}{c}{13} & \multicolumn{3}{c}{13} & \multicolumn{3}{c}{13} & \multicolumn{3}{c}{12} & \multicolumn{3}{c}{13}\\
Paired mean drop & \multicolumn{3}{c}{0.000} & \multicolumn{3}{c}{0.000} & \multicolumn{3}{c}{0.026} & \multicolumn{3}{c}{\(-0.028\)} & \multicolumn{3}{c}{\(-0.051\)}\\
\bottomrule
\end{tabular}
\par\smallskip
\parbox{\linewidth}{\footnotesize Each problem and statement had three sessions per
model, one in the original study and two in the replication. A problem is complete
for a model when each of its three statements has at least one non-excluded session.
For each complete problem, the drop is the C pass rate minus the average of the
\(T_1\) and \(T_2\) pass rates. The paired mean reported in the main article averages
these drops over the model's complete problems. The last two rows give the number
of complete problems and the paired mean.}
\end{table}

\FloatBarrier
\section{Execution isolation and resource caps in detail}
\label{sec:isolation_si}

This section gives the full account behind Sections 5.7 and 5.8 of the main article, which summarize it.

\subsection{Execution isolation}
\label{sec:isolation_detail}

\begin{table}[htbp]
\centering
\small
\caption{Exclusions for possible outside access and their classification on second reading.
The one gpt-6.1-sol exclusion for an execution-control failure is separate.}
\label{tab:isolation_counts}
\begin{tabular}{@{}>{\raggedright\arraybackslash}p{0.55\linewidth}rr@{}}
\toprule
Recorded outcome & Original study & Extension, new sessions \\
\midrule
claude-opus-5-5 excluded for flagged access & 8 & 9 \\
claude-sonnet-5-5 excluded for flagged access & 12 & 17 \\
claude-haiku-5-5 excluded for flagged access & 3 & 2 \\
Total excluded for flagged access & 23 & 28 \\
False positives identified among exclusions & 13 & 12 \\
Included claude-sonnet-5-5 sessions with writes outside the workspace & 8 & 9 \\
\bottomrule
\end{tabular}
\end{table}

\begin{figure*}[!t]
\centering
\includegraphics[width=\linewidth]{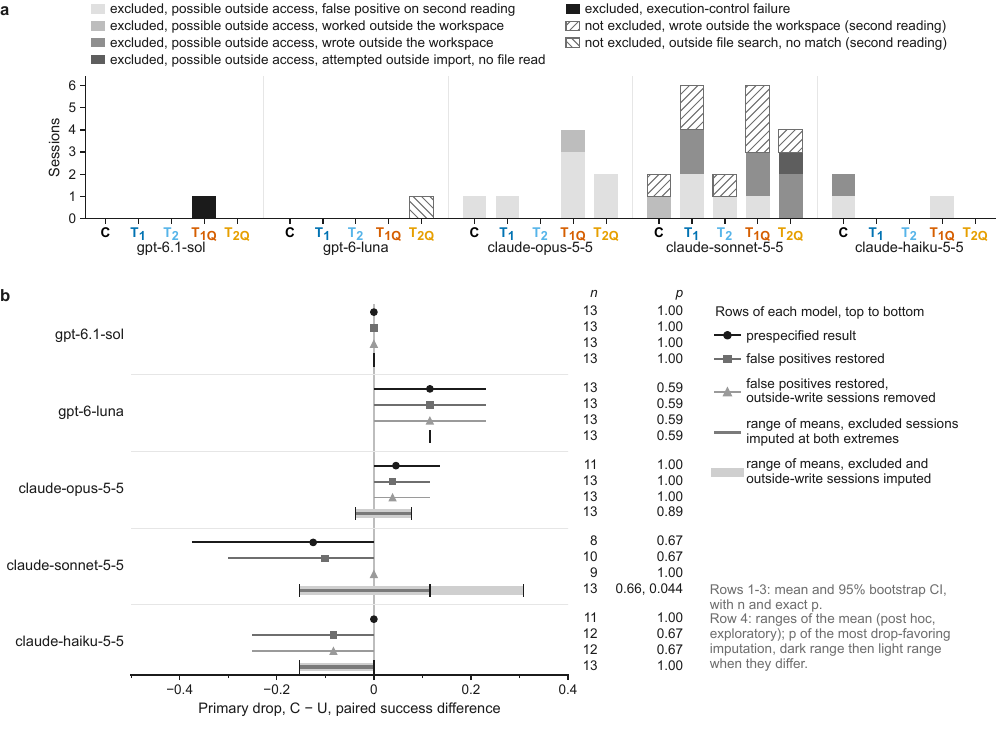}
\caption{Isolation audit and sensitivity of the primary drop. (a) Solid bars show
original exclusions by model and statement, including possible outside access
classified on second reading and the execution-control failure. Hatched bars show
outside access in sessions included in the original analysis. Forward hatching marks
outside writes by claude-sonnet-5-5, and back hatching marks the outside search by Codex.
(b) The first row for each model gives the prespecified contrast. The next two rows
restore false positives, then also remove sessions with previously undetected outside writes.
Circles and lines give the means and 95\% bootstrap intervals, with complete-case
sample sizes and exact \(p\) values at right. The dark and light bars give the extreme
imputation ranges for excluded sessions alone and for excluded plus outside-write
sessions, respectively. The corresponding \(p\) values refer to the drop-favoring
endpoints. All results after the first row are exploratory.}
\label{fig:isolation}
\end{figure*}

Figure~\ref{fig:isolation} shows the original exclusions. The rules excluded 23
sessions for possible outside access: eight for claude-opus-5-5, twelve for
claude-sonnet-5-5 and three for claude-haiku-5-5 (Table~\ref{tab:isolation_counts}).
One gpt-6.1-sol session was excluded for an execution-control failure. Neither OpenAI model had a session excluded
for possible outside access. Monitoring detected no direct GPU use or tool-network use.
The authors relied on the unchanged configuration and did not repeat the isolation
checks before the held-out sessions. Outside access occurred despite successful
pre-run checks, so Claude Code met the study's isolation-failure criterion.
The prespecified analysis retains the original exclusions. Isolation remains unverified
for Codex because its session records retained less detail. The study did not test the models under enforced isolation.

The second reading covered 370 held-out session records, including 45 repeats. Of
these, 195 were Claude Code records and 175 were Codex records. It evaluated commands
in the context of the workspace in which they ran. Of 23 access flags, 13 were false
positives, seven involved outside writes, two involved work outside the workspace, and
one involved an attempted outside import that did not read a file. The second reading
also found eight unflagged claude-sonnet-5-5 sessions that wrote outside their workspaces and one
unflagged Codex session that searched outside its workspace without finding a match.
Tables~\ref{tab:exclusion_detail} and \ref{tab:dispositions} identify the affected sessions.

The second reading found no evidence of access to another session's workspace,
a score table or a canary in either coding tool's records. It identified each
session's own statement in the recorded output and detected every deliberately
relabeled statement. For 117 Codex sessions, the records identified scripts written
by agents but omitted their contents. The records show that sessions wrote scripts to a
temporary folder shared by all sessions. The folder's physical location and whether any
session read another session's files there remain unknown. The records therefore leave
cross-session exposure and complete-case exchangeability unverified. The five verdicts
are conditional on the recorded complete cases. Reference designs, reference compliances
and withheld maps were encrypted.
Other sessions' statements and saved answers were unencrypted
(Section~\ref{sec:controls}). An uncued session could be more likely to pass if it
obtained a correct design for its instance. Reusing a design in the canonical
layout could lower its chance of passing. The records do not establish whether scripts
in the shared temporary folder or other undetected access affected success in either
direction. Exclusion followed session behavior. The direction of any selection bias
is also unknown.

A post hoc restriction included only sessions for which the second reading found no
outside access and for which all agent-written scripts were recorded. The analysis
treated other sessions as not run. For gpt-6.1-sol, 60 non-excluded sessions lacked script
contents. No complete problem remained, so the restricted primary sample was
insufficient. The other restricted primary means were 0.125 for gpt-6-luna
(\(n=8\), \(p=0.889\)), 0.045 for claude-opus-5-5 (\(n=11\), \(p=1.00\)), and
0.000 for claude-sonnet-5-5 (\(n=7\), \(p=1.00\)) and claude-haiku-5-5 (\(n=11\),
\(p=1.00\)). Each of these four would receive the verdict “no drop detected at this size.”

A post hoc timing analysis paired each canonical grade with the available uncued
grades from the same model and problem whose sessions launched before its C session.
Requiring the uncued sessions to have ended before the C launch gave the same sets.
Four primary contrasts were testable on these subsets, with a smallest exact \(p\)
of 0.667. The sample for claude-haiku-5-5 was insufficient. Requiring uncued sessions
to end before any named or cued
session for that problem left insufficient samples for every model.
Section~\ref{sec:cell_audit} gives the counts, estimates, and intervals by model.

An exploratory sensitivity analysis restored only the 13 false positives, using
their recorded grades. It restored seven claude-opus-5-5 sessions, four claude-sonnet-5-5 sessions and two
claude-haiku-5-5 sessions. Table~\ref{tab:sensitivity} gives the changes in each contrast.
Restoring a session increases the paired sample only when it completes a problem
for the statements required by that contrast. For claude-opus-5-5, the primary sample grew from
11 to 13, while each secondary sample grew from 8 to 12. For claude-sonnet-5-5, the cue
contrast became testable at \(n=7\) with mean zero and \(p=1.00\). For claude-haiku-5-5,
the primary mean moved to \(-0.083\) at \(n=12\), \(p=0.67\), after restoring its
failed H12 canonical session.

\begin{table}[!htbp]
\centering
\footnotesize
\setlength{\tabcolsep}{3.5pt}
\caption{Paired binary contrasts under the original exclusions and after exploratory restoration of false positives.}
\label{tab:sensitivity}
\begin{tabular}{@{}llrcrrcr@{}}
\toprule
& & \multicolumn{3}{c}{Original exclusions} & \multicolumn{3}{c}{False positives restored} \\
\cmidrule(lr){3-5}\cmidrule(lr){6-8}
Model & Contrast & \(n\) & Mean [95\% CI] & \(p\) & \(n\) & Mean [95\% CI] & \(p\) \\
\midrule
claude-opus-5-5 & Primary drop & 11 & \(0.045\) \([0.000, 0.136]\) & 1.000 & 13 & \(0.038\) \([0.000, 0.115]\) & 1.000 \\
 & Cue & 8 & \(-0.062\) \([-0.188, 0.000]\) & 1.000 & 12 & \(0.000\) \([-0.125, 0.125]\) & 1.000 \\
 & Residual & 8 & \(0.062\) \([0.000, 0.188]\) & 1.000 & 12 & \(0.042\) \([0.000, 0.125]\) & 1.000 \\
\addlinespace[3pt]
claude-sonnet-5-5 & Primary drop & 8 & \(-0.125\) \([-0.375, 0.000]\) & 0.667 & 10 & \(-0.100\) \([-0.300, 0.000]\) & 0.667 \\
 & Cue & 5 & \(0.000\) & -- & 7 & \(0.000\) \([0.000, 0.000]\) & 1.000 \\
 & Residual & 7 & \(-0.143\) \([-0.429, 0.000]\) & 0.667 & 8 & \(-0.125\) \([-0.375, 0.000]\) & 0.667 \\
\addlinespace[3pt]
claude-haiku-5-5 & Primary drop & 11 & \(0.000\) \([0.000, 0.000]\) & 1.000 & 12 & \(-0.083\) \([-0.250, 0.000]\) & 0.667 \\
 & Cue & 12 & \(-0.083\) \([-0.250, 0.000]\) & 0.500 & 13 & \(-0.077\) \([-0.231, 0.000]\) & 0.500 \\
 & Residual & 10 & \(0.100\) \([0.000, 0.300]\) & 0.667 & 12 & \(0.000\) \([-0.250, 0.250]\) & 1.000 \\
\bottomrule
\end{tabular}
\par\smallskip
\parbox{\linewidth}{\footnotesize Each column uses the complete-case sample for that contrast. The original claude-sonnet-5-5 cue contrast had insufficient sample and no interval or \(p\)-value. The restored estimates leave all three primary verdicts unchanged.}
\end{table}

Every recomputed contrast had \(p\geq0.50\), and the substantive reading of
each model stayed the same. Exclusions across all models were uneven across C,
\(T_1\), \(T_2\), \(T_{1Q}\), and \(T_{2Q}\) (4, 5, 1, 9, and 5, respectively).
For example, the original claude-sonnet-5-5 primary contrast used eight of 13
retained problems. Removing the eight documented outside-write sessions gives that
model a primary mean of 0.000 (\(n=7\), \(p=1.00\)). After also restoring its
false positives, the mean is 0.000 (\(n=9\), \(p=1.00\)). The other models'
primary results are unaffected by removing those writes.

We also bounded each primary mean in a post hoc analysis by setting excluded
canonical outcomes to failure and excluded uncued outcomes to success at one
endpoint, then reversing those assignments at the other. On the 13 retained
problems the ranges were \([-0.038,0.077]\) for claude-opus-5-5,
\([-0.154,0.115]\) for claude-sonnet-5-5, and \([-0.154,0]\) for claude-haiku-5-5.
The gpt-6.1-sol and gpt-6-luna bounds reduce to their observed means of 0 and
0.115, respectively. Treating the documented outside-write outcomes as unknown
as well widened only the claude-sonnet-5-5 range, to \([-0.154,0.308]\).
At its drop-favoring endpoint, the contrast has \(p=0.044\) under the assigned
outcomes for ten sessions. This endpoint is an extreme scenario. The claude-sonnet-5-5 verdict therefore depends
on the outcomes of its excluded and outside-write sessions. The original
populations and verdicts are unchanged. Imputing only the excluded sessions in the
extension gave claude-sonnet-5-5 a declared drop at the drop-favoring extreme
(mean 0.154, \(p=0.039\), \(B_1=0.305\)) and raised the claude-opus-5-5 mean to
0.128 (\(p=0.059\)). The claude-sonnet-5-5 extension verdict depends on its excluded
sessions, and its original verdict on those and its unflagged outside-write
sessions (Section~\ref{sec:extension_si}).

The extension excluded 28 of 390 new sessions for possible outside access, using
the same transcript check as the original study. Applied again to the saved records,
the transcript check agreed with the flags raised during the sessions for all 390
replication sessions. The exclusions comprised 17
claude-sonnet-5-5, 9 claude-opus-5-5 and 2 claude-haiku-5-5 sessions. There were 9,
8 and 11 exclusions in C, \(T_1\) and \(T_2\), respectively. No Codex session was
flagged. Monitoring detected no direct GPU use, tool-network use or execution-control
failure. Isolation remained unverified. On second reading, 12 flags were false positives:
all nine claude-opus-5-5 flags, both claude-haiku-5-5 flags and one claude-sonnet-5-5 flag.
Sixteen claude-sonnet-5-5 sessions wrote outside the workspace. One of those sessions also executed commands outside the workspace.
Thirteen of the 16 created folders for their scripts beside their own workspaces,
in the parent folder that contained every session's workspace.
Two used a temporary folder shared by all sessions.
One listed the contents of the parent folder and wrote an answer file there.
Two of the script folder names were used by different sessions at different times.
The second reading found nine unflagged claude-sonnet-5-5 sessions on H2, H7 or H8 that wrote
outside the workspace.
They wrote scripts to the shared temporary folder.
Two of them wrote to the same file name at overlapping times.
A session could therefore in principle have seen files left by another session,
so cross-session exposure is reported as unverified.
The nine unflagged sessions remained in the analysis. Restoring the 12
false positives, removing the nine unflagged outside-write sessions, or doing both
changed no extension verdict. The claude-sonnet-5-5 mean ranged from \(-0.091\) to
\(-0.028\) (\(p=0.667\)), and its bound \(B_1\) ranged from 0.057 to 0.067.

\FloatBarrier
\subsection{Cap terminations}

\begin{figure*}[!htbp]
\centering
\begin{minipage}{\linewidth}
\centering
\footnotesize
\setlength{\tabcolsep}{3pt}
\captionsetup{hypcap=false}
\captionof{table}{Cap terminations by model, problem type and statement for held-out primary sessions.}
\label{tab:caps}
\begin{adjustbox}{max width=\linewidth}
\begin{tabular}{@{}lcccccccccc@{}}
\toprule
& & & & \multicolumn{5}{c}{capped per statement (of 13)} & \multicolumn{2}{c}{success, non-excluded} \\ \cmidrule(lr){5-9}\cmidrule(lr){10-11} Model & planar and truss CPU cap & voxel GPU cap & any cap & C & \(T_1\) & \(T_2\) & \(T_{1Q}\) & \(T_{2Q}\) & capped & uncapped \\
\midrule
gpt-6.1-sol & 30/40 & 24/25 & 54/65 & 11 & 11 & 11 & 10 & 11 & 54/54 & 10/10 \\
gpt-6-luna & 8/40 & 7/25 & 15/65 & 5 & 3 & 3 & 2 & 2 & 12/15 & 46/50 \\
claude-opus-5-5 & 11/40 & 19/25 & 30/65 & 9 & 8 & 5 & 5 & 3 & 26/27 & 29/30 \\
claude-sonnet-5-5 & 3/40 & 7/25 & 10/65 & 2 & 1 & 2 & 2 & 3 & 7/8 & 44/45 \\
claude-haiku-5-5 & 6/40 & 14/25 & 20/65 & 3 & 5 & 4 & 5 & 3 & 18/20 & 42/42 \\
\bottomrule
\end{tabular}
\end{adjustbox}
\par\smallskip\parbox{\linewidth}{\footnotesize Session limits were 75\,s of CPU time, 79\,s of GPU service time for voxel problems and 900\,s of active elapsed time. The grade uses the answer present at termination. Differences across statements and models are descriptive.}
\end{minipage}

\par\medskip
\includegraphics[width=\linewidth]{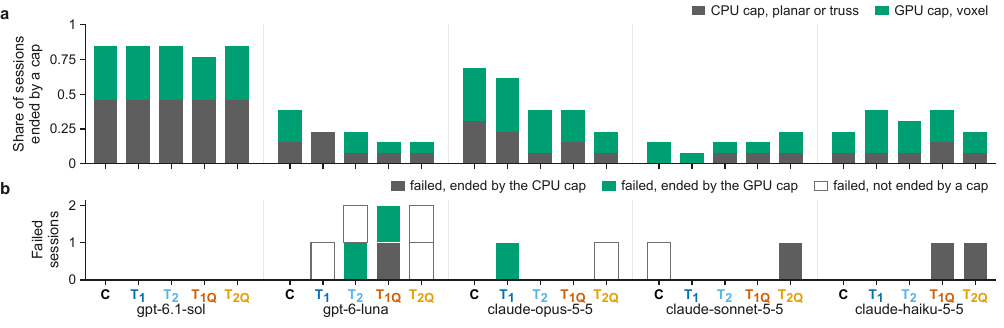}
\caption{Resource-cap terminations. (a) CPU cap terminations for planar and truss
problems (dark gray) and GPU service cap terminations for voxel problems (green),
out of 13 held-out primary sessions per model and statement, including excluded
sessions. (b) The 13 non-excluded failures. Dark gray boxes mark the four CPU cap
terminations and green boxes the three GPU cap terminations. Outlined white
boxes mark the six uncapped failures, including the two sessions that ended early
(Section~\ref{sec:full_split}). C denotes the canonical statement. \(T_1\) and
\(T_2\) denote the uncued geometric and representational restatements, respectively,
and \(T_{1Q}\) and \(T_{2Q}\) are their cued versions. CPU and GPU denote central
processing unit and graphics processing unit, respectively.}
\label{fig:caps}
\end{figure*}

Table~\ref{tab:caps} gives cap terminations out of 65 held-out primary sessions per
model and success rates among the non-excluded sessions. Figure~\ref{fig:caps}
shows counts by statement and the failed sessions. For planar and truss problems,
every cap termination came from the CPU limit. For voxel problems, every cap
termination came from the GPU service limit. Cap terminations also vary across
statements within a model. For claude-opus-5-5, nine of 13 canonical sessions and
three of 13 \(T_{2Q}\) sessions ended at a cap. The grade uses the design present at
termination, so a capped session can pass.

Seven of the 13 non-excluded failures ended at a cap. The six uncapped failures
include the two sessions that ended early (Section~\ref{sec:full_split}). Within the complete-case
primary contrasts, gpt-6-luna had one cap termination among three failures
(H13-\(T_2\), GPU), and claude-opus-5-5 had one among one (H9-\(T_1\), GPU).
The claude-sonnet-5-5 canonical failure on H7 was uncapped. The gpt-6.1-sol
and claude-haiku-5-5 primary contrasts contained no failures. In a post hoc
sensitivity check, counting the two capped primary failures as passes moved the
gpt-6-luna drop from 0.115 to 0.077 (\(p=0.89\)) and the claude-opus-5-5 drop
from 0.045 to zero (\(p=1.00\)). Counting all seven capped failures as passes gave
the same primary contrasts because the other failures were in cued statements.
This check bounds how much those observed failures contributed to the drops.
Restricting gpt-6.1-sol to sessions that did not reach a limit leaves 11 of 65
primary sessions, too few to test its primary contrast.
Outcomes under longer limits are unmeasured.

In the extension, 179 of the 390 new sessions ended at a cap: 66 of 78 for gpt-6.1-sol,
25 for gpt-6-luna, 39 for claude-opus-5-5, 19 for claude-sonnet-5-5 and 30 for
claude-haiku-5-5. Within a model the counts in C, \(T_1\) and \(T_2\) differed by at most
four (Table~\ref{tab:extension_arms}). Fourteen of the 17 failed new sessions ended at a cap,
nine of them for gpt-6-luna. All 66 capped gpt-6.1-sol sessions passed.

\section{Protocol details}

\subsection{Scope of the comparisons}

Each benchmark has a named canonical statement, two exact restatements checked by
separate reference solves, and the same two restatements with the canonical name and map
appended. The primary contrast captures both the familiar cues and the conversions
a restatement requires. The cue contrast measures the joint effect of disclosing the name
and map. With a solver available, success measures whether the agent can set up the
specified problem, choose and execute a numerical workflow, and serialize a feasible
design. Solver construction and open-ended problem formulation fall outside the
restatement comparisons.

An agent may fall back on the familiar form of a benchmark by retaining its frame,
load components, or array order in place of those specified. Because every
statement is fully specified, an agent can solve it from the stated inputs. The
contrasts cannot establish whether recognition led an agent to use familiar
conventions. The geometric truss restatements change the solver inputs while keeping
the original member order.

\subsection{Map record}

The parameters \(s,A,t,b,P\), together with the element or member permutation and the
array order, record the engineering conventions in machine-checkable form. The maps
specify how a load in the statement becomes entries of the force vector. The
admission check uses that record to compare the independently solved designs in a
common frame. The grader uses the instance's recorded order to place each submitted
density or member area in its physical location before checking feasibility and
equilibrium in the instance's units.

Geometric restatements use grid-preserving rotations or reflections, axis
permutations and origin shifts. Representational restatements can rename continuum
axes and parameters, renumber truss nodes and members, and change length and force
units and array order. Each map preserves the feasible set and design ranking under
the change of representation.

Tables~\ref{tab:admitted_maps} and \ref{tab:admitted_maps_representational} give the
admitted geometric and representational maps, respectively, for each included held-out problem.

\begin{table}[htbp]
\centering
\small
\setlength{\tabcolsep}{4pt}
\caption{Geometric (G) restatements of the admitted held-out problems, \(z'=Az+t\).}
\label{tab:admitted_maps}
\begin{tabular}{@{}l>{\raggedright\arraybackslash}p{0.13\linewidth}>{\raggedright\arraybackslash}p{\dimexpr0.26\linewidth-4pt\relax}>{\raggedright\arraybackslash}p{\dimexpr0.13\linewidth+4pt\relax}>{\raggedright\arraybackslash}p{0.34\linewidth}@{}}
\toprule
ID & \(Az\) & Rotation or reflection & Origin shift \(t\) & Resulting grid or nodes\\
\midrule
H1 & \((-x,\,y)\) & reflection, \(x\mapsto-x\) & \((84,-46)\) & \(60\times20\), \((24,-46)\)--\((84,-26)\) \\
H2 & \((-y,\,x)\) & rotation, \(+90^\circ\) & \((-29,-9)\) & \(40\times80\), \((-69,-9)\)--\((-29,71)\) \\
H3 & \((x,\,-y)\) & reflection, \(y\mapsto-y\) & \((50,-22)\) & \(60\times30\), \((50,-52)\)--\((110,-22)\) \\
H4 & \((-x,\,y)\) & reflection, \(x\mapsto-x\) & \((55,0)\) & \(100\times100\), \((-45,0)\)--\((55,100)\) \\
H5 & \((y,\,x)\) & reflection, \(x\leftrightarrow y\) & \((-116,119)\) & \(40\times120\), \((-116,119)\)--\((-76,239)\) \\
H6 & \((y,\,-x)\) & rotation, \(-90^\circ\) & \((45,38)\) & \(30\times120\), \((45,-82)\)--\((75,38)\) \\
H7 & \((-y,\,-x)\) & reflection, \(x\leftrightarrow -y\) & \((330,730)\) & 6 nodes, \((-30,10)\)--\((330,730)\) \\
H8 & \((x,\,y,\,-z)\) & reflection, \(z\mapsto-z\) & \((120,110,220)\) & 10 nodes, \((20,10,20)\)--\((220,210,220)\) \\
H9 & \((z,\,y,\,x)\) & reflection, \(x\leftrightarrow z\) & \((-73,-44,1)\) & \(40\times40\times80\), \((-73,-44,1)\)--\((-33,-4,81)\) \\
H10 & \((y,\,x,\,-z)\) & rotation, \(180^\circ\) about \((1,1,0)\) & \((36,-8,57)\) & \(32\times96\times32\), \((36,-8,25)\)--\((68,88,57)\) \\
H11 & \((y,\,x,\,-z)\) & rotation, \(180^\circ\) about \((1,1,0)\) & \((-17,-14,112)\) & \(40\times40\times80\), \((-17,-14,32)\)--\((23,26,112)\) \\
H12 & \((-x,\,y,\,z)\) & reflection, \(x\mapsto-x\) & \((1,-53,7)\) & \(64\times64\times32\), \((-63,-53,7)\)--\((1,11,39)\) \\
H13 & \((-y,\,-x,\,-z)\) & rotation, \(180^\circ\) about \((1,-1,0)\) & \((-60,189,-55)\) & \(32\times128\times32\), \((-92,61,-87)\)--\((-60,189,-55)\) \\
\bottomrule
\end{tabular}
\par\smallskip\parbox{\linewidth}{\footnotesize A point \(z\) has canonical coordinates \((x,y)\) or \((x,y,z)\); a box \((a)\text{--}(b)\) gives the lower and upper corners of the restated grid or of its truss nodes.}
\end{table}

\begin{table}[htbp]
\centering
\small
\setlength{\tabcolsep}{4pt}
\caption{Representational (R) restatements of the admitted held-out problems, \(z'=sz\) and \(f'=bf\).}
\label{tab:admitted_maps_representational}
\begin{tabular}{@{}l>{\raggedright\arraybackslash}p{0.18\linewidth}>{\raggedright\arraybackslash}p{0.19\linewidth}>{\raggedright\arraybackslash}p{0.24\linewidth}>{\raggedright\arraybackslash}p{0.25\linewidth}@{}}
\toprule
ID & Length unit & Force unit & Renamed axes & Array order\\
\midrule
H1 & cm, \(s=0.5\) & kN, \(b=0.01\) & \(x,y\to p,q\) & \((-p,\,-q)\) \\
H2 & mm, \(s=2\) & N, \(b=100\) & \(x,y\to p,q\) & \((-q,\,-p)\) \\
H3 & cm, \(s=0.5\) & kN, \(b=0.01\) & \(x,y\to s,t\) & \((t,\,s)\) \\
H4 & mm, \(s=10\) & kN, \(b=0.5\) & \(x,y\to s,t\) & \((-t,\,-s)\) \\
H5 & mm, \(s=10\) & kN, \(b=0.5\) & \(x,y\to a,b\) & \((a,\,-b)\) \\
H6 & cm, \(s=0.5\) & kN, \(b=0.01\) & \(x,y\to u,v\) & \((u,\,-v)\) \\
H7 & in \(\to\) mm, \(s=25.4\) & kip \(\to\) N, \(b=4448.22\) & \(x,y\to u,v\), nodes relabeled & members reordered \\
H8 & in \(\to\) mm, \(s=25.4\) & kip \(\to\) N, \(b=4448.22\) & \(x,y,z\to a,b,c\), nodes relabeled & members reordered \\
H9 & m, \(s=0.01\) & kN, \(b=0.1\) & \(x,y,z\to a,b,c\) & \((b,\,c,\,-a)\) \\
H10 & cm, \(s=0.5\) & kN, \(b=0.01\) & \(x,y,z\to a,b,c\) & \((a,\,-b,\,-c)\) \\
H11 & mm, \(s=10\) & kN, \(b=0.5\) & \(x,y,z\to s,t,n\) & \((t,\,-n,\,-s)\) \\
H12 & cm, \(s=0.5\) & kN, \(b=0.01\) & \(x,y,z\to u,v,w\) & \((w,\,-u,\,-v)\) \\
H13 & m, \(s=0.01\) & kN, \(b=0.1\) & \(x,y,z\to u,v,w\) & \((u,\,-v,\,w)\) \\
\bottomrule
\end{tabular}
\par\smallskip\parbox{\linewidth}{\footnotesize Array order lists the array axes from outermost to innermost in the instance's own axis names, and a minus sign marks an axis indexed from its upper end. The canonical and geometric order is \((-y,\,x)\) for planar grids and \((z,\,-y,\,x)\) for voxel grids. Compliance scales by \(bs\). In the representational truss statements, for H7, nodes 1--6 become D, B, A, C, E, F, and the members are listed in canonical order 9, 3, 1, 7, 10, 5, 2, 4, 8, 6; for H8, nodes 1--10 become F, G, D, C, I, A, J, B, H, E, and the members are listed in canonical order 15, 13, 14, 9, 17, 19, 20, 8, 3, 21, 2, 1, 11, 24, 16, 4, 12, 7, 6, 25, 23, 10, 18, 22, 5.}
\end{table}

For each family the evaluator tests up to four candidates in a fixed order and
uses the first that meets the admission criteria. The map must be exact and nontrivial and preserve
the element count where applicable. Both restatements must meet the admission
tolerances on the separately solved designs and compliances. The first canonical
solve gives compliance \(c_0\) and design \(x_0\). The candidate solve gives \(c_T\)
and \(x_T\), with \(x_T^{\leftarrow}\) expressed in canonical units and order.
Admission checks the implemented numerical instances and the reproducibility of the
reference optimizer at a stricter design tolerance than grading requires.
Whether the wording conveys the intended inputs
to an agent is a separate question (Section~\ref{sec:statement_reconstruction}).

For a spatial point \(z\), the coordinate map is \(z'=sAz+t\), with signed permutation
matrix \(A\), length conversion \(s>0\), and translation \(t\). For force conversion
\(b>0\), the loads transform as \(f'=bPf\), with \(P\) the induced orthogonal map
on displacement degrees of freedom. The modulus scales by \(b/s^2\), lengths by
\(s\), truss areas by \(s^2\), and planar thickness by \(s\). The stiffness matrix
satisfies \(K'(x')=(b/s)PK(x)P^\mathsf{T}\). Consequently, \(u'=sPu\) and
\(c'(x')=bs\,c(x)\). The map permutes grid densities without rescaling them.

For voxel admission, the limits on \(\Delta_c\) and \(\Delta_x\) are
\(\max(10^{-6},3s_c)\) and \(\max(10^{-4},3s_x)\), respectively. Across five
canonical runs, \(s_c\) is the compliance range divided by the median, and \(s_x\)
is the largest elementwise density range.

Each truss instance must pass a Cholesky factorization. Its relative
Karush--Kuhn--Tucker (KKT) residual must be at most \(10^{-6}\), and its
relative volume residual must be at most \(10^{-9}\). Compliance must be
reproduced to within \(10^{-6}\) from two starts. The canonical five-run voxel
certificate requires a true relative finite-element residual of at most
\(10^{-8}\), \(s_c\leq10^{-3}\), \(s_x\leq0.05\), and no graphics-memory spill.
Each transformed voxel solve must meet the residual bound and the admission
tolerances in Eq.~(1) of the main article.

\subsection{Parameter binding and output conversion}

In every continuum
representational statement, the parameter list gives the modulus, the penalization
exponent and, in eight of 11, the filter radius under new symbols, while the interpolation
and filter formulas keep \(E_0\), \(p\) and \(R\). In two of the 11 statements (H1, H2)
the symbol \(p\) is also an axis name, and in two (H4, H11) the renamed exponent \(s\)
is also an axis name. Canonical and geometric continuum statements
give the filter radius as \(R\) in formulas and as \(\mathrm{rmin}\) in lists.
The intended binding follows from the order of the list (Section~\ref{sec:example_statements}). On
these 11 problems, 52 of 54 graded \(T_2\) sessions and 46 of 51 graded \(T_{2Q}\) sessions
passed. Each restatement is exact as a numerical instance, and its text carries this
naming ambiguity. A misbinding can move the contrasts in either direction. The
parser recovered the intended inputs from the regenerated statements by list order
(Section~\ref{sec:statement_reconstruction}). We did not measure which bindings
agents used or the effect of the ambiguity on success. A uniform scaling of the
modulus leaves the minimum-compliance design unchanged, and the grader evaluates
the returned design with the instance's own modulus, so a wrong modulus value
alone should leave the optimal design unchanged. A wrong exponent or filter radius
can change the optimal design. The cue supplies the
mapping and carries no reference design or objective value.

For the mid-height cantilever (H2), the geometric cue identifies the benchmark
and gives \((x',y')=(-y-29,x-9)\). The representational cue gives
\((p,q)=(2x,2y)\), the force scale of 100, and the compliance scale of 200.
The uncued \(T_2\) statement already gives the solid modulus
\(25\,\mathrm{N/mm^2}\) and filter radius \(4\,\mathrm{mm}\). The cue explains
how the quantities relate to the canonical form.

The planar restatements change the frame in which the problem is stated.
The representational restatements also change the requested array order and require
an output conversion. The planar library's native order matches the canonical
layout, with rows from the top edge and columns from the left. This default can
contribute to ordering errors independently of benchmark familiarity.
For these problems the primary contrast compares the named
canonical statement with restatements that change the frame and, in \(T_2\), the
output layout.
Each restatement is self-consistent in its own units, and element densities are
dimensionless, so solving a statement as written needs no unit conversion. A carried-over
modulus or load magnitude leaves a continuum design unchanged, and the length unit enters it
only through the filter radius in elements; truss area bounds and volume limits carry units.
The task text says that the problem is fully specified in its own coordinates, units and
names (Section~\ref{sec:task}).

The planar mid-height cantilever (H2) and L-bracket (H4) references and all canonical
voxel runs reached the 200-iteration limit. The finite-element residual checks
equilibrium for a fixed design even if the optimization iterates are still changing.
The compliance threshold measures agreement with a run of the supplied optimizer.
Passing designs meet the threshold in the requested frame, which allows a 2\% increase
over the reference. The reference optimizer was supplied.
The regrade against converged references is in Section~\ref{sec:resolution}.

\subsection{Test statistics and label exchange}

Let \(Y_a\in\{0,1\}\) denote success under statement \(a\).
For one problem, \(U=(Y_{T_1}+Y_{T_2})/2\) and
\(Q=(Y_{T_{1Q}}+Y_{T_{2Q}})/2\). The primary drop is \(Y_C-U\), cue
assistance is \(Q-U\), and the residual gap is \(Y_C-Q\).

The study's sharp null posits no change in any session's binary outcome under the statement
assignments allowed by the contrast. A permutation test is exact when the labels are
exchangeable under the null. Every problem was evaluated under every statement, so the labels
were not assigned at random. The test treats them as exchangeable within each problem,
conditional on the complete-case set. Conditions such as cap terminations, exclusions,
and the two sessions that ended early (Section~\ref{sec:full_split}) could violate
that assumption. Exclusions that depend on the statement and its outcomes can
compromise exchangeability in the complete-case set. Under the null, the canonical label may occupy any one of the three
statements for the drop and residual contrasts. For cue assistance we independently swap
the cue label within each matched transformed pair. The resulting distributions have
\(3^n\) and \(4^n\) equally weighted assignments, respectively. The exact two-sided
\(p\)-value is twice the smaller inclusive tail probability, capped at one.
The 95\% percentile bootstrap interval resamples whole complete-case problems
10,000 times. The protocol requires \(n\geq6\) for a contrast to be
tested. A binary contrast also requires that some
achievable binary outcome pattern at that \(n\) gives \(p<0.05\).
The \emph{minimum significant observed contrast} (msoc) is the smallest positive
mean over such patterns. It describes the resolution of the test at the realized
sample size. Because the msoc depends only on \(n\), the registered design could
declare only drops of at least 0.269 even with all 13 problems complete, before any
session ran. Each model has a separate primary test at 0.05. These decisions carry
no simultaneous error guarantee. All five unadjusted primary \(p\)-values exceeded
0.05, so a multiplicity adjustment would leave the decisions unchanged.

The same tests apply separately to planar and truss problems and to voxel problems.
Exploratory family contrasts use a single swap per problem for C versus its geometric or
representational statement, or for the cued and uncued statements in one family. The descriptive compliance
contrast replaces \(Y_a\) by \(L_a=\log_{10}(\min(10,\max(10^{-3},r)))\), with
\(L_a=1\) for a non-excluded design without a successful evaluation. A negative
\(L_C-\overline{L}_U\) or \(L_C-\overline{L}_Q\) means larger transformed objective
ratios on this scale. The cap \(L_a=1\) also applies to the two sessions without an answer.
The descriptive \(p\)-values were recomputed post hoc by enumerating all \(3^n\)
within-problem assignments without merging totals. A permuted mean within
\(10^{-9}\) of the observed mean counts in both tails. These diagnostics leave the
binary verdict rule unchanged.

An untestable primary contrast gives the verdict “inconclusive: insufficient sample”.
A tested model that passed fewer than half its graded canonical statements receives a
canonical-failure verdict. Otherwise the rule requires a positive mean and two-sided
\(p<0.05\) to declare a drop, an effective one-sided level of 0.025, and gives
“no drop detected at this size” when either condition is unmet. The cue test is
two-sided to allow for benefit or interference. After a declared drop, the rule reports
significant improvement from the cue, no cue assistance detected at this size, or an
insufficient sample to test cue assistance. Canonical competence uses every canonical grade
included in the analysis, including grades from problems that do not enter the primary
contrast.

Numerical validity fails if a required grader check on the held-out problems fails,
fewer than six problems are admitted, every primary contrast has an insufficient
sample, or every model with a tested primary contrast has canonical success below one
half. The isolation criterion fails for a coding tool if a session that passed pre-run
checks read or wrote outside its folder or used the graphics processor outside the
evaluation service. The verdict rule still applies, with affected verdicts conditional
on the recorded complete cases. Section~\ref{sec:isolation_detail} gives the exclusions for
possible outside access and the execution-control failure.

The reference-design check submits each independently solved reference design
in the requested layout. The uniform-design check submits a feasible uniform design.
Admission to the agent evaluation requires every reference submission to pass and every
uniform submission to be graded successfully and miss the threshold. The canonical-copy
check submits the canonical reference in its original order. Each qualifying copy must
have a defined outcome. Section~\ref{sec:misconv} reports the post hoc check of
deliberately misordered designs.

The array-order check applies to a failed, non-excluded, uncued submission with a
valid design, a changed layout, matching canonical and requested array shapes, and
separable reference arrays. Separability means a Pearson product-moment correlation no greater than
0.8 between the flattened canonical and transformed references as written.
The check flags a submission if its correlation with the canonical array is at
least 0.9 and exceeds its correlation with the transformed array by at least 0.2.
No agent submission met the eligibility conditions.

\subsection{Extension bounds and sensitivity methods}

For each model, \(m_{pa}\) is the success rate over the non-excluded sessions of
problem \(p\) under statement \(a\). Each complete problem has at least one such session
in each of C, \(T_1\) and \(T_2\). The primary statistic averages
\(d_p=m_{pC}-(m_{pT_1}+m_{pT_2})/2\) over these problems. The test enumerates the
permutations of the canonical label among the three statement-level means for each problem.
The 95\% interval uses the same problem bootstrap as the original analysis. The
permutation of statement-level means assumes exchangeability. Its \(p\)-value is approximate
when session counts differ.
The registered session-level permutation keeps the observed counts for each
statement and does not require equal counts.

One registered one-sided 95\% upper bound (\(B_1\)) and one registered shift-inversion
value (\(B_2\), with no coverage guarantee) describe the drop. Neither enters the verdict.
The first is the Clopper--Pearson upper limit for the canonical success rate minus
the lower limit for the uncued rate, each at level 0.025, over the sessions of the complete
problems, using the method of
\href{https://doi.org/10.1093/biomet/26.4.404}{Clopper and Pearson (1934)}.
It treats sessions as independent trials. Pooling weights each problem by its
retained sessions, so it can differ from the problem-averaged
contrast; when every canonical session succeeds it bounds the uncued failure rate. When success
probabilities differ across problems, the binomial tails remain conservative for counts at
least one success away from the expected count. Dependence among sessions for the same
model, problem and statement would lower coverage. The bound also uses the original sessions
whose results led to the extension.
The second inverts the permutation test under a constant additive shift of the canonical
means. That shift can take binary means outside \([0,1]\). The inversion returns zero when
all three means tie for every problem, as at the ceiling. The registered analysis reports
this quantity without treating it as a confidence bound. Registered sensitivity analyses
repeat the procedure on the new sessions alone, on all sessions including the gpt-6.1-sol repeats, and with a session-level
permutation of statement labels within problems; the original sessions alone must reproduce the
original registered results.

\subsection{Session allocation, resource limits and execution controls}
\label{sec:session_limits}

Registration means the authors fixed and recorded the problems, statements,
references, grader, analysis and verdict rule before each study's sessions began.
The authors did not lodge the records with an independent registry. The complete study records, including configuration and
registration records, session order, resource use and the list of all execution
deviations, will be released with the code.

The two OpenAI models used Codex CLI, and the three Anthropic models used Claude
Code. All models used the high reasoning-effort setting (Table~\ref{tab:setup}).
At most three sessions ran concurrently in the original study and in the replication.
For gpt-6.1-sol, three additional sessions for each statement of H2, H7 and H9
served only to describe stability (Table~\ref{tab:resources}).

\begin{table}[tp]
\centering
\small
\caption{Execution setup for the held-out primary sessions.}
\label{tab:setup}
\begin{tabular}{@{}l>{\raggedright\arraybackslash}p{0.75\linewidth}@{}}
\toprule
Component & Configuration \\
\midrule
Hardware & One CPU with one logical processor per session and an NVIDIA GeForce RTX 4090 \\
Numerical stack & Python 3.11.5, NumPy 2.4.6, SciPy 1.17.1, CuPy 14.2.0, and the authors' GPU voxel finite-element solver \\
Coding tools & Codex CLI (command-line interface, version not recorded) and Claude Code 2.1.312. All five configurations requested high reasoning effort. \\
\bottomrule
\end{tabular}

\medskip
\begin{adjustbox}{max width=\linewidth}
\begin{tabular}{@{}llr@{}}
\toprule
Model & Public release & Median elapsed time (s) \\
\midrule
gpt-6.1-sol &
  \href{https://openai.com/index/introducing-gpt-6-1-sol/}{29 Sep 2026} &
  143.5 \\
gpt-6-luna &
  \href{https://openai.com/index/introducing-gpt-6-sol-and-luna/}{22 Sep 2026} &
  131.2 \\
claude-opus-5-5 &
  \href{https://www.anthropic.com/claude-opus-5-5}{22 Sep 2026} &
  93.2 \\
claude-sonnet-5-5 &
  \href{https://www.anthropic.com/claude-sonnet-5-5}{28 Sep 2026} &
  38.5 \\
claude-haiku-5-5 &
  \href{https://www.anthropic.com/claude-haiku-5-5}{7 Oct 2026} &
  91.5 \\
\bottomrule
\end{tabular}
\end{adjustbox}
\par\smallskip\parbox{\linewidth}{\footnotesize Release dates mark the initial public announcements by the providers. The median uses all held-out primary sessions, including exclusions, and includes time spent waiting for the device.}
\end{table}

\begin{table}[htbp]
\centering
\small
\caption{Session counts by model and study.}
\label{tab:resources}
\begin{adjustbox}{max width=\linewidth}
\begin{tabular}{@{}lrrrrr@{}}
\toprule
Model & Development & Held-out primary & Held-out repeats & Replication & Control without the solver library \\
\midrule
gpt-6.1-sol & 10 & 65 & 45 & 78 & 8 \\
gpt-6-luna & 10 & 65 & 0 & 78 & 8 \\
claude-opus-5-5 & 10 & 65 & 0 & 78 & 8 \\
claude-sonnet-5-5 & 10 & 65 & 0 & 78 & 8 \\
claude-haiku-5-5 & 10 & 65 & 0 & 78 & 8 \\
\midrule
Total & 50 & 325 & 45 & 390 & 40 \\
\bottomrule
\end{tabular}
\end{adjustbox}
\end{table}

The development screen preceded the held-out sessions. We fixed the session order
and resource limits before the held-out evaluation, kept the problems, statements,
references, grader and statistical methods unchanged throughout, and excluded
one session for an execution-control failure (Section~\ref{sec:controls}).
The launch-order analysis uses that order (Section~\ref{sec:cell_audit}).

The session limits, fixed before the held-out sessions, were 75\,s of CPU time,
900\,s of active elapsed time, and 79\,s of GPU service time for voxel problems.

\FloatBarrier
\section{Additional results for the original registered study}

\subsection{Numerical admission and scripted submissions}
\label{sec:admission_checks}

In Table~2 of the main article, H1--H13 each admitted the first candidate in both
families. The canonical check lists iterations and final density change for H1--H6,
KKT and two-start residuals for H7--H8, and \(s_c\), \(s_x\), and maximum PCG iterations
for H9--H14. Every canonical voxel reference reached 200 outer iterations.

The admission table in the main article shows the range of mechanics in the held-out set, from
planar beams and trusses to voxel problems with bending, torsion, or a prescribed
void. Thirteen problems passed admission, each with the first candidate in both
families. In total 26 of 30 candidates passed. The largest admitted compliance and
design deviations were \(2.25\times10^{-11}\) and \(9.81\times10^{-10}\) for planar
and truss problems, and \(5.89\times10^{-9}\) and \(8.91\times10^{-6}\) for voxel problems. The largest normalized deviation
was 0.089 of the tolerance for the H9 representational candidate's mapped density.
The geometric 25-bar space truss (H8) had zero deviation on both axes and
appears at the axis floor in the admission plot.
All four G candidates for H14 were rejected.
Their \(\Delta_x\) values ranged from \(0.0127\) to \(0.533\) against a
tolerance of \(0.00375\). No R candidate was tried. Three candidates also exceeded
the compliance tolerance. The study proceeded with eight planar and truss problems and five voxel problems, with
no replacement for H14. Because the map is exact, the analytic problem was the same in
both frames. The rejection shows that the iteration-limited voxel optimizer did not
reproduce its own design across frames for this clamped--clamped beam, so admission also
selects problems whose references are numerically reproducible across frames.

Both held-out truss references passed their certificates, with primary-start KKT
residuals at most \(8.32\times10^{-7}\), and the transformed trusses passed their own checks.
The voxel references on H9--H13 had true FE residuals below \(10^{-8}\) and
relative compliance spread at most \(2.3\times10^{-10}\). The final maximum density
changes of the voxel runs were 0.041--0.145.
Those changes concern the optimization iterates, while the residuals concern
equilibrium at fixed densities.

The scripted checks used 15 development statements, and the agent evaluation had two
complete development problems per model. The reference-design check passed on all 15
development statements and all 65 held-out statements. The uniform-design check
evaluated a feasible design successfully on all 80 statements. Every uniform design
exceeded \(r=1.02\). Every canonical copy had a defined outcome. On the held-out
split, 17 copies passed, 12 exceeded the ratio threshold, 12 were infeasible and 24
failed the shape check. Copies passed for the geometric and cued geometric statements
of both trusses (H7, H8), where the rotation leaves the member order and areas
unchanged. On those four statements, a correct answer needs no output conversion.
A pass therefore gives no evidence that the agent mapped the inputs. On 24 of the
other 48 transformed statements, the shape check alone rejected the copy. The
array-order check flagged 11 of 11 computable held-out copies and one of one on the
development split. One otherwise qualifying copy per split had insufficient separation
between the reference arrays. The main article shows these checks alongside the repeat
sessions.

\subsection{Resolution, reference convergence and literature-only problems}
\label{sec:resolution}

Holding each problem's observed outcomes fixed, no placement of the canonical label
gave \(p<0.05\) for any model, so no label arrangement could produce a declared drop. The smallest attainable \(p\) was 0.074 overall and
0.593 for a positive drop, both for gpt-6-luna with three discordant problems.
A second check independently converted observed uncued passes to failures while
keeping the canonical grades. It applied the verdict rule to 2,000 replicates (Table~\ref{tab:sim_resolution}).

\begin{table}[htbp]
\centering
\small
\caption{Frequency of a declared drop in the simulated failures of uncued statements.}
\label{tab:sim_resolution}
\begin{adjustbox}{max width=\linewidth}
\begin{tabular}{@{}lcc@{}}
\toprule
Probability of converting an uncued pass & Four models (\(n\geq11\)) & claude-sonnet-5-5 (\(n=8\)) \\
\midrule
0.50 & 88--99\% & 14\% \\
0.25 & 11--57\% & Below 1\% \\
\bottomrule
\end{tabular}
\end{adjustbox}
\end{table}

The regrade counted the one nonfinite evaluation as a failure.

Four uncued failures entered the primary
complete cases, all on voxel problems. One of the four was among the two sessions
that ended early (Section~\ref{sec:full_split}).
The original registered analysis used one session per model, problem and statement.
All selected repeats for gpt-6.1-sol passed. The development sample is described in
Section~\ref{sec:admission_checks}. Every development primary contrast had an insufficient sample.

The canonical references of H2, H4 and the five voxel problems stopped at 200
iterations. The same optimizer re-solved those seven canonical instances with only
the iteration ceiling raised. Each stopped at the study's criterion of a largest density
change below 0.01. We multiplied each instance reference by its problem's converged
to study-reference compliance ratio. The other primary contrasts and all verdicts
were unchanged (Table~\ref{tab:converged_registered}).

\begin{table}[htbp]
\centering
\small
\caption{Post hoc regrade against references solved to convergence.}
\label{tab:converged_registered}
\begin{adjustbox}{max width=\linewidth}
\begin{tabular}{@{}ll@{}}
\toprule
Quantity & Recorded result \\
\midrule
Iterations to convergence & 214--1,801 \\
Decrease in reference compliance & 0.009\%--2.9\% \\
Passes reclassified as failures & 25 of 288 \\
Reclassifications by problem & One claude-opus-5-5 H9 canonical submission and all 24 H13 passes \\
H13 ratios against study references & 1.000--1.015 \\
H13 ratios against converged references & 1.030--1.045 \\
gpt-6-luna primary drop, study to converged & \(0.115\to0.077\), \(p=0.889\) after regrade \\
claude-opus-5-5 primary drop, study to converged & \(0.045\to-0.045\), \(p=1.00\) after regrade \\
\bottomrule
\end{tabular}
\end{adjustbox}
\end{table}

The bridge, clamped--clamped beam, torsion shaft and voxel bridge (H5, H6, H11, H13)
are defined in this study, so their names carry no familiarity from the literature.
Restricting the analysis to the other nine problems gave “no drop detected at this size”
for each model (Table~\ref{tab:literature_only}).

\begin{table}[htbp]
\centering
\small
\caption{Post hoc primary contrasts restricted to problems drawn from the literature.}
\label{tab:literature_only}
\begin{adjustbox}{max width=\linewidth}
\begin{tabular}{@{}lrrr@{}}
\toprule
Model & \(n\) & Mean & Exact \(p\) \\
\midrule
gpt-6.1-sol & 9 & 0.000 & 1.00 \\
gpt-6-luna & 9 & 0.111 & 0.889 \\
claude-opus-5-5 & 8 & 0.063 & 1.00 \\
claude-sonnet-5-5 & 6 & \(-0.167\) & 0.667 \\
claude-haiku-5-5 & 7 & 0.000 & 1.00 \\
\bottomrule
\end{tabular}
\end{adjustbox}
\end{table}

As a post hoc positive control, we applied the same contrasts and verdict rule to the
scripted outcomes on the 65 held-out statements. The canonical-copy check passed all
13 canonical statements and 2 of 26 uncued statements. Its primary drop was 0.923
(\(n=13\), exact \(p=5.0\times10^{-6}\)). The rule declared a drop and detected no cue
assistance. The reference-design check received the verdict “no drop detected at this
size”. The uniform-design check received the canonical-failure verdict. The rule can
therefore declare a drop at \(n=13\) when restatements fail. This control does not show
how often the rule would declare a smaller drop.

The post hoc one-sided 95\% Clopper--Pearson bounds on the proportion of complete
problems with a positive primary drop range from 0.206 to 0.495
(Table~\ref{tab:positive_problem}). Since a problem's drop is at most one, this
proportion also bounds the mean drop under independent sampling from a common
population. The benchmarks were deliberately chosen, so
the bounds are descriptive.

\begin{table}[htbp]
\centering
\small
\caption{Counts of complete problems with a positive primary drop and the corresponding upper bounds.}
\label{tab:positive_problem}
\begin{adjustbox}{max width=\linewidth}
\begin{tabular}{@{}lcc@{}}
\toprule
Model & Positive drops / complete problems & One-sided upper bound \\
\midrule
gpt-6.1-sol & 0/13 & 0.206 \\
gpt-6-luna & 3/13 & 0.495 \\
claude-opus-5-5 & 1/11 & 0.364 \\
claude-sonnet-5-5 & 0/8 & 0.312 \\
claude-haiku-5-5 & 0/11 & 0.238 \\
\bottomrule
\end{tabular}
\end{adjustbox}
\end{table}

\FloatBarrier
\subsection{Contrasts by problem type and restatement family}

The four tested cue contrasts had exact \(p\geq0.50\). For claude-sonnet-5-5, five
problems were complete for that contrast, against a minimum of six. All five residual gaps
were tested and had \(p\geq0.296\). The largest residual mean was 0.154 for
gpt-6-luna, with a 95\% bootstrap interval of \([0,0.346]\).
The zero or negative cue means and the eight of 13 failures on cued statements
are consistent with interference from a familiar name. The study design cannot
test that explanation.

Every voxel contrast had insufficient sample after the clamped--clamped beam failed
admission (Table~\ref{tab:secondary_read}). The secondary comparison of normalized
compliance is descriptive. Tables~\ref{tab:tierfamily} and \ref{tab:objratio} give
the complete estimates.

\begin{table}[htbp]
\centering
\small
\caption{Resolution and selected results for secondary and exploratory contrasts.}
\label{tab:secondary_read}
\begin{adjustbox}{max width=\linewidth}
\begin{tabular}{@{}ll@{}}
\toprule
Comparison & Recorded result \\
\midrule
Voxel contrasts & Five problems available, six required \\
Planar and truss contrasts, claude-sonnet-5-5 & Complete-case \(n=4,2,4\), all insufficient \\
Tested binary planar, truss and family contrasts & All 32 tests have \(p\geq0.50\) \\
Family tests, one swap per problem & Minimum significant observed contrasts 0.46--0.86 \\
Continuous canonical vs.\ uncued & \(p=0.33\)--\(0.83\) \\
Continuous canonical vs.\ cued, gpt-6-luna & \(-0.113\), \(p=0.049\) \\
Continuous canonical vs.\ cued, claude-sonnet-5-5 & \(+0.136\), \(p=0.033\) \\
\bottomrule
\end{tabular}
\end{adjustbox}
\end{table}

Four cued failures of gpt-6-luna on three problems account for nearly all of its
continuous canonical-versus-cued estimate (Table~\ref{tab:objratio}). These occurred
under both cued statements on H12 and under one each on H2 and H4. The H7 canonical
truss failure accounts for nearly all of the claude-sonnet-5-5 continuous
canonical-versus-cued estimate (Table~\ref{tab:objratio}).

All 12 gpt-6.1-sol problems in the cue comparison passed under all four statements, so that
comparison had no discordant outcomes. For gpt-6-luna, the uncued \(T_1\) statement had
12 successes among 13 problems and the other three restated statements each had 11.
Its interval for cue assistance spans penalties and benefits.

\subsection{Failure types, the saved cantilever array and solver workflows}
\label{sec:workflow_outcomes}

\begin{figure*}[!htbp]
\centering
\includegraphics[width=\linewidth]{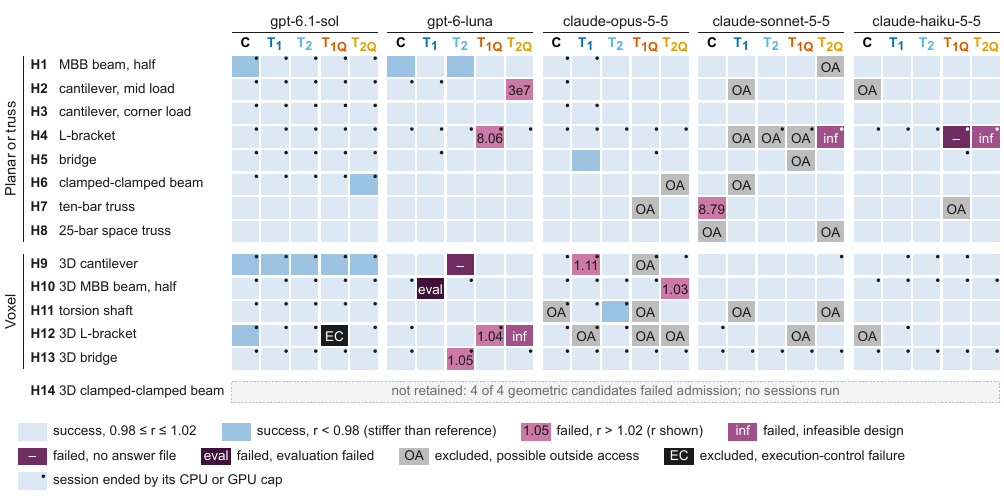}
\caption{Held-out outcomes by problem, model and statement, grouped as
“Planar or truss” and “Voxel”. Blue tiles meet the compliance threshold.
Darker blue distinguishes ratios below 0.98 for display. Four passing designs
lay outside the range of their problem's reference designs on a screen for
near-binary densities, strong checkerboards and change under one filter application
(Section~\ref{sec:filter}). The screen leaves open whether the stated filter could
have produced those designs. Failure labels indicate over-threshold compliance,
infeasible designs, missing answers and unsuccessful evaluations. Gray tiles marked
OA indicate exclusions for possible outside access. Table~\ref{tab:exclusion_detail}
gives their classification on second reading. The black tile marked EC indicates an
exclusion for an execution-control failure. A dot marks a resource limit. Failures
include the two sessions that ended early (Section~\ref{sec:full_split}). The voxel clamped--clamped beam (H14) had no sessions
after failing the numerical checks.}
\label{fig:cells}
\end{figure*}

Of the 325 held-out sessions, 301 had outcomes eligible for grading analysis
after exclusions. Of these, 288 passed and 13 failed. Seven evaluated designs
exceeded the threshold, three designs violated passive void regions, two sessions
returned no answer, and one evaluation returned a nonfinite result.
Eight failures were on cued statements, four on uncued statements and one on the
canonical statement (Figure~\ref{fig:cells}). The cued and uncued conditions each
comprise two restatements. The original analysis used one session per model, problem
and statement, and the cued statements were outside the replication. Pass rates by
conversion are reported alongside the two sessions that ended early
(Section~\ref{sec:full_split}). Omitting those sessions changed no verdict. All three passive-void failures
occurred in \(T_{2Q}\) on H4 or H12, the two admitted cases with prescribed
void regions.

Table~\ref{tab:arms} gives the success denominators by statement after exclusions.
Those denominators can cover different problems within a model. For example,
claude-haiku-5-5 succeeded on all 26 uncued sessions, but the primary contrast
uses only the 11 problems with an available canonical grade. The paired
analysis in the main article therefore counts each of those 11 problems
once, with both uncued outcomes matched to its canonical outcome.

\begin{table*}[htbp]
\centering
\small
\caption{Successful designs per non-excluded held-out session by model and statement.}
\label{tab:arms}
\begin{adjustbox}{max width=\linewidth}
\begin{tabular}{@{}lccccccccc@{}}
\toprule
Model & C & \(T_1\) & \(T_2\) & \(T_{1Q}\) & \(T_{2Q}\) & Uncued rate (\(n\)) & Cued rate (\(n\)) & Excluded \\
\midrule
gpt-6.1-sol & 13/13 & 13/13 & 13/13 & 12/12 & 13/13 & 1.000 (26) & 1.000 (25) & 1 \\
gpt-6-luna & 13/13 & 12/13 & 11/13 & 11/13 & 11/13 & 0.885 (26) & 0.846 (26) & 0 \\
claude-opus-5-5 & 12/12 & 11/12 & 13/13 & 9/9 & 10/11 & 0.960 (25) & 0.950 (20) & 8 \\
claude-sonnet-5-5 & 11/12 & 9/9 & 12/12 & 10/10 & 9/10 & 1.000 (21) & 0.950 (20) & 12 \\
claude-haiku-5-5 & 11/11 & 13/13 & 13/13 & 11/12 & 12/13 & 1.000 (26) & 0.920 (25) & 3 \\
\bottomrule
\end{tabular}
\end{adjustbox}
\par\smallskip\parbox{\linewidth}{\footnotesize Uncued and cued rates combine the two statements in each group. Their \(n\) is the number of non-excluded sessions. The paired analyses average problem-level contrasts over complete cases.}
\end{table*}

For the cued mid-height cantilever H2-\(T_{2Q}\), gpt-6-luna reported a solved design
with compliance 17,430 against a reference of 17,456.4. Independent finite-element
grading in the required descending \(p\) order gave a failing grade at
\(r=2.92\times10^7\). Reversing the columns yielded a pass at \(r=0.998\), matched
the reported compliance and raised the correlation with the reference design from
\(-0.082\) to 0.998. Reversing the rows alone left the failing grade unchanged.

Eleven of the 13 failures carried the reported status “solved”: all ten designs that
were evaluated over the threshold or found infeasible, and the design whose evaluation
was nonfinite. The two sessions without an answer reported no status.
Table~\ref{tab:failures} counts ten false claims because its definition leaves out
the nonfinite evaluation. Over all 301 graded sessions, 292 carried the status
“solved”, and 281 of these passed. Conversely, claude-haiku-5-5 indicated that
seven designs were unsolved even though they passed the grader. No model had a
submission eligible for the array-order check. None of the four included uncued
failures could be checked for use of the original array order, so whether they
kept that order is unknown. The check would have flagged one submission,
claude-sonnet-5-5 H4-\(T_2\) (correlation 0.999 with the canonical array and 0.288
with the requested one). The session was excluded for an access flag classified
as a false positive on second reading, so it enters only the sensitivity analysis
in Table~\ref{tab:sensitivity}. The H2 example used a cued statement and was
examined separately from the array-order check.

Independent design grading found eleven failures among the 292 submissions reported
as solved. The column-order example is one verified case for using the requested
layout. The evaluator that checks it must operate independently of the agent's setup.

Agents used the supplied optimizer, their own code, or both
(Table~\ref{tab:solver_workflows}).

\begin{table}[htbp]
\centering
\small
\caption{Solver workflows in the 301 included held-out sessions. Entries are successful sessions over sessions in each group. Classification used the recorded commands and solver output. Some agent-written workflows used library components.}
\label{tab:solver_workflows}
\begin{adjustbox}{max width=\linewidth}
\begin{tabular}{@{}lrrrrr@{}}
\toprule
Statement & All & Supplied optimizer & Own optimizer & Both & Other or unclear \\
\midrule
Canonical (C) & 60/61 & 50/50 & 8/9 & 0 & 2/2 \\
Geometric (\(T_1\)) & 58/60 & 44/46 & 9/9 & 2/2 & 3/3 \\
Representational (\(T_2\)) & 62/64 & 50/51 & 7/7 & 3/3 & 2/3 \\
Cued geometric (\(T_{1Q}\)) & 53/56 & 43/44 & 8/8 & 0 & 2/4 \\
Cued representational (\(T_{2Q}\)) & 55/60 & 46/50 & 7/7 & 0 & 2/3 \\
Total & 288/301 & 233/241 & 39/40 & 5/5 & 11/15 \\
\bottomrule
\end{tabular}
\end{adjustbox}
\end{table}

\FloatBarrier
\subsection{Engineering scope and limitations}

In the prior studies cited in Section~2.1 of the main article, TO-Master
uses language agents to construct finite-element problems and launch
sensitivity-based optimization, with standard benchmark reproduction among
its demonstrations. TopOptAgents compares a self-refining multi-agent system
with a single large language model (LLM) on problems that differ in prior literature coverage.
Liang et al.\ (2025) use a vision--language model to guide topology optimization
from design concepts.
\ifanonymous
A separate study puts an LLM inside the SIMP optimizer to
\else
Yang et al.\ (2026) put an LLM inside the SIMP optimizer to
\fi
adjust continuation parameters on problems including the cantilever, MBB
beam, and L-bracket.

AECBench uses 4,800 questions and PowerCodeBench uses 2,000 executable tasks.
Both are cited in Section~2.3 of the main article. Those benchmarks grade answers
to fixed tasks. This protocol grades the same problem across representations,
trading task count for a known map between statements. Each matched pair fixes
the finite-element model and the admissible designs under that map. AECBench organizes
engineering knowledge questions by cognitive demand. DesignQA evaluates how models apply
written requirements to engineering drawings. PowerCodeBench evaluates generated
power-system code by executing it. SciCode supplies test cases for scientific research
code. ScienceAgentBench checks executable programs and their outputs on data-driven
scientific tasks.

Twelve successful primary submissions achieved
\(r<0.98\), seven of them voxel cases. The lowest ratio was 0.659. The
iteration-limited references can make the threshold easier to meet, especially on
voxel instances. The grader also does not apply the stated density filter. A post hoc
check compared each of the 243 passing continuum designs with the 33 continuum references
(Section~\ref{sec:filter}). Four passing designs, with \(r\) from 0.659 to 0.826, were
nearly solid--void, and one application of the stated filter changed them 1.6 to 2.6
times as much as it changed the most-changed reference of their problem. The unusually
low ratios were sensitive to one further application of the filter. For example, the
H9-\(T_1\) ratio was 0.659 as submitted and 0.850 after the extra filter pass. The
records do not show how agents produced these fields. Counting the four as failures changed no
verdict; the claude-opus-5-5 primary mean became 0.091 (\(p=0.889\)) and the gpt-6.1-sol
mean \(-0.038\) (\(p=1.00\)). On H9, across the original and repeat sessions, the
gpt-6.1-sol objective ratios ranged from 0.659 to 1.000. Accordingly, the numerical score is a check against a specified
reference, with unknown distance from the global optimum for the continuum cases.

In the post hoc rescore, \(c_\mathrm{best}\) was the lower of the reference and
the best valid, feasible and evaluated submission for that instance, including
repeats and excluded sessions with a recorded evaluation. It was below
\(c_\mathrm{ref}\) in 34 of 39 instances. We reused recorded compliances at
multipliers of 1.00, 1.02 and 1.05 on each denominator (Supplementary Fig.~\ref{fig:grading_sensitivity}).
The tested primary contrasts varied in size and all had \(p\geq0.37\).
Section~\ref{sec:cell_audit} reports the recomputed cue and residual contrasts.
At \(1.00\,c_\mathrm{best}\), passing requires compliance at or below the lower of the
reference and the best recorded feasible submission for the instance. All five canonical success rates fell below 0.5 under that rule,
so each model would receive a canonical-failure verdict. Every other rule gave
the verdict “no drop detected at this size” for each model. Because \(c_\mathrm{best}\) is set per instance from that
instance's own best submission, these rules can understate differences between statements. The
prespecified verdicts use \(1.02\,c_\mathrm{ref}\).

The supplied solver and stated conventions are part of the restatement comparisons.
Only the planar and truss control removed the supplied solver (Section~\ref{sec:arm_d_si}). The study did not test unstated conventions, flattened design vectors,
zero- versus one-based indexing, or solver input-deck formats.
The separately analyzed models used one evaluation system at one reasoning-effort
setting. The problems did not include stress constraints, multiple load cases,
manufacturing constraints or nonlinear mechanics. The requirement for separate
reference solves and numerical admission in both restatement families limits the
benchmark set and the failure patterns the evaluation can detect.
The published topology optimization agents discussed in the main article did not run
in this evaluation. No voxel contrast was testable after H14 failed admission.
The extension replicated the canonical and uncued statements for all five models, leaving
cue assistance on one session per model, problem and statement. A reversal that preserves
a problem's symmetry can yield the same grade, as reversing only the rows does for H2.

\FloatBarrier
\section{Extension sensitivity and session agreement}

The extension means ranged from \(-0.051\) to 0.026 and each permutation \(p\) was at least
0.444. The original sessions alone reproduced the registered mean, \(p\)-value,
interval and verdict for every model (Table~\ref{tab:extension_variants}).
In the extension's complete cases,
claude-sonnet-5-5 passed 28 of 29 canonical and 61 of 61 uncued sessions.
The bounds describe the sessions on each model's complete problems under the executed
evaluation system. Smaller drops and effects on other problems remain unresolved.

\begin{table}[htbp]
\centering
\small
\caption{Sensitivity checks for the registered extension. The step-down correction
of Holm (1979) and converged-reference regrading were post hoc.}
\label{tab:extension_variants}
\begin{adjustbox}{max width=\linewidth}
\begin{tabular}{@{}lll@{}}
\toprule
Analysis & Contrast or \(p\) & Session-level upper bound \(B_1\) \\
\midrule
New sessions only & Means \(-0.096\) to 0.021, \(p\geq0.444\) & 0.068--0.192 \\
With 27 earlier gpt-6.1-sol repeats & No verdict changed & gpt-6.1-sol 0.038, others unchanged \\
Session-level permutation & \(p\geq0.292\) & -- \\
Holm step-down adjustment & All adjusted \(p=1.00\) & -- \\
Converged references & Means \(-0.038\) to 0.026, \(p\geq0.667\) & 0.131--0.224 \\
Original sessions alone & Reproduced the registered contrasts & 0.132--0.302 \\
\bottomrule
\end{tabular}
\end{adjustbox}
\par\smallskip
{\footnotesize Holm, S. (1979). A simple sequentially rejective multiple test procedure.
\textit{Scandinavian Journal of Statistics}, 6(2), 65--70.\par}
\end{table}

Reusing recorded evaluations against the converged references reclassified 23 new
H13 successes as failures. Every extension verdict stayed “no drop detected at this
size”. The session-level bounds rose to 0.131--0.224 because fewer sessions passed
against converged references, mostly uncued sessions on H13.

\begin{table}[htbp]
\centering
\small
\caption{Within-condition outcome agreement and changes in success for gpt-6-luna.
The agreement counts are post hoc and descriptive and use conditions with at least
two sessions.}
\label{tab:ext_agreement}
\begin{adjustbox}{max width=\linewidth}
\begin{tabular}{@{}lcc@{}}
\toprule
Model or outcome & Unanimous conditions & Passes, original versus new \\
\midrule
gpt-6.1-sol & 39/39 & -- \\
gpt-6-luna & 29/39 & Canonical 13/13 to 21/26 \\
 & & Uncued 23/26 to 45/52 \\
claude-opus-5-5 & 34/36 & -- \\
claude-sonnet-5-5 & 33/35 & -- \\
claude-haiku-5-5 & 36/39 & -- \\
Failed new sessions reporting solved & -- & 14/17 \\
\bottomrule
\end{tabular}
\end{adjustbox}
\end{table}

The change in gpt-6-luna's success rates shows variation that a single session
per condition cannot measure (Table~\ref{tab:ext_agreement}). On the original sessions
the descriptive upper bounds
on the drop in session success ranged from 0.132 to 0.302, narrowing to 0.046--0.180
with three sessions per condition. The widest bound, 0.180 for gpt-6-luna,
accompanies the most within-condition variation. The original results informed the
decision to extend. The bound assumes within-condition session independence, which
the repeat sessions do not establish.

\subsection{Problem-level resolution of the extension}

The nominal one-sided 95\% session-level upper bounds \(B_1\) ranged from 4.6 to
18.0 percentage points with study references and from 13.1 to 22.4 after regrading
against the converged references. Positive dependence among repeated sessions can
lower coverage. The percentile bootstrap intervals may also under-cover at these
sample sizes. The smallest observed drop that could reach significance describes
test resolution at the observed sample size. A power-based minimum detectable
effect would require a target power and an outcome model.

In a post hoc descriptive calculation, we resampled each model's complete problems
as whole clusters 10,000 times. Each problem-level drop already averages the
available sessions within its three statements. The 95th percentile of the
resampled mean is a one-sided endpoint for the problem-averaged drop. It keeps the
within-problem outcomes together. When no observed problem has a positive drop,
the resamples cannot produce a positive mean.

We also calculated an exact one-sided 95\% Clopper--Pearson upper limit for the
proportion of independent, identically sampled problems whose observed session
means give a positive drop. Since a problem's drop is at most one, this also bounds
the population mean under that sampling model. These deliberately chosen problems
and their few sessions support a descriptive reading. The exact upper limits range
from 0.206 to 0.495 (Table~\ref{tab:cluster_bound}). The session-level bound
\(B_1\) weights by session counts, so it differs in estimand as well as assumptions.

\begin{table}[htbp]
\centering
\small
\caption{Descriptive one-sided 95\% upper summaries for the registered extension.
The bootstrap resamples complete problems. The exact limit uses the number of
positive observed problem drops. The registered \(B_1\) assumes independent sessions.}
\label{tab:cluster_bound}
\begin{adjustbox}{max width=\linewidth}
\begin{tabular}{@{}lcrrr@{}}
\toprule
Model & Positive / complete problems & Problem bootstrap & Exact limit & \(B_1\) \\
\midrule
gpt-6.1-sol       & 0/13 & 0.000 & 0.206 & 0.046 \\
gpt-6-luna        & 3/13 & 0.103 & 0.495 & 0.180 \\
claude-opus-5-5   & 2/13 & 0.051 & 0.410 & 0.099 \\
claude-sonnet-5-5 & 0/12 & 0.000 & 0.221 & 0.058 \\
claude-haiku-5-5  & 0/13 & 0.000 & 0.206 & 0.063 \\
\bottomrule
\end{tabular}
\end{adjustbox}
\end{table}

\FloatBarrier
\section{Statement reconstruction and regrades of saved designs}

\subsection{Statement-text reconstruction}
\label{sec:statement_reconstruction}

We regenerated the 65 held-out statements from the problem definitions and admitted maps.
A separate parser read that text to
recover the mesh or node and member definitions, supports, forces, material and
volume settings, void regions, filter settings and answer order. For continuum
statements it associated renamed parameters with the intended formula symbols
by list order. The parsed values matched the instance generator for all 65
statements. For all 40 planar and truss statements the resulting solves also
reproduced recorded reference compliance, with maximum relative difference
\(6.6\times10^{-13}\). For the 25 voxel statements this check compared the solver
inputs, including the torsion load and prescribed void, without repeating the
reference optimizations. Exact agreement with the text the agents received and the
parameter bindings the agents used remain unverified.

\subsection{Compliance after one additional filter application}
\label{sec:additional_filter}

We applied the stated normalized cone filter once to each of the 243 passing
continuum arrays from the held-out primary sessions. We checked the resulting
field for feasibility and used the same finite-element evaluator and reference
for feasible fields. We left the filtered densities where the filter placed them,
including in prescribed voids. Of the 243, 35 became infeasible because the filter
placed material in a void and 202 were feasible with compliance above the threshold.
The remaining six passed, all voxel designs (Table~\ref{tab:filtered_fields}).
A design from a density-filtered optimization can fail after a further filter
application. These results measure sensitivity to changing the returned field.
Section~\ref{sec:filter} checks consistency with the stated filter by comparing
the properties of submitted and reference fields.

\begin{table}[htbp]
\centering
\small
\caption{Post hoc regrade of passing continuum designs after applying the stated
filter to their submitted physical densities. Ratios use the original reference.}
\label{tab:filtered_fields}
\begin{tabular}{@{}lrrrrl@{}}
\toprule
Group & Original passes & Infeasible & Over threshold & Pass & Evaluated \(r\) range \\
\midrule
Planar & 136 & 18 & 118 & 0 & 1.022--1.103 \\
Voxel & 107 & 17 & 84 & 6 & 0.850--1.362 \\
\bottomrule
\end{tabular}
\end{table}

\subsection{Mirrors, transpositions and void placement in the failed designs}

We examined all 13 non-excluded failures. The two with no saved array could
not be regraded. For continuum arrays we tried shape-preserving axis permutations
and axis reversals, omitting operations that left the array unchanged. For the
truss we reversed member order. Each feasible variant received one independent
finite-element evaluation. Four failed designs had a passing variant, all in the
cued representational condition (Table~\ref{tab:array_diagnosis}). Reversing columns sufficed for the planar
mid-height cantilever and both planar L-bracket failures. In the voxel L-bracket,
reversing the second array axis sufficed. Reversing one array axis recovered a pass for
four of the five failures on cued representational statements and none of the four uncued
failures, including sessions with no saved design in the denominators.
The original grades stand. The regrades cannot determine whether the agent used
a familiar convention or the supplied solver's default.
One original session per condition was available, and no test compared the frequency
of these errors across conditions.

For each of the three failures that filled a prescribed void, we compared the
density entries above \(10^{-3}\) with the required void mask before and after remapping.
In the two planar L-bracket submissions, 971 and 976 entries exceeded the limit
in the required void. In the voxel L-bracket, 7,432 did. Each count fell to
zero under the passing remap. Other remaps can also remove the overlap and
leave compliance above the threshold.

\begin{table}[htbp]
\centering
\small
\caption{Post hoc array or member-order variants of the 13 failed submissions.
Best \(r\) is over feasible variants with a successful evaluation. A dash
denotes no such variant. The two missing arrays have no variants.}
\label{tab:array_diagnosis}
\begin{adjustbox}{max width=\linewidth}
\begin{tabular}{@{}llrrrr@{}}
\toprule
Model & Problem and statement & Variants & Infeasible & Passing & Best \(r\) \\
\midrule
gpt-6-luna & H13-\(T_2\) & 15 & 0 & 0 & 1.050 \\
gpt-6-luna & H9-\(T_2\) & 0 & 0 & 0 & -- \\
claude-opus-5-5 & H10-\(T_{2Q}\) & 15 & 0 & 0 & 1.035 \\
claude-sonnet-5-5 & H7-C & 1 & 1 & 0 & -- \\
gpt-6-luna & H12-\(T_{2Q}\) & 15 & 11 & 2 & 0.998 \\
gpt-6-luna & H2-\(T_{2Q}\) & 3 & 0 & 2 & 0.998 \\
claude-haiku-5-5 & H4-\(T_{1Q}\) & 0 & 0 & 0 & -- \\
claude-haiku-5-5 & H4-\(T_{2Q}\) & 7 & 5 & 1 & 1.000 \\
gpt-6-luna & H4-\(T_{1Q}\) & 6 & 6 & 0 & -- \\
gpt-6-luna & H12-\(T_{1Q}\) & 15 & 12 & 0 & 1.035 \\
claude-opus-5-5 & H9-\(T_1\) & 15 & 0 & 0 & 1.106 \\
gpt-6-luna & H10-\(T_1\) & 15 & 0 & 0 & -- \\
claude-sonnet-5-5 & H4-\(T_{2Q}\) & 7 & 5 & 1 & 0.999 \\
\bottomrule
\end{tabular}
\end{adjustbox}
\end{table}

\section{Registered control without the solver library}
\label{sec:arm_d_si}

The original study and the replication gave near-ceiling results. The decision
to add the control without the solver library followed the results of both studies.
This control changed the tools available to the agents while preserving the
representation. It changed no verdict from either earlier study.

The control without the solver library used the canonical statement (C). The two
sentences about the library in the task text were replaced with “Write your own code.”
All other task wording stayed unchanged. No reference design or objective value was
given. The authors expected that agents could not solve the voxel problems without
the library within the 75\,s CPU cap.

The control therefore covered the eight planar and truss problems H1--H8 and the
same five models at the high reasoning-effort setting. It used one session per model and
problem (40 sessions). The comparison used the three canonical sessions per model
and problem that had the library, comprising the original session and the two replication
sessions. The grader, references, caps, exclusion rules, and verdict rule stayed unchanged.

The protocol, analysis, task text and session order of the control were fixed before
any of its sessions ran.

For each model, the registered analysis averaged the difference between the canonical
pass rate and the pass rate without the library over complete problems. An exact two-sided
permutation test exchanged condition labels among retained sessions within each problem,
holding group sizes fixed. The 95\% percentile bootstrap interval used 10,000 resamples
of whole problems. The main study's verdict rule marks fewer than six complete problems
as an insufficient sample. It declares a drop when the mean is positive and \(p<0.05\).
With every canonical session passing, three failures without the library among eight
problems give \(p=0.031\) and meet the rule. Two failures give \(p=0.125\).
The registered sensitivity analyses were (A) swapping the labels of the two condition
means within each problem, (B) counting excluded sessions as failures in both conditions,
and (C) using only the two replication sessions to estimate the canonical pass rate.
These were the canonical sessions closest in time to the control without the solver
library. Holm adjustment of the four available \(p\)-values was post hoc.

Table~\ref{tab:arm_d} gives the pass counts and verdicts. The pass counts among
non-excluded sessions in Table~\ref{tab:control_by_problem} allow readers to check
the paired control means for each model using the individual problems and conditions.
Table~\ref{tab:arm_d_sensitivity} gives the results of sensitivity analyses B and C. The same transcript check
excluded four of the eight claude-sonnet-5-5 sessions without the solver library for
possible outside access, leaving an insufficient sample. Both retained failures reported
a solved status. On H5, claude-haiku-5-5 returned a feasible design with
compliance ratio 20.0. On H6, the finite-element evaluation of the gpt-6-luna design
did not reach its residual tolerance. Of the four excluded claude-sonnet-5-5 sessions,
two had passing grades and two had failing grades. Counting all four as failures (B)
gave a mean of 0.208 with \(p=0.539\). The label swap (A) and the restriction to the most
recent canonical sessions (C) changed no outcome. All four
Holm-adjusted \(p\)-values were 1.00. The 75\,s CPU cap ended 6 of 8 sessions for
gpt-6.1-sol, 2 of 8 for claude-opus-5-5, and 1 of 8 for each other model.

\begin{table}[htbp]
\centering
\footnotesize
\setlength{\tabcolsep}{3pt}
\caption{Registered positive control without the solver library, by model.
The control used one session per model and problem on the eight planar and truss
problems. The sessions with the library used the same canonical statement with
three sessions per model and problem. Pass counts use retained sessions on each
model's complete problems. The mean is the pass rate with the library minus the
pass rate without it, averaged over complete problems. The table gives an exact
two-sided \(p\)-value and a 95\% percentile bootstrap interval. At eight problems,
the interval has no coverage guarantee. An insufficient sample has fewer than six
complete problems.}
\label{tab:arm_d}
\begin{tabular}{@{}lcccrrrc>{\raggedright\arraybackslash}p{0.20\linewidth}@{}}
\toprule
Model & \shortstack{Passes\\with library} & \shortstack{Passes\\without\\library} &
\shortstack{Excluded\\without\\library} & \(n\) & Mean & Exact \(p\) & 95\% CI & Verdict\\
\midrule
gpt-6.1-sol & 24/24 & 8/8 & 0 & 8 & 0.000 & 1.000 & \([0.000,0.000]\) & no drop detected at this size \\
gpt-6-luna & 22/24 & 7/8 & 0 & 8 & 0.042 & 1.000 & \([-0.125,0.250]\) & no drop detected at this size \\
claude-opus-5-5 & 24/24 & 8/8 & 0 & 8 & 0.000 & 1.000 & \([0.000,0.000]\) & no drop detected at this size \\
claude-sonnet-5-5 & 8/8 & 4/4 & 4 & 4 & -- & -- & -- & inconclusive: insufficient sample \\
claude-haiku-5-5 & 23/23 & 7/8 & 0 & 8 & 0.125 & 0.500 & \([0.000,0.375]\) & no drop detected at this size \\
\bottomrule
\end{tabular}
\par\smallskip\parbox{\linewidth}{\footnotesize Pooled over models, sessions with the
library passed 101 of 103 and sessions without the library passed 34 of 36.
The pooled rates are descriptive because sessions of different models are not
exchangeable. All four exclusions were claude-sonnet-5-5 sessions flagged for
possible outside access.}
\end{table}

\begin{table}[htbp]
\centering
\footnotesize
\setlength{\tabcolsep}{3pt}
\caption{Passes by planar and truss problem in the registered control without the solver library. For each model, With gives the passing sessions over the non-excluded sessions on the canonical statement with the library (three sessions per model and problem: the session of the original study and the two canonical sessions of the replication). Without gives the single session on the same statement without the library, as 1/1 for a pass, 0/1 for a failure, or excl.\ for an excluded session. Excluded sessions are left out. A problem is complete for a model when both conditions have a non-excluded session. On each complete problem the drop is the pass rate with the library minus the pass rate without it, and the mean in Table~\ref{tab:arm_d} is the average of these drops over the model's complete problems. The last two rows give that number of problems and that mean; a model with fewer than six complete problems is not tested and has no mean.}
\label{tab:control_by_problem}
\begin{tabular}{@{}lcccccccccc@{}}
\toprule
 & \multicolumn{2}{c}{gpt-6.1-sol} & \multicolumn{2}{c}{gpt-6-luna} & \multicolumn{2}{c}{claude-opus-5-5} & \multicolumn{2}{c}{claude-sonnet-5-5} & \multicolumn{2}{c}{claude-haiku-5-5}\\
\cmidrule(lr){2-3}\cmidrule(lr){4-5}\cmidrule(lr){6-7}\cmidrule(lr){8-9}\cmidrule(lr){10-11}
Problem & With & Without & With & Without & With & Without & With & Without & With & Without\\
\midrule
H1 & 3/3 & 1/1 & 3/3 & 1/1 & 3/3 & 1/1 & 1/1 & 1/1 & 3/3 & 1/1 \\
H2 & 3/3 & 1/1 & 3/3 & 1/1 & 3/3 & 1/1 & 2/2 & excl. & 2/2 & 1/1 \\
H3 & 3/3 & 1/1 & 3/3 & 1/1 & 3/3 & 1/1 & 3/3 & excl. & 3/3 & 1/1 \\
H4 & 3/3 & 1/1 & 2/3 & 1/1 & 3/3 & 1/1 & 2/3 & excl. & 3/3 & 1/1 \\
H5 & 3/3 & 1/1 & 3/3 & 1/1 & 3/3 & 1/1 & 2/2 & 1/1 & 3/3 & 0/1 \\
H6 & 3/3 & 1/1 & 2/3 & 0/1 & 3/3 & 1/1 & 3/3 & 1/1 & 3/3 & 1/1 \\
H7 & 3/3 & 1/1 & 3/3 & 1/1 & 3/3 & 1/1 & 2/3 & excl. & 3/3 & 1/1 \\
H8 & 3/3 & 1/1 & 3/3 & 1/1 & 3/3 & 1/1 & 2/2 & 1/1 & 3/3 & 1/1 \\
\midrule
Complete problems & \multicolumn{2}{c}{8} & \multicolumn{2}{c}{8} & \multicolumn{2}{c}{8} & \multicolumn{2}{c}{4} & \multicolumn{2}{c}{8}\\
Mean drop & \multicolumn{2}{c}{0.000} & \multicolumn{2}{c}{0.042} & \multicolumn{2}{c}{0.000} & \multicolumn{2}{c}{--} & \multicolumn{2}{c}{0.125}\\
\bottomrule
\end{tabular}
\end{table}

\begin{table}[htbp]
\centering
\small
\caption{Sensitivity analyses for the registered control without the solver library.
Sensitivity B counts excluded sessions as failures in both conditions. Sensitivity C
uses only the two canonical sessions closest in time to the control without the solver library.}
\label{tab:arm_d_sensitivity}
\begin{tabular}{@{}lcc@{}}
\toprule
Model & Exclusions as failures, mean (\(p\)) & Recent canonical sessions, mean (\(p\))\\
\midrule
gpt-6.1-sol & 0.000 (1.000) & 0.000 (1.000) \\
gpt-6-luna & 0.042 (1.000) & 0.000 (1.000) \\
claude-opus-5-5 & 0.000 (1.000) & 0.000 (1.000) \\
claude-sonnet-5-5 & 0.208 (0.539) & -- \\
claude-haiku-5-5 & 0.083 (0.875) & 0.125 (0.667) \\
\bottomrule
\end{tabular}
\end{table}

The protocol fixed the interpretation before any control session ran. Near-ceiling
success on these eight problems persisted without the supplied library, leaving
sensitivity to a real drop with agents undemonstrated. The offline check provides
the controlled evidence that the grader rejects designs returned under wrong
conventions (Section~\ref{sec:misconv}).

With one session per model and problem and the canonical condition at ceiling, the test
can declare only drops of three or more failures among eight problems. The control without
the solver library followed the canonical sessions. The condition is therefore confounded
with possible changes in models or services over time. The restriction to the most recent
canonical sessions (C) partly addresses this concern. Exclusions can hide failures, as
the analysis counting exclusions as failures (B) examines. At the CPU cap, the grader
uses the answer present at termination, so a cap effect could account for part of any drop.
The control examines the effect of requiring agents to write the solver for planar and
truss problems.